\documentclass[reprint,longbibliography,superscriptaddress,amsmath,amssymb,aps,prb,twocolumn,floatfix]{revtex4-2}
\usepackage{graphicx,bm,hyperref}
\hypersetup{hidelinks}
\newcommand{\tr}{\operatorname{tr}}

\newcounter{suppnote}
\newcounter{identtheorem}
\renewcommand{\theidenttheorem}{\Alph{identtheorem}}
\newenvironment{identtheorem}[1]{\par\medskip\refstepcounter{identtheorem}\noindent\textbf{Theorem \theidenttheorem. #1.}\ }{\par\medskip}
\begin{document}
\title{Measurement Geometry and the Identifiability of Quantum Entanglement}
\author{Ruizhe Shen}
\email[Corresponding author: ]{e0554228@u.nus.edu}
\affiliation{Department of Physics, National University of Singapore, Singapore 117551}
\begin{abstract}
Entanglement is encoded in correlations whose accessibility depends on the geometry of the measurement, while their relevance depends on the target bipartition. We establish a geometric obstruction to entanglement identification: distinct states can have different entanglement across a fixed cut yet identical reduced states on every straight line, even when arbitrary joint measurements are allowed along each line. This obstruction extends to any fixed number of lines per copy. For specified dynamics, connected local coherences yield a controlled short-time prediction of entanglement growth, while overlapping boundary interactions generate correlations that limit its validity at longer times. For a known input acted on by an otherwise unknown local quantum channel, we derive a necessary and sufficient condition for identifying regional purity in terms of accessible and target-relevant correlation subspaces. Measurements on the IBM quantum processor reveal a pronounced phase-sensitive parity contrast when a straight-line readout is replaced by a three-spin corner. Our results establish measurement geometry as a constraint on entanglement inference and provide a criterion for designing measurements tailored to a specified spatial region.
\end{abstract}
\maketitle

\begin{figure}[t]
\centering\includegraphics[width=\columnwidth]{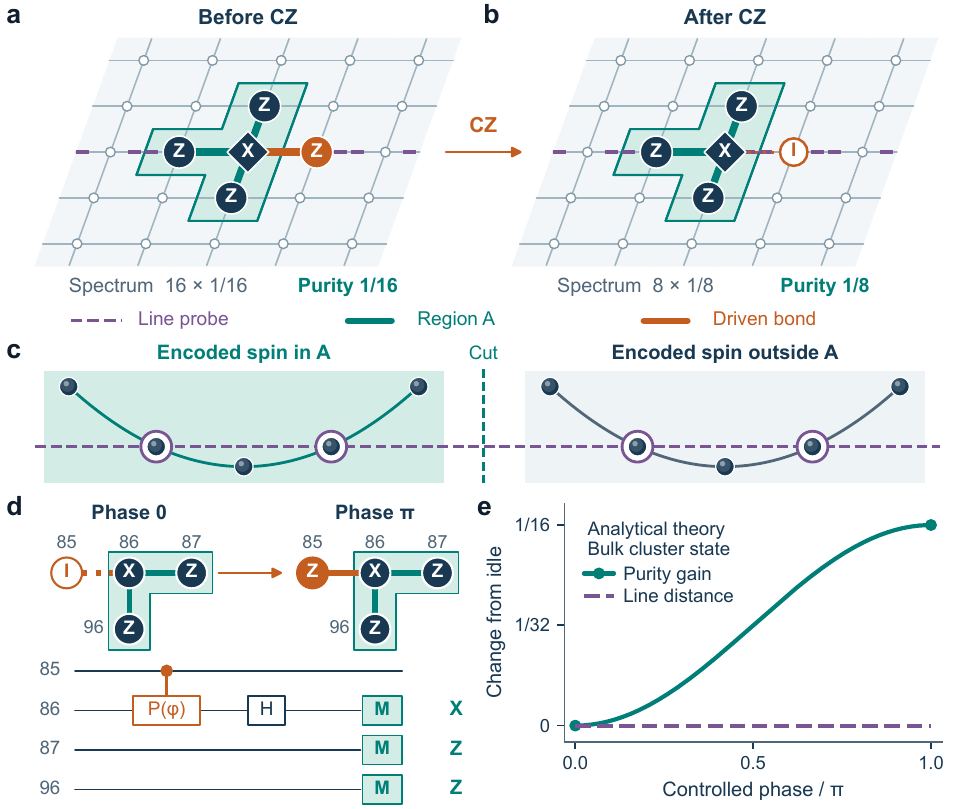}
\caption{A bond gate can double the purity of a region while leaving every straight-line marginal unchanged. \textbf{a,b}, Before and after a controlled-$Z$ (CZ) gate on the ochre bond of an ideal bulk cluster state. The central $X$ and adjacent $Z$ operators form a stabilizer. CZ cancels the exterior $Z$ (open identity site), leaving the stabilizer inside the teal region $A$. The straight probe misses both transverse arms of the stabilizer. The spectrum labels give multiplicity times eigenvalue for the nonzero spectrum of $\rho_A$ [Eq.~(\ref{eq:purity})]. \textbf{c}, Each five-spin code cell lies on a parabola. The vertical cut separates complete cells. The dashed line meets each cell at two sites (rings), the most any line can access. \textbf{d}, In the finite register of Fig.~\ref{fig:6}a, the phase gate on 85--86 instead adds $Z_{85}$ to the corner stabilizer at $\pi$. On the prepared graph, a Hadamard on 86 followed by computational-basis readout (M) measures $X_{86}Z_{87}Z_{96}$ jointly. Figure~\ref{fig:s1} gives the full circuit. \textbf{e}, For the ideal bulk state in \textbf{a,b}, the predicted purity gain (solid) is $\sin^2(\phi/2)/16$ and the line trace distance (dashed) vanishes [Eq.~(\ref{eq:line-distance})].}\label{fig:1}
\end{figure}

\section{Introduction}

Quantum entanglement depends on the bipartition, yet measured correlations need not determine entanglement across the target boundary. This distinction becomes particularly important in two dimensions: a straight line can connect distant spins while missing correlations supported on neighbouring rows. At the same time, changing the bipartition changes which interactions cross the boundary, even when the preparation and measurement protocol remain fixed~\cite{hein,links}. The sufficiency of spatially restricted measurements is therefore determined jointly by the geometry of the accessible observables and that of the target region.

Two-copy interference and randomized measurements give access to regional purity~\cite{ekert,daley,islam,linke,vanenk,elben18,elben19,brydges}. Classical shadows and Pauli derandomization enable estimation of many observables~\cite{huang,huangloc}, while moments of the partial transpose can certify mixed-state entanglement~\cite{elben,yuPartialTranspose,nevenPartialTranspose}. Measurements on quantum processors have probed entanglement in Ising--cluster and dephased cluster states~\cite{shen,shenaverage}, competing orders in frustrated chains~\cite{shenchain}, and topological order through stabilizers, strings, loops and anyon interferometry~\cite{Satzinger_2021,Semeghini_2021,iqbalAnyonOrder,shenwen}. Such protocols exploit measurements adapted to the physical information of interest. When measurement supports are fixed in advance, their sufficiency is not guaranteed: exactly equal reduced states on all allowed supports make two preparations observationally indistinguishable at any sample size, whereas small differences can lead to a substantial sampling cost.

Quantum marginal problems ask whether reduced states admit or determine a global state~\cite{linden,diosi,walck,marginal,yuMarginalRobustness}; marginal stabilizer data can also distinguish entanglement classes of graph states~\cite{vandreGraphMarginals}. Our question is more selective: whether restricted marginals determine entanglement across a specified cut, even when they do not determine the global state. In contrast to conventional data hiding, where operations across separated parties are restricted~\cite{restricted,terhal,lami}, we allow the observer to perform arbitrary joint measurements within an allowed spatial support. Additional state structure or dynamical information can restore predictability, as illustrated by matrix-product-state tomography~\cite{cramer,lanyonMpsTomography}, recovery from approximate quantum Markov structure~\cite{fawziRennerRecovery}, and approximate entropy factorization in one dimension~\cite{vermersch}. In two dimensions, however, shared boundary spins and closed loops allow interactions across a cut to contribute beyond independent local correlations.

Here we show that a single local gate can change entanglement while leaving every straight-line marginal unchanged, and extend this obstruction to any fixed number of lines per copy using concatenated five-qubit codes~\cite{laflamme,gottesmanStabilizerThesis}. Moving the target cut further reveals that the same bond modification can increase, decrease or preserve entanglement. Specified dynamics enable a controlled short-time prediction from connected local coherences, whose breakdown reveals the role of collective boundary correlations. For a known input and an arbitrary unknown local channel, we establish an exact cut-specific criterion that identifies the input-correlation directions required to recover regional purity. Finally, a calibrated IBM Chicago model yields line-indistinguishable mixed preparations with distinct logarithmic negativities, and a 48-qubit experiment tests the corresponding geometric advantage of a corner measurement for the nominal preparations.

\section{Results}

\subsection{Fundamental limits of straight-line measurements}

For a pure global state, the regional purity fixes the second-R\'enyi entanglement entropy across the cut. For a region \(A\), define
\begin{equation}
P_A=\tr(\rho_A^2),\qquad S_2(A)=-\ln P_A .
\label{eq:purity}
\end{equation}
Here \(\rho_A\) is obtained by tracing out the complement of \(A\). A smaller purity therefore corresponds to a larger second-R\'enyi entropy and, for a pure global state, greater entanglement across the cut.

A square-lattice cluster state gives a direct example of how straight-line data can miss a change in this entanglement [Fig.~\ref{fig:1}a,b]. The state is prepared by applying controlled-phase gates between neighbouring spins, and its stabilizers encode the resulting correlation pattern~\cite{briegel,rauss,hein}. Each stabilizer generator has an \(X\) operator at its central site and \(Z\) operators on its neighbours. Choose \(A\) to contain the central spin and all but one of its neighbours, with the omitted neighbour connected by the driven bond. Applying a controlled-\(Z\) gate on that bond cancels the exterior \(Z\) in the central stabilizer, so that the complete stabilizer support moves inside \(A\). The purity consequently increases by \(0.0625\) [Fig.~\ref{fig:1}e], and the second-R\'enyi entropy decreases.

The same gate leaves every finite straight-line marginal of the ideal infinite cluster unchanged. The line in Fig.~\ref{fig:1}a contains both endpoints of the driven bond but misses the transverse arms of the stabilizer. More generally, the stabilizer-support constraints of the square lattice prevent any affected stabilizer product from being supported entirely on a straight line. The line reductions have zero trace distance in every direction, so all joint measurements on a line give identical statistics. Supplementary Note~\ref{note:code} proves this for arbitrary finite line segments.

\begin{identtheorem}{Geometric non-identifiability}\label{thm:lines}
For any fixed positive integer \(k\), there exist preparations on a square lattice and a bipartition across which they have different entanglement, although their reduced states agree on every union of at most \(k\) straight lines. The observer may perform an arbitrary joint measurement on each allowed union and adapt the choice classically between fresh copies.
\end{identtheorem}

The construction encodes logical information in disjoint cells of a recursively concatenated five-qubit code~\cite{laflamme,gottesmanStabilizerThesis}. At concatenation level \(r\), the code has parameters \([[5^r,1,3^r]]\). The \(5^r\) physical sites in each cell are placed on a parabola, so that any union of \(k\) straight lines intersects at most \(2k\) sites in that cell. Choosing \(r=1+\lfloor\log_3(2k)\rfloor\) makes every such intersection a correctable erasure: every operator supported there acts as a scalar within the logical code space. Consequently, the complete measurement statistics on the allowed union are independent of the encoded logical state, even when the logical qubits in different cells are entangled. A cut that separates complete cells, however, preserves the distinct Schmidt spectra of a logical product state and a logical Bell state. The number of physical spins per cell scales as \(\Theta(k^{\log_3 5})\). Classical adaptation between fresh copies does not help because each conditional outcome distribution remains independent of the logical input; coherent operations that combine different copies are outside the measurement model. Figure~\ref{fig:1}c illustrates the level-one construction, and Supplementary Note~\ref{note:code} gives the proof and extensions to other bounded-degree measurement curves.

The exact single-bond obstruction in the cluster-state example relies on the ideal bulk geometry. A finite open boundary can terminate a stabilizer that would otherwise extend beyond the measured line, producing a small residual signal. Some maximal-line reductions of the nominal open-square preparations have small, nonzero trace distances [Fig.~\ref{fig:finite-layout-controls}]. These reductions distinguish the preparations in principle. The same boundary effects also alter which spectator correlations are available. As a result, a characterized edge input can permit channel identification from a narrower measurement strip than a bulk input. These finite-size effects motivate the cut-specific identifiability criterion developed below.
\subsection{Moving the target boundary changes the entanglement response}

The preceding constructions show that a fixed measurement geometry can conceal an entanglement change. Even when the underlying modification is identified, its entanglement response depends on the geometry of the bipartition: moving the target boundary changes which correlations contribute to that response without changing the available measurement data.

\begin{figure}
\centering\includegraphics[width=\columnwidth]{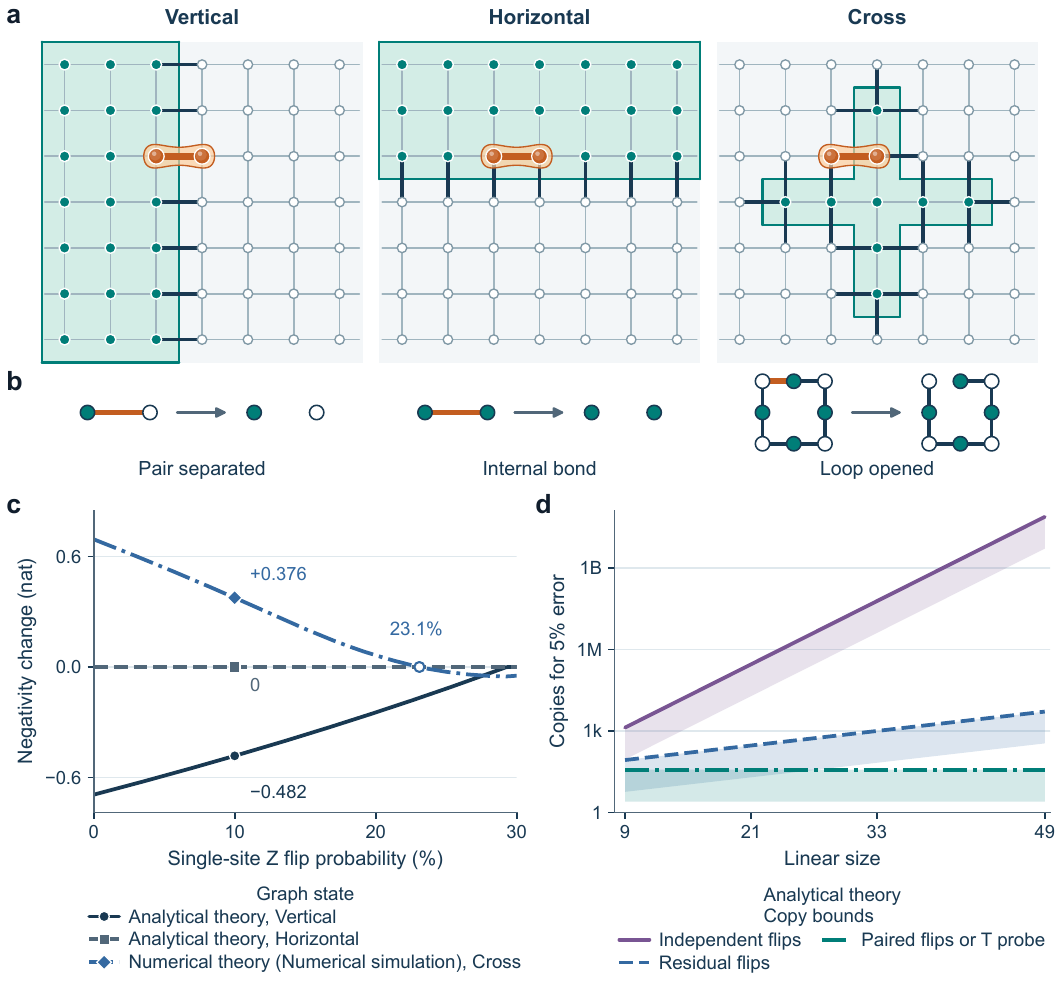}
\caption{Deleting the same bond can lower, preserve or raise entanglement. \textbf{a,b}, Teal marks the target, dark links cross its boundary and ochre marks the edited bond. Deletion separates a crossing pair, removes an internal bond or opens a cycle, respectively. Filled and open sites lie on opposite sides. \textbf{c}, Edited minus intact logarithmic negativity [Eq.~(\ref{eq:cut-change})] for independent $Z$ flips. Vertical and horizontal cuts admit analytic solutions. The result for the cross follows from the numerical spectrum [Eq.~(\ref{eq:cut-spectrum})]. Markers indicate 10\% flips and the zero of the cross-cut response near 23.1\%. \textbf{d}, Theoretical copy bounds at equal priors and 10\% marginal flips for the vertical cut. Bands extend from necessary to sufficient counts for a 5\% error. Curves show unrounded sufficient counts for independent flips (purple), 2.5\% residual flips (blue) and paired flips or the four-spin T probe (teal) at $L=1\bmod4$ (Supplementary Note~\ref{note:code}).}
\label{fig:2}
\end{figure}

For mixed states, we quantify entanglement using the logarithmic negativity,
\begin{equation}
E_{\mathrm N}(A)=\ln\|\rho^{T_A}\|_1 ,
\label{eq:negativity}
\end{equation}
where \(T_A\) denotes partial transposition on \(A\), and \(\|\cdot\|_1\) is the trace norm. We compare the intact cluster state with the state obtained by deleting the same central bond on an odd open square lattice. The target is chosen in three ways [Fig.~\ref{fig:2}a]: a vertical cut crossing the edited bond, a horizontal cut for which both endpoints remain on the same side, and a connected nine-spin cross whose boundary places the edited bond on an alternating cycle of crossing edges.

Write the change in logarithmic negativity as
\begin{equation}
\Delta E_{\mathrm N}(A)
= E_{\mathrm N}^{\rm edited}(A)-E_{\mathrm N}^{\rm intact}(A).
\label{eq:cut-change}
\end{equation}
These geometries produce three distinct responses. For the vertical cut, the edited bond is an isolated component of the crossing graph; deleting it removes an independent entangled pair. For the horizontal cut, the gate acts entirely within one side of the bipartition, so its deletion is a local operation and leaves the negativity unchanged. For the cross-shaped region, the bond lies on an alternating cycle. Removing it opens the cycle and lifts a dependence among the cross-cut correlations, increasing the pure-state negativity by \(\ln 2\) [Fig.~\ref{fig:2}b]. Both the cross and its complement remain connected.

The three responses persist under independent post-preparation \(Z\) flips. At a single-site flip probability of \(10\%\), the bond deletion changes the negativity by \(-0.482426\) nat for the vertical cut, leaves it unchanged for the horizontal cut, and changes it by \(+0.375830\) nat for the cross-shaped cut [Fig.~\ref{fig:2}c]. The vertical and cross-shaped crossing components remain finite as the system size increases, while the cross response first reaches zero near \(23.1\%\) flips. Supplementary Note~\ref{note:code} gives the cut-rank criterion and mixed-state calculation; Supplementary Fig.~\ref{fig:diagonal-cut} shows a separate diagonal cut for which the clean negativity difference vanishes but becomes finite under dephasing over the sizes studied.

The same geometry also controls how costly it is to identify the preparations. In this finite graph, the full diagonals reveal the bond deletion through a parity correlation. Independent \(Z\) flips suppress that parity exponentially with the linear size, so adaptive choices among straight-line measurements still require an exponentially growing number of copies to reach a fixed discrimination error. The four spins of the T-shaped stabilizer left by deletion retain a size-independent contrast because their number stays fixed as the diagonal grows. Correlated flips can preserve a constant line bias at the same marginal single-site error rate; residual independent flips then determine how rapidly the line-measurement cost grows [Fig.~\ref{fig:2}d]. The detailed attenuation and copy bounds are derived in Supplementary Note~\ref{note:code}.

Moving the cut can reverse or eliminate the entanglement response while leaving the measurement support fixed. If a probe detects the bond edit, the crossing graph determines how that edit affects the chosen cut in this construction. Conversely, a line that passes directly through the modified bond can still miss the bent correlation responsible for the change in Fig.~\ref{fig:1}.

\subsection{Local prediction under known dynamics}

\begin{figure*}[t]
\centering\includegraphics[width=0.7\textwidth]{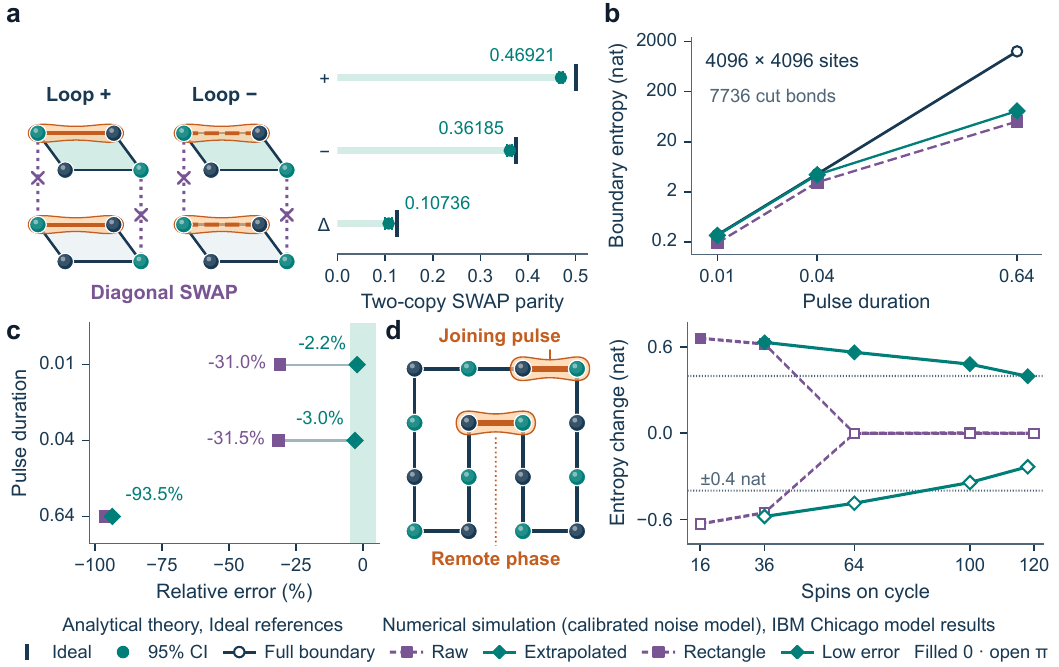}
\caption{Local boundary probes resolve loop interference and underestimate the entropy at the longest pulse tested for the connected cut. \textbf{a}, Dotted links connect the diagonal sites exchanged between copies. Solid and dashed ochre bonds distinguish the two loop signs. Teal points give simulated SWAP parities and their difference $\Delta$, with 95\% sampling intervals. Navy ticks give ideal values. The calibrated contrast is $0.10736$ (95\% interval $0.10041$--$0.11431$), compared with the ideal $1/8$ [Eq.~(\ref{eq:loop-contrast})]. IBM Chicago model results denote calibrated simulations. \textbf{b}, Exact full-boundary entropy (open circles) for 7,736 cut bonds on a $4096\times4096$ lattice and finite-patch estimates (raw squares, extrapolated diamonds). The raw and noise-extrapolated estimates use the same local observables but different treatments of the calibrated gate channels. \textbf{c}, Grey segments join the two estimates at each duration. Relative error is $100(\widehat S_2-S_2)/S_2$ in percent. Shading marks the $\pm5\%$ target. Extrapolation reduces the early-time underestimate to 2--3\%, but the estimate falls 93.5\% below the reference at pulse duration 0.64. \textbf{d}, The diagram locates the joining pulse and remote phase on the 16-site cycle. The plot gives the entropy response to the joining pulse on calibrated even cycles when the remote phase is switched between zero and $\pi$. Squares with dashed traces show rectangular routes and diamonds with solid traces show routes selected for lower gate error. Filled and open markers denote remote phases zero and $\pi$, respectively. The horizontal guides mark the 0.4-nat response criterion for each predicted sign; the longest routes retain a sign change but not the required quantitative signal. Entropies and local estimates are defined through Eqs.~(\ref{eq:purity}), (\ref{eq:shorttime}), and (\ref{eq:replica-positive}).}\label{fig:3}
\end{figure*}

The geometric obstruction arises when the admissible preparation family contains states with distinct entanglement but identical measurement data. Specifying the dynamical structure can reduce this ambiguity. For commuting Ising dynamics, a local coherence conditioned on a neighbouring spin identifies a bond phase within the stated phase branch. That phase can then be used in a replica calculation of the cut purity (Supplementary Notes~\ref{note:phase} and~\ref{note:loop}). The two-copy SWAP contrast in Fig.~\ref{fig:3}a is a calibrated IBM Chicago model calculation. It isolates the sign-sensitive contribution of a closed loop, which disappears when the loop is opened.

For a more general short-time estimate, define the connected pair coherence
\begin{equation}
\sigma_i^+=\frac{X_i+iY_i}{2},\qquad
K_{ij}=\langle\sigma_i^+\sigma_j^+\rangle
-\langle\sigma_i^+\rangle\langle\sigma_j^+\rangle ,
\label{eq:connected}
\end{equation}
where the expectation values are taken in the evolved state and the raising operators are defined relative to the preparation basis. For an initial spin-product state evolving under a fixed Hamiltonian containing at most two-body interactions, the second-R\'enyi entropy has the short-time expansion
\begin{equation}
S_2(A)=2\sum_{(i,j)\in\partial A}|K_{ij}|^2+O(t^4),
\label{eq:shorttime}
\end{equation}
where \(\partial A\) is the set of interaction pairs crossing the cut. The subtraction in \(K_{ij}\) removes the contribution from independent single-spin rotations, leaving the connected amplitude for a joint excitation across the boundary. It also captures the cubic correction to the leading quadratic entropy growth. For bounded-degree local Hamiltonians, Eq.~\eqref{eq:uniform-bound} gives a system-size-independent time radius and a conservative error bound proportional to the number of cut interactions. The bound establishes a uniform short-time regime; numerical benchmarks quantify the finite-pulse accuracy (Supplementary Notes~\ref{note:short} and~\ref{note:bench}).

In the calibrated calculation, noise extrapolation at pulse durations 0.01 and 0.04 reduces the early-time underestimate from about \(31\%\) to \(2\)--\(3\%\). The extrapolated local estimate falls \(93.5\%\) below the exact full-boundary result at pulse duration \(0.64\) [Fig.~\ref{fig:3}b,c]. The importance of correlations beyond individual bonds is also apparent on a closed cycle: a remote phase can reverse the sign of the entropy response, even when its magnitude falls below the \(0.4\)-nat criterion [Fig.~\ref{fig:3}d].

\begin{figure*}[t]
\centering\includegraphics[width=\textwidth]{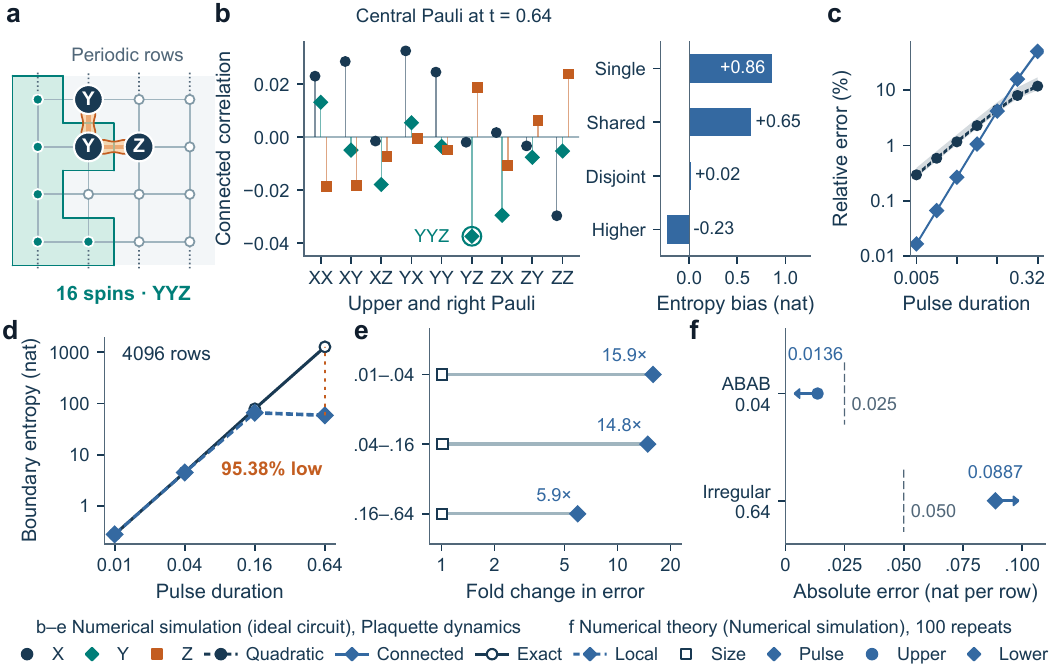}

\caption{Long pulses generate connected three-spin correlations and nonadditive boundary-prediction errors. \textbf{a}, Target (teal) and complement (grey) on the 16-spin cylinder, periodic vertically. Grey links show the lattice, the slate contour marks the cut, and the two ochre links share the central $Y$ site. \textbf{b}, Left: connected Pauli triples at a pulse duration of 0.64. Colours and marker shapes specify the central Pauli; the horizontal axis gives the upper and right arm operators. The ring identifies the $YYZ$ triple in \textbf{a}. Right: signed contributions to the exact minus local entropy from switching single bonds, shared-site pairs, disjoint pairs and higher orders (Supplementary Note~\ref{note:bench}). \textbf{c}, Absolute relative errors $100|\widehat S_2/S_2-1|$ in percent for quadratic (circles) and connected (diamonds) estimates on separated plaquettes; markers denote $L=1024$, and the shading spans six sizes. \textbf{d}, Exact transfer (open circles) and local predictions (diamonds) for the entropy across 7,736 bonds at $L=4096$; the dotted gap separates 1,270.47 nat (exact) and 58.65 nat (local), a 95.38\% underestimate. \textbf{e}, Error growth over fourfold pulse extensions (diamonds, median; segments, range) versus the largest-to-smallest error ratio across sizes and profiles at the later duration (squares). Panels b--e use noiseless calculations. Lines in c,d connect sampled durations. \textbf{f}, Median confidence endpoints for $E_{\mathrm{row}}=|S_2-\widehat S_2|/L_{\mathrm{row}}$. The circle and leftward arrow mark an upper bound at pulse duration 0.04 for the 4,096-row ABAB profile. The diamond and rightward arrow mark a lower bound on the underestimate at duration 0.64 for the nonperiodic 112-row profile with bounded input and gate errors. Dashed marks give the prespecified error thresholds of 0.025 and 0.05 nat per row. Endpoints summarize 100 simulated repetitions for each protocol. Supplementary Note~\ref{note:deletion} defines the individual confidence intervals and the measurement budgets.}\label{fig:4}
\end{figure*}

\paragraph*{Breakdown along a connected boundary.}
A noiseless 16-spin control isolates the contribution of crossing interactions that share a spin [Fig.~\ref{fig:4}a]. The connected \(YYZ\) moment reaches \(-0.03746\) at pulse duration \(0.64\), the largest magnitude among the 27 connected triples on these sites [Fig.~\ref{fig:4}b]. Switching the crossing interactions on and off decomposes the entropy bias into contributions from individual bonds (\(0.861\) nat), pairs sharing a site (\(0.646\) nat), disjoint pairs (\(0.015\) nat), and higher orders (\(-0.229\) nat). The exact entropy is \(1.395\) nat, and the local estimate is \(0.102\) nat. The shared-site contribution is approximately half the total bias, alongside substantial single-bond finite-time errors. The connected moment reveals a correlation missed by independent bonds, while the switching decomposition quantifies the distinct nonadditive contribution to the entropy bias. Supplementary Note~\ref{note:bench} gives the interaction-switch decomposition and the small-system controls.

An independent transfer calculation tests the estimate for a rough cut containing 7,736 crossing bonds on a lattice with \(L=4096\). The exact entropy at pulse duration \(0.64\) is \(1{,}270.47\) nat, compared with \(58.65\) nat from the local prediction, an underestimate of \(95.38\%\) [Fig.~\ref{fig:4}d]. On separated plaquettes, including connected terms reduces the short-time error but loses this advantage at the longest duration [Fig.~\ref{fig:4}c]. On rough boundaries, successive fourfold increases in duration give median ratios of later to earlier errors of 15.9, 14.8 and 5.9, each larger than the spread across sizes and profiles at the corresponding endpoint [Fig.~\ref{fig:4}e]. Independently generated profiles test this dependence beyond a single repeated geometry. The contraction methods and additional controls are given in Supplementary Notes~\ref{note:short} and~\ref{note:bench}.

For a finite-sample assessment, we report the absolute entropy bias per row,
\(E_{\mathrm{row}}=|S_2-\widehat S_2|/L_{\mathrm{row}}\), where \(L_{\mathrm{row}}\) is the number of rows. For the alternating boundary at short times, all 100 simulated repetitions place the upper confidence endpoint below \(0.025\) nat per row. For the nonperiodic boundary at pulse duration \(0.64\), all 100 repetitions place the lower endpoint above \(0.05\) nat per row for the weakest tested perturbations. For the strongest perturbations, the intervals span the certification threshold at the same sampling budget (Fig.~\ref{fig:4}f and Supplementary Note~\ref{note:deletion}).

\subsection{A necessary and sufficient condition for regional purity}

The breakdown of the local coherence estimate motivates an exact criterion that does not rely on a short-time expansion. We consider a known input acted on by an unknown channel on two spins and determine which Pauli measurements identify the purity of a chosen region.

Let the channel \(\mathcal E_B\) act on a driven subsystem \(B\), while the remaining spins \(S=\bar B\) act as spectators. The joint input state \(\rho_{BS}\) is known, and the target region is \(A\). If \(A\cap B\) is empty, trace preservation fixes the reduced state on \(A\), so no process measurement is required. Otherwise, the target purity depends on output Pauli means supported on \(A\cap B\). Let \(t_p\) denote the Pauli-transfer row associated with an output Pauli \(P_p\) on \(B\), and let \(x_Q\) denote the vector of input correlations with a spectator Pauli operator \(Q\). The measured means have the linear form
\[
Y_{\mathcal M}=T C_{\mathcal M},
\]
where the columns of \(C_{\mathcal M}\) are the input-correlation vectors associated with the accessible spectator operators. The target purity can be written as
\begin{equation}
\begin{aligned}
P_A&=2^{-|A|}
\sum_{p:\,\operatorname{supp}(P_p)\subseteq A\cap B}
t_p^{\mathsf T}G_A t_p,\\
G_A&=\sum_{Q\in\mathcal P(A\setminus B)}x_Qx_Q^{\mathsf T}.
\end{aligned}
\label{eq:cut-purity-data}
\end{equation}
Here \(\mathcal P(A\setminus B)\) denotes the Pauli operators supported on the spectator part of the target. The matrix \(G_A\) specifies which input directions contribute to the target purity; the measurement matrix specifies which of those directions can be inferred.

\begin{identtheorem}{Cut-specific purity identifiability}\label{thm:cut}
Fix a known input state on the driven subsystem \(B\) and its spectators, and allow an arbitrary completely positive, trace-preserving channel on \(B\) alone. For row-resolved linear Pauli data, let \(C_p\) contain the input-correlation columns measured for output row \(p\). The data determine \(P_A\) exactly for every allowed channel if and only if
\[
\operatorname{Ran}G_A\subseteq\operatorname{Col}C_p
\]
for every nonidentity Pauli row \(p\) supported on \(A\cap B\). The identity row is fixed by trace preservation.
\end{identtheorem}

The condition is row resolved: correlations measured for one output Pauli cannot in general replace missing input directions for another. If the condition holds, every target expectation can be expressed as a linear combination of the measured means. Conversely, if a required direction lies outside the measured column space, a small completely positive, trace-preserving perturbation of the channel can change a target Pauli mean along that unobserved direction while leaving all measured means unchanged. Starting from a depolarizing channel, such a perturbation can increase the target purity without changing the available data. Thus the obstruction persists even with unlimited samples. Supplementary Note~\ref{note:strip} gives the proof, a null-space condition for measurements combining output rows and finite-shot bounds including input-correlation uncertainty. For a pure global output, the identified purity determines the second-R\'enyi entanglement entropy; for mixed outputs, the criterion identifies regional purity, not bipartite entanglement itself.

Faithful spectator tomography seeks correlations that span the entire input operator space~\cite{faithful}; process-learning protocols can also predict selected output properties for structured channel classes or input ensembles~\cite{onlineProcessCut,huangProcessCut}. Here the channel is unrestricted, the input is fixed and known, and the target is a nonlinear regional purity. For each relevant output Pauli, the known input and target cut specify the correlation directions needed for purity prediction.

\begin{figure*}[t]
\centering\includegraphics[width=0.7\textwidth]{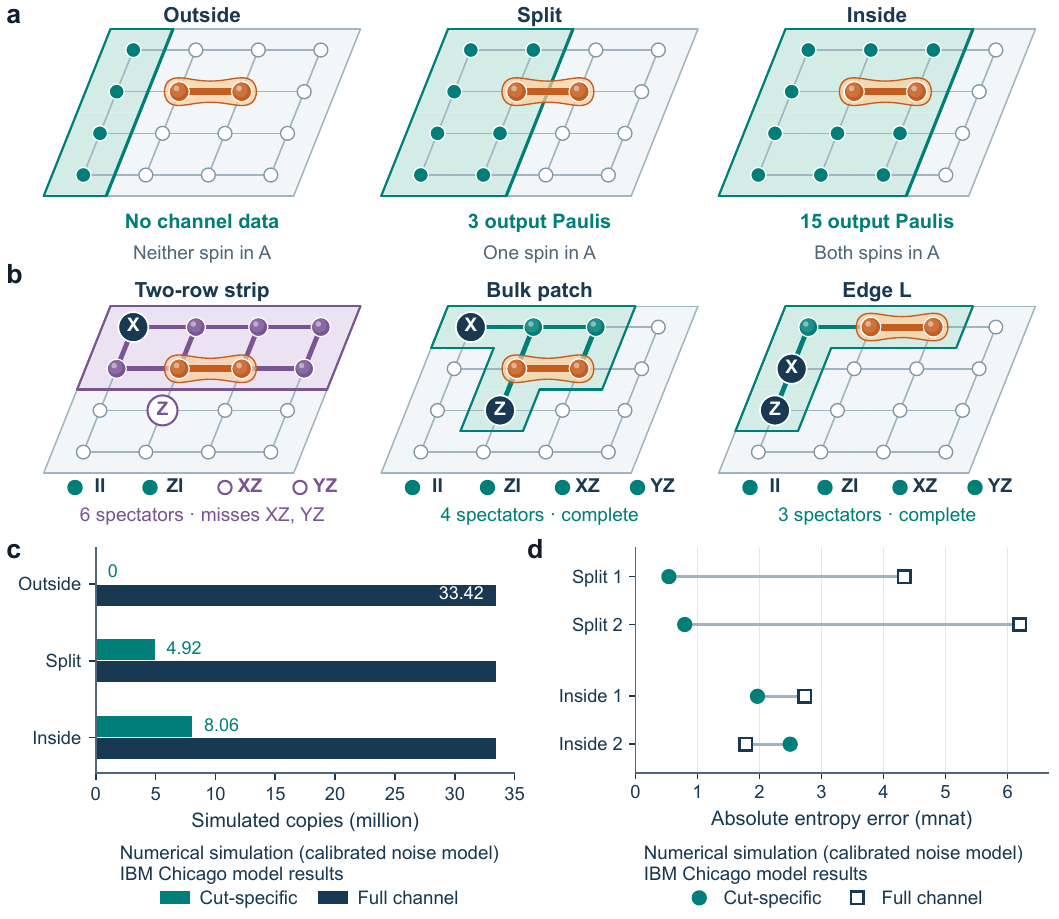}
\caption{Cut-specific purity prediction selects the relevant correlation directions. \textbf{a}, Teal shading marks $A$ on an open $4\times4$ graph. Including zero, one or both ends of the driven bond (ochre) requires 0, 3 or 15 nonidentity output Paulis. \textbf{b}, Ideal graph-state supports [Eq.~\eqref{eq:cut-specific-span}]. Filled and open symbols below each diagram indicate accessible and missing required input directions. The purple two-row strip misses $XZ$ and $YZ$ despite its six spectators. The four-spectator bulk patch and three-spectator edge L cover all four directions. \textbf{c}, Simulated copies for cut-specific prediction (teal) and full reconstruction (navy), using the same three-row records and 65,536 shots per mean including calibration. \textbf{d}, Absolute second-R\'enyi entropy errors in millinats relative to the independently composed model channel [Eq.~\eqref{eq:fig5c-error}]. Each segment pairs a cut-specific estimate (filled circle) with a full fit (open square) for the same pulse and layout, indexed 1 or 2. Panels \textbf{c,d} show IBM Chicago model results. Supplementary Note~\ref{note:strip} gives the conditional finite-sample confidence intervals.}
\label{fig:5}
\end{figure*}

Figure~\ref{fig:5}a separates the output requirements of three cuts on an open \(4\times4\) graph. When both spins lie outside $A$, trace preservation leaves $\rho_A$ unchanged. A split cut requires three nonidentity output Paulis and an inside cut requires fifteen. Both use the same four input directions [Fig.~\ref{fig:5}b]. The bulk two-row strip covers four directions and omits the required \(XZ\) and \(YZ\) components. The tested straight-line and one-bend supports also miss required directions. A connected patch with four spectators is sufficient. At the open edge, three spectators arranged in an L-shaped support suffice because the missing boundary neighbours change the available stabilizers. These support conditions are exact for the ideal graph input. An explicit pair of channels gives identical data on a failed support but different target purities, showing that the failure cannot be remedied by collecting more samples.

For the split cut, the two IBM Chicago model comparisons use 75 independently sampled Pauli means for cut-specific prediction and 510 for full channel reconstruction, including input calibration in both counts. At 65,536 shots per mean, the corresponding simulated readout cost decreases from 33.4 million to 4.92 million copies. The inside cut uses 123 means, or 8.06 million copies [Fig.~\ref{fig:5}c]. Selecting cut-relevant correlators from common simulated three-row records isolates the resource savings at fixed measurement geometry. Across the two pulse--layout pairs, the cut-specific estimates give realized errors of \(0.54\)--\(0.79\) mnat for the split cut. For the inside cut, the error of the second cut-specific estimate is \(2.50\) mnat, compared with \(1.78\) mnat from full reconstruction [Fig.~\ref{fig:5}d]. Reference entropies follow from independently composed model channels. The conditional 95\% interval widths, incorporating sampling and input-direction uncertainty, range from 0.625 to 1.320 nat (Supplementary Note~\ref{note:strip}).

\begin{figure*}[!tp]
\centering\includegraphics[width=.70\textwidth]{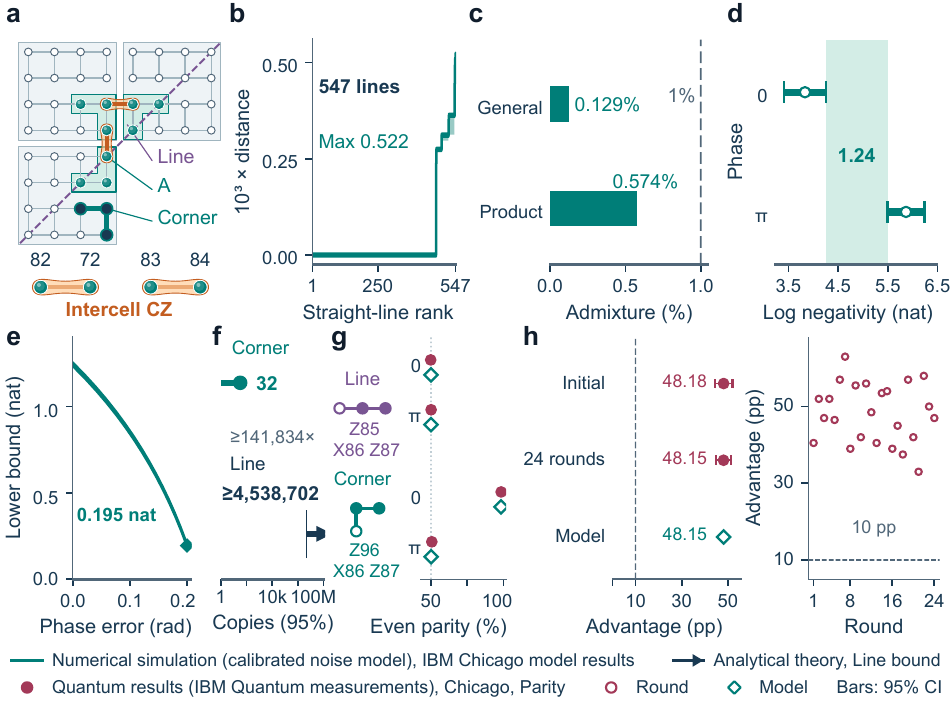}
\caption{Moving one readout site from a line to a corner reveals a phase response on IBM Chicago. \textbf{a}, Three linked 16-spin registers. Grey links depict the square-lattice layout; Supplementary Fig.~\ref{fig:s1} specifies the preparation graph. Teal shading marks $A$, purple dashes trace a candidate line and ochre links identify intercell CZ gates. \textbf{b}, Nominal line trace distances [Eq.~(\ref{eq:line-distance})] ranked separately for two calibrated models. The step gives the larger distance at each rank and shading spans both values. \textbf{c}, Sufficient admixture weights for exact line matching. Dashes mark the 1\% source tolerance. \textbf{d}, Endpoint intervals for logarithmic negativity [Eq.~(\ref{eq:negativity})] under source uncertainty. Open circles mark the family estimates and shading marks the 1.24-nat gap. \textbf{e}, The model lower bound on the gap falls to 0.195 nat at a phase deviation of 0.20 rad from $\pi$, allowing 1\% source admixture (Supplementary Note~\ref{note:copy}). \textbf{f}, For the calibrated nominal pair with labelled references, the corner rule reaches 95\% success at equal priors using 32 unknown copies. The lower bound of 4,538,702 copies for adaptive line measurements (arrow) is more than 141,834 times the corner budget [Eq.~(\ref{eq:line-copy-bound})]. \textbf{g}, Even parity at phases zero and $\pi$. Moving the open site from 85 to 96 preserves the two filled sites. Burgundy circles give IBM Quantum measurements (5,000 shots per circuit, 95\% Wilson intervals). The dotted line marks 50\%. \textbf{h}, Corner-minus-line contrast advantage in percentage points (pp) [Eq.~(\ref{eq:geometry-gap})]. Filled circles give the initial block and the mean of 24 randomized rounds, with 95\% shot-sampling and approximate 95\% round-level intervals, respectively. Open circles show individual rounds. Dashed guides mark 10 pp. IBM Chicago model results denote calibrated calculations in \textbf{b--f} and deterministic predictions for the initial block (open diamonds in \textbf{g,h}). The model-based entanglement bounds use the calibrated channels, source families and reference witnesses in Supplementary Notes~\ref{note:device} and~\ref{note:copy}.}\label{fig:6}
\end{figure*}

\subsection{A corner resolves a correlation missed by lines}

The cut-specific criterion identifies which correlation directions a measurement must resolve. We test this geometric distinction in a connected finite register. For mixed states, the target entanglement is quantified by the logarithmic negativity in Eq.~(\ref{eq:negativity}). To characterize the information available to a line observer, we use the trace distance between the reduced states on a line \(L\),
\begin{equation}
D_L(\rho,\sigma)=\frac12\|\rho_L-\sigma_L\|_1 .
\label{eq:line-distance}
\end{equation}
If \(D_L=0\), the two preparations give identical outcome statistics for every measurement on that line. A small but nonzero value means that they are distinguishable in principle, although resolving the difference may require many copies.

The finite-register diagnostic follows directly from the cluster-state stabilizers [Fig.~\ref{fig:1}d]. Before the phase pulse, the corner Pauli product is a graph stabilizer. At the driven endpoint, the controlled phase attaches an exterior \(Z\) to that stabilizer, causing the original product to have zero expectation. This identifies the terminal correlation that should respond to the phase. In the connected three-register layout [Fig.~\ref{fig:6}a], a straight line can extend across several cells and their bridges, yet the largest nominal trace distance across all 547 lines is only \(5.22\times10^{-4}\) [Fig.~\ref{fig:6}b]. The calibration model includes each native gate on its physical bond and the assignment response of each measured spin. Calibrated model stabilizer-witness bounds also imply a mixed-state entanglement increase in this layout and in the smaller register described in Supplementary Note~\ref{note:device}.

The nominal finite-register states have small, nonzero line trace distances. A nearby pair of source states has exactly matching line marginals. A small, oppositely signed correction to the two source families cancels every Pauli coefficient visible on any allowed line while preserving positivity. The product-preparable correction can be constructed using local preparations and shared classical randomness within the model. For the calibrated circuit models, admixtures of \(0.129\%\) for general corrections and \(0.574\%\) for product-preparable corrections suffice within the \(1\%\) tolerance [Fig.~\ref{fig:6}c]. The resulting states have identical complete density matrices on every maximal straight line, while independent bounds keep their logarithmic-negativity intervals disjoint even after the allowed preparation uncertainty is included [Fig.~\ref{fig:6}d].

A three-spin corner contains a correlation that distinguishes these source families. The protocol measures \(X\) at the elbow and \(Z\) on each arm, then records their joint parity. No straight line contains the full three-spin support. Under the calibrated readout and source assumptions, the corner-parity rule assigns the unknown preparation to one of two source families. Labelled reference preparations give disjoint negativity intervals for the families. The midpoint of the selected interval estimates the negativity with an absolute error bounded by half the interval width conditional on a correct decision.

For the nominal finite pair, the calibration model compares the corner and adaptive straight-line protocols at the same discrimination target and with the same separately supplied reference information. The corner decision uses 32 independent unknown copies. The fidelity converse gives a lower bound of 4,538,702 unknown copies for the adaptive line strategy, over 141,834 times the corner budget [Fig.~\ref{fig:6}f]. For the corrected pair, matching line marginals also give identical outcome distributions for adaptive line protocols at every copy count. Supplementary Note~\ref{note:copy} gives the resource accounting and the conditions for inferring negativity.

On IBM Chicago, moving one terminal readout site from a straight line to a corner reveals the phase response of the nominal preparations. The initial acquisition used 5,000 shots in each of four circuits. The line and corner protocols share the \(X\) and \(Z\) measurements on two sites and differ only in the third \(Z\)-measurement site [Fig.~\ref{fig:6}g]. The corner-minus-line phase contrast is 48.18 percentage points, with a 95\% shot-sampling interval of 44.34--52.02 percentage points under independent sampling. A further 19,200-shot acquisition used 24 temporally separated rounds with balanced randomized submission orders. The mean contrast was 48.15 percentage points, with an approximate 95\% round-level interval of 44.85--51.45 percentage points. All 24 round estimates exceeded the prespecified 10-point threshold [Fig.~\ref{fig:6}h]. The contrast cancels common additive probability shifts within each round, and the round-level interval characterizes variability across acquisition windows. The calibrated prediction of 48.15 percentage points agrees with the initial contrast within sampling uncertainty (Supplementary Note~\ref{note:device}). This experiment varies the measurement support at a fixed preparation and cut, complementing Fig.~\ref{fig:2}, which varies the cut at fixed preparations.

The calibrated source and reference-witness bounds give a logarithmic-negativity separation exceeding \(0.1948\) nat for phase deviations up to \(0.20\) rad and arbitrary source admixture up to \(1\%\) [Fig.~\ref{fig:6}e]. Throughout this window, the calibrated corner readout distinguishes the two source families. The observed parity advantage establishes geometric sensitivity to the phase-driven correlation, while the calibrated source and witness bounds quantify its entanglement implications. Supplementary Notes~\ref{note:device} and~\ref{note:copy} characterize the sensitivity of these bounds to unobserved cross-cut operations.

\section{Discussion}

Measurement geometry constrains entanglement inference by selecting which correlations an observer can access, while the target bipartition selects which correlations contribute to entanglement. Their interplay determines which entanglement information is accessible. A local gate in a bulk cluster state changes regional purity without changing any straight-line marginal, and the concatenated-code construction extends this obstruction to an arbitrary fixed line budget per copy. Conversely, even when a local modification can be detected, its entanglement response can change sign as the target boundary moves. Thus increasing the extent of a measurement does not necessarily recover the correlations relevant to a particular cut.

Specified dynamics provide additional information that can overcome some geometric restrictions. Connected local coherences capture the leading entangling amplitudes and the cubic correction to short-time entropy growth, while overlapping boundary interactions introduce nonadditive contributions beyond this regime. Resolving the cubic correction can require $t^{-4}$ shots per mean, and matching the fourth-order truncation error can require $t^{-6}$ (Supplementary Note~\ref{note:short}); the useful prediction regime is therefore governed by sampling precision as well as dynamical correlations. For a known input and an unrestricted local channel, Theorem~\ref{thm:cut} replaces the dynamical approximation with an exact condition on measured correlation directions. It shows that the orientation of the accessible subspace, not simply its dimension, determines whether regional purity is identifiable, allowing a substantial reduction in measurement requirements relative to full channel reconstruction.

The finite-register results connect this geometric principle to measurement cost: small line differences in the nominal calibrated states yield a large discrimination overhead, while nearby exactly line-matched model states exhibit separated negativity intervals. The 48.15-percentage-point corner advantage observed over 24 rounds on IBM Chicago demonstrates the practical value of changing the measurement support. These findings motivate protocols designed around the correlations relevant to a target observable. Intersecting lines, bent paths and narrow two-dimensional patches can recover directions missed by individual lines, with their sufficiency for regional purity governed by the cut-specific criterion for a known input.

\section*{ACKNOWLEDGMENTS}\label{sec}
We acknowledge the use of IBM Quantum services for this work.
The views expressed are those of the authors and do not reflect
the official policy or position of IBM or the IBM Quantum team.
The computational work for this article was partially performed
on resources of the National Supercomputing Centre (NSCC),
Singapore (\url{https://www.nscc.sg}).
OpenAI's GPT-6.3 Astra was used to assist with language editing
and manuscript polishing.

\section*{Data availability}
The data supporting the findings of this study are available from the corresponding author upon request.

\section*{Code availability}
The code supporting the findings of this study is available from the corresponding author upon request.

\let\originalbibfont\bibfont
\renewcommand{\bibfont}{\small\linespread{0.97}\selectfont}
\bibliography{references}
\clearpage
\let\bibfont\originalbibfont
\appendix
\onecolumngrid
\begin{center}{\Large\bfseries Supplementary Information}\\[4pt]
{\large Measurement Geometry and the Identifiability of Quantum Entanglement}\end{center}
\renewcommand{\theHfigure}{supp.\arabic{figure}}\setcounter{figure}{0}\renewcommand{\thefigure}{S\arabic{figure}}
\setcounter{equation}{0}\renewcommand{\theequation}{S\arabic{equation}}
% --- Inlined content: supplement.tex (including support-proof.tex and methods-detail.tex) ---
A spatially restricted measurement determines the entanglement of a selected region only when the accessible correlations, together with any assumptions about the preparation or dynamics, fix the reduced-state information relevant to that cut. The Supplementary Information develops the constructions and bounds used in the main text. Supplementary Note~\ref{note:code} establishes the straight-line obstruction, its finite-boundary limitations, and the dependence of the entanglement response on the target cut. Notes~\ref{note:short}--\ref{note:controls} derive the short-time coherence estimate, analyze replica and loop contributions, and quantify its breakdown beyond the short-time regime. Supplementary Note~\ref{note:strip} proves the cut-specific purity criterion and compares reduced readout with full channel reconstruction. Notes~\ref{note:device} and~\ref{note:copy} specify the IBM circuit, calibration model, acquisition protocol, copy costs, and conditional entanglement bounds. Supplementary Note~\ref{note:cut-figures} collects finite-layout and diagonal-cut controls. Throughout, we distinguish exact absence of information from a nonzero but experimentally costly signal.

For a region \(A\), the reduced purity and second-R\'enyi entropy are \(P_A=\tr(\rho_A^2)\) and \(S_2(A)=-\ln P_A\). For mixed states, we use the logarithmic negativity \(E_{\mathrm N}(A)=\ln\|\rho^{T_A}\|_1\), where the partial transpose acts on \(A\). Unless stated otherwise, a signed change in negativity means the value after the edit minus the value before the edit for the same target region. The line trace distance is one half of the trace norm of the difference between the two reduced states on that line; it vanishes exactly when the line marginals coincide.

\paragraph*{Evidence supporting the main figures.}

\begin{center}
\begin{tabular}{lp{0.76\textwidth}}
\hline
Figure & Basis of the results \\
\hline
\ref{fig:1} & Ideal graph-state and code constructions. The finite-layout circuit illustrates the corner observable. \\
\ref{fig:2} & Graph-state theory, analytic dephasing and copy bounds, and exact numerical spectra. \\
\ref{fig:3} & Chicago calibration-model calculations and independent ideal entropy or loop references. \\
\ref{fig:4} & Noiseless circuit calculations and exact boundary contraction; panel f uses simulated sampling with bounded perturbations. \\
\ref{fig:5} & Ideal-graph support calculation in a,b; IBM Chicago model results in c,d. \\
\ref{fig:6}a--f & Layout and information-theoretic bounds, with calibrated model data and reference-witness assumptions where indicated. \\
\ref{fig:6}g,h & IBM Quantum parity measurements and derived contrasts. Model predictions refer to the initial block. \\
\hline
\end{tabular}
\end{center}

\section*{Supplementary Note 1. Straight-line measurements and entanglement identifiability}
\refstepcounter{suppnote}\label{note:code}

Marginal reconstruction depends on both the allowed state family and the reduced density matrices that are available. For some families of pure states, a suitable collection of local marginals determines the global state \cite{jones,wyderka}; deciding whether an arbitrary collection of candidate marginals is mutually consistent is a different problem \cite{liu}. Our question is more targeted: do spatially restricted measurements determine the entanglement across a specified cut? The construction below shows that they need not, even when the observer can perform an arbitrary joint measurement on every accessible line.

\paragraph*{Information-theoretic meaning of identifiability.}
Let \(\mathcal C\) denote the allowed family of preparations and dynamics, and let \(\mathcal M\) denote the family of accessible measurement supports. For a state or evolution \(u\in\mathcal C\), write \(\mathcal D(u)\) for the complete collection of outcome distributions obtainable using \(\mathcal M\), including all sampled times and all allowed measurement settings. Two candidates are observationally equivalent when they produce the same data, \(\mathcal D(u)=\mathcal D(v)\). For a fixed target region and time, the remaining ambiguity in the second-R\'enyi entropy is
\[
\Delta(\mathcal D)=
\sup_{\substack{u,v\in\mathcal C\\
\mathcal D(u)=\mathcal D(v)=\mathcal D}}
\left|S_2^u(A)-S_2^v(A)\right|.
\]
The supremum is taken over all admissible states consistent with the same observed data. If this diameter is zero, the target entropy is identifiable within the promised state family. If it is nonzero, no estimator can determine the entropy exactly from those data alone. Under absolute-error loss, the best worst-case estimate is the midpoint between the largest and smallest compatible values, and its worst-case error is one half of the diameter. Evaluating the midpoint requires optimizing over all data-compatible states and can be computationally difficult.

The distinction between exact and approximate data is important. If two states have exactly equal reduced density matrices on every allowed support, no number of repetitions can distinguish them using that measurement family. If the reduced states are only close, repeated sampling can in principle resolve the difference. The sample cost is governed by the distinguishability of the outcome distributions.

\paragraph*{A five-spin code hides one logical qubit from every line.}
We use the five-qubit code with stabilizer generators
\[
XZZXI,\qquad IXZZX,\qquad XIXZZ,\qquad ZXIXZ,
\]
and logical operators
\[
Z_{\rm L}=ZZZZZ,\qquad X_{\rm L}=XXXXX.
\]
This five-spin code encodes one logical qubit~\cite{laflamme} and corrects any two erasures~\cite{knilllaf,grassl}. The relevant consequence is that an operator supported on any set of at most two physical spins acts as a scalar within the code space. If \(V\) is the encoding isometry and \(O\) is such an operator, then
\[
V^\dagger O V=c(O)I_{\rm L}.
\]
Thus the reduced density matrix on any two erased sites is independent of the encoded logical state. The same statement holds for any smaller subset.

Place the five physical sites at positions chosen so that no straight line contains three of them. One convenient geometric construction uses five points on a quadratic curve over the finite field with five elements. A nonvertical line intersects a quadratic at no more than two points. A real collinear triple would also be collinear after reducing its integer coordinates modulo five, so it is excluded by the finite-field construction; the five distinct horizontal coordinates exclude a vertical triple. The placement therefore ensures that every straight line intersects a code cell in at most two physical sites.

An arbitrary measurement performed jointly on all sites of a line can be expanded as a linear combination of tensor products of operators acting on the intersections with individual code cells. Each such block operator has support on at most two sites and therefore compresses to a scalar on the logical subspace. The complete line marginal is consequently independent of the logical state, even when the logical qubits in different cells are entangled with one another. In contrast, a bipartition that contains complete code cells factorizes the encoding as \(V_A\otimes V_{\bar A}\). Its nonzero Schmidt coefficients are then exactly the Schmidt coefficients of the encoded logical state. Entangling logical qubits can therefore change the entropy across this cut without changing any straight-line marginal.

For example, evolving two logical \(|+\rangle_{\rm L}\) states under a logical \(Z_{\rm L}Z_{\rm L}\) interaction produces a single-logical-qubit reduced state with eigenvalues
\[
\frac{1\pm\cos(2\theta)}{2}.
\]
The corresponding entropy changes with the logical interaction angle \(\theta\), while every line marginal remains fixed. Disjoint logical pairs contribute additively to the entropy. Each logical interaction is represented physically by a finite-support Pauli string. Both alternatives can be prepared from a common physical product state by applying the same local encoding circuit before the logical quenches diverge.

\paragraph*{A fixed measurement budget and more general curves.}
The construction extends to any fixed budget of \(k\ge1\) lines on each fresh copy. Count the base five-qubit code as level \(r=1\). At each further level, replace each physical qubit of the outer code by an encoded block. The resulting parameters are \([[5^r,1,3^r]]\). The number of sites increases by a factor of five at each level. A nontrivial logical Pauli must act nontrivially on at least three blocks, and a minimum-weight outer logical Pauli can be implemented using a minimum-weight representative on each of those blocks. Thus the distance increases by a factor of three at each level~\cite[Ch.~6]{gottesmanStabilizerThesis}.

Place the \(5^r\) sites of each cell at distinct integer points \((j,j^2)\). Any straight line meets the parabola at at most two points within that cell. A line may meet several cells, but the union of at most \(k\) lines still contains at most \(2k\) sites from each cell. Choose \(r=1+\lfloor\log_3(2k)\rfloor\), so \(2k<3^r\) and every such subset is a correctable erasure. The operator expansion across cells used above then applies to an arbitrary joint measurement on the full union, including for entangled logical inputs. Classical adaptation of the line choices between fresh copies leaves their statistics independent of the encoded state.

For this choice of \(r\), the spin count per cell satisfies \((2k)^{\log_3 5}<5^r\le5(2k)^{\log_3 5}\), so it is \(\Theta(k^{\log_3 5})\). This count concerns the concatenated construction. Both the number of sites and the spatial extent of the chosen placement stay finite as the full lattice grows at fixed \(k\). The entanglement across a cut separating complete cells remains that of the encoded logical state.

A related construction applies to curves defined by algebraic equations of bounded degree. For curves of degree at most \(d\), place the sites at \((x,x^{d+1})\) for distinct integer values of \(x\). Restricting a nonzero polynomial of total degree at most \(d\) to these points gives a nonzero polynomial in \(x\) of degree no larger than \(d(d+1)\). Such a polynomial has at most \(d(d+1)\) roots. A code whose distance exceeds \(k d(d+1)\) therefore hides the logical information from any fixed collection of \(k\) such curves, including circles. The construction bounds access to a fixed number of exact curve supports of bounded degree per copy, allowing classical adaptation between fresh copies. For each fixed line or curve budget in this measurement model, the construction yields a preparation family whose target entanglement remains unidentifiable.

% --- Inlined content: support-proof.tex ---
\paragraph*{Why an arbitrarily long straight line remains blind.}
A cluster state on the square lattice is stabilized by the operators
\[
K_{x,y}=X_{x,y}
\prod_{(x',y')\sim(x,y)}Z_{x',y'}.
\]
A reduced density matrix on a set of sites is determined by those products of stabilizer generators whose complete Pauli support lies inside that set. To show that a straight line cannot detect the driven gate, it is therefore enough to prove that no nonidentity product of cluster generators has support entirely inside the line together with the driven bond.

Let \(F\) be the set of sites at which a stabilizer generator is included in such a product. Represent this finite set by a Laurent polynomial \(f(x,y)\) over the binary field. The \(Z\)-operators generated on the odd neighbourhood of \(F\) are represented by
\[
(x+x^{-1}+y+y^{-1})f(x,y).
\]
The support of the product contains the centre set \(F\) and the sites in this odd neighbourhood. In any direction for which each factor has a unique extremal point, the product of the extremal monomials cannot cancel. The convex hull of the support is therefore the Minkowski sum of the convex hulls of the factors. By continuity, its width along a unit normal vector \(n=(n_x,n_y)\) is at least
\[
2\max(|n_x|,|n_y|).
\]
By contrast, a finite segment of a straight line together with the driven bond can extend away from that line by at most one nearest-neighbour step, giving a width no larger than \(\max(|n_x|,|n_y|)\) in the corresponding normal direction. The two support conditions are incompatible. Thus no nonidentity cluster stabilizer is contained in the line together with the driven bond.

If the line intersects the driven bond, the reduced state on the line enlarged by the two bond sites is consequently proportional to the identity on the relevant support and is invariant under a unitary acting on that bond. Tracing out the extra bond site or sites leaves the original line marginal unchanged. If the line does not intersect the driven bond, its marginal is unchanged by locality. The argument applies to every finite segment of every straight-line direction. It therefore also applies to arbitrarily long lines on the infinite lattice, because every finite-support measurement is contained in some finite segment.

The line results concern a measurement on a fresh copy, with arbitrary joint operations allowed within the chosen line. They do not allow coherent operations that combine different copies or measurements whose support bends across several rows on the same copy.
% --- End inlined support-proof.tex ---

\paragraph*{Purity gain under the bulk bond phase.}
For the four-site target in Fig.~\ref{fig:1}a,b, the only nonidentity Pauli expectations that can become nonzero under the bond phase are the internal $X$- and $Y$-centred strings with the three spectator $Z$ factors. This follows from the stabilizer-support test on the target enlarged by the exterior endpoint. Their squared expectations sum to $\sin^2(\phi/2)$: the controlled phase gives components $(1-\cos\phi)/2$ and $\pm\sin\phi/2$, respectively. Pauli orthogonality therefore gives $P_A=[1+\sin^2(\phi/2)]/16$, yielding the two endpoint purities in Fig.~\ref{fig:1} and the curve in panel e.

\paragraph*{Open boundaries and correlated dephasing.}
For odd open square lattices with an edited central horizontal bond, the two corner-to-corner diagonals through its central endpoint can reveal the edit. A binary nullspace calculation tests whether a product of vertex stabilizers is contained in a candidate line. For each revealing diagonal, the unedited state has one nonidentity diagonal stabilizer with an \(X\) component on all \(L\) sites. The edited line is maximally mixed. Independent \(Z\) flips with probability \(p\) therefore attenuate the maximum line trace distance to \((1-2p)^L/2\). Under independently drawn blockwise \(Z\) flips the attenuation instead counts blocks with odd intersection size. For \(L=49\) and \(p=0.10\), independent flips give a distance of \(8.92\times10^{-6}\) and a four-spin cut log-negativity gap of 0.4824 nat. Independent \(2\times2\) block flips at the same rate leave a maximal line distance of 0.4 in this geometry. The log negativity for independent flips follows from the graph-basis partial transpose after removing CZ gates within either side. With correlated flips, spectator spins can store error information. Tracing them out gives a lower bound on the negativity, while revealing the flip pattern gives an upper bound by convexity of the partial-transpose norm. An explicit nine-spin calculation verifies these inequalities.

\paragraph*{Changing the target cut for a fixed pair of preparations.}
Figure~\ref{fig:2} compares the intact nearest-neighbour cluster state on an open square of odd side $L$ with the state obtained by deleting the centre-to-east bond. The region $A$ can change while these two states and their measurement statistics remain fixed. For a pure graph state, the logarithmic negativity in Eq.~(\ref{eq:negativity}) is $(\ln 2)\operatorname{rank}_{\mathbb F_2}M$, where $M$ is the cross-cut adjacency matrix~\cite{hein}. If the bond lies within either side, its removal is a local unitary relative to the cut. This remains true after any shared distribution of post-preparation Pauli-$Z$ errors, since those errors commute with the removed gate.

When the bond crosses the cut, write its deletion over $\mathbb F_2$ as $M\mapsto M+uv^{\mathsf T}$, with $u$ and $v$ the unit vectors of the endpoints. The rank increases by one if $u$ lies outside the column space and $v$ outside the row space. It is unchanged when exactly one belongs to its corresponding space. If both belong, the rank decreases by one when $v^{\mathsf T}x=1$ for a solution of $Mx=u$, and is unchanged otherwise. The pairing is independent of the solution because $v$ belongs to the row space. These statements follow by reducing $M$ to an identity block and a zero block. In the inside--inside case, $I+uv^{\mathsf T}$ in the transformed identity block has a one-dimensional kernel exactly when the pairing is one. An exterior component of only one endpoint leaves the rank unchanged, whereas two exterior components add one independent row and column.

A region with a single left-to-right transition per row has a forest of crossing edges. The highest row of any putative cycle would contain a horizontal crossing edge with both endpoints continuing downwards. The next row would then place the left endpoint outside and the right endpoint inside, contradicting the left-prefix condition. The binary adjacency rank of a bipartite forest equals its maximum matching size. A matching selects a square minor with a unique perfect matching, since two perfect matchings would give an alternating cycle. Conversely, a nonzero minor implies a matching. Deleting one edge therefore reduces the rank exactly if every maximum matching uses it. This explains the exhaustive check of $15{,}625$ such cuts on the $7\times7$ square, with $8{,}649$ decreases and $6{,}976$ equalities.

\paragraph*{Fixed-size crossing components with independent dephasing.}
Remove all gates within each side of the cut. These local unitaries commute with post-preparation $Z$ noise. For independent errors, the state then factors across the connected components of the crossing graph, and the logarithmic negativities add. Thus only the component touched by the edited edge contributes to Eq.~(\ref{eq:cut-change}).
For the vertical cut, the intact component is a Bell pair up to local unitaries. Under independent flips of probability $p$, its largest Bell-basis population is $(1-p)^2$ for $0\le p\le 1/2$. The edited component is separable. Consequently,
\[
\Delta E_{\mathrm N}=-\ln\max\{1,2(1-p)^2\}.
\]
This result also holds for a strip at least two columns wide ending at the bond and for deformations that preserve the side of every neighbour of its two endpoints. The horizontal cut lies within the exact zero case. In a one-column strip, the edit changes a three-spin star into a single edge and an isolated site. The resulting difference is $-0.011050$ nat at $p=0.10$.

In the nine-site cross, the centre of the cross is one lattice step south and one step east of the central endpoint of the edited bond. Its arms each extend by two sites. For odd $L\ge9$, both regions are connected. The perimeter of the $3\times3$ square around the cross centre is an isolated alternating cycle of eight crossing edges. Taking the bond out changes the crossing cycle to an eight-spin path. The adjacency between the two sides changes from $I+P$ with $P$ the cyclic shift to a full-rank triangular matrix up to row and column permutations. Its rank increases from three to four in the clean case.

For any one crossing component with $n$ sites and independent flips, the graph-basis partial-transpose spectrum is the transform~\cite{heinDecoherence}
\begin{equation}
\lambda_y =
2^{-n}\sum_{x\in\{0,1\}^n}
(-1)^{x\cdot y+\sum_{(i,j)\text{ crossing}}x_i x_j}
(1-2p)^{|x|},
\qquad
E_{\mathrm N}=\ln\sum_y |\lambda_y|.
\label{eq:cut-spectrum}
\end{equation}
Here $x$ selects graph stabilizer generators, $y$ labels the graph-basis eigenvectors and $|x|$ counts selected generators. The quadratic sign counts the parity of $Y$ factors on the transposed side. Independent dephasing multiplies each selected generator's $X$ or $Y$ by $1-2p$. This calculation gives $\Delta E_{\mathrm N}=+0.375830$ nat at $p=0.10$ and a zero near $p=0.231007$. A separate construction of the eight-spin density matrices, dephasing their computational-basis entries and transposing the selected subsystem, agrees with the graph-basis calculation to $10^{-12}$ in logarithmic negativity.

\paragraph*{Which line measurements can see the bond deletion?}
The $X$ or $Y$ sites of a product of graph stabilizer generators are exactly the selected generator centres. A line-supported stabilizer therefore selects only sites on the line and requires even adjacency to that selection at every site outside it. For a horizontal or vertical line, a perpendicular neighbour constrains each selection bit; an affected interior site has a second perpendicular neighbour if the bond removal eliminates the first constraint. For a primitive direction with Manhattan step at least three, an off-line nearest neighbour sees at most one selection bit. Each affected site retains one such neighbour after deletion. For slopes $\pm1$, the two off-line neighbours shared by consecutive sites impose equality of their selection bits. At least one of those two constraints survives a single deletion. An incomplete diagonal has an unpaired constraint at its noncorner ends, so no nonzero selection survives there. On each of the two full diagonals the intact state admits the all-one selection, and removing the centre bond destroys it by changing the parity at an off-diagonal neighbour.

Thus the only informative line reductions of these endpoint states are $[I+\delta_\ell Q]/2^L$ and $I/2^L$ on a full diagonal $\ell$, where $Q$ is its all-$X$ stabilizer and $\delta_\ell$ is the mean sign of the $Z$-error parity on it. Their trace distance is $|\delta_\ell|/2$. Measuring parity gives a binary bias of magnitude $|\delta_\ell|$. The relative entropy between the biased distribution and its fair-coin reference is at most $\delta_\ell^2$ by the chi-square bound. No other measurement on that diagonal can increase it, by data processing. The chain rule applied to the full outcome transcript therefore yields a bound of $N\delta^2$ for $N$ independent copies, with $\delta=\max_\ell|\delta_\ell|$, even when line choices and POVMs adapt to preceding classical outcomes. For equal priors, 5\% error requires total variation at least $0.9$, hence $N\ge1.62/\delta^2$ by Pinsker's inequality. Repeating the most informative parity measurement and thresholding at the midpoint gives error at most $\exp(-N\delta^2/8)$ by Hoeffding. The operator $X_c Z_n Z_w Z_s$ on the four-site branched support has expectation zero in the intact state and $1-2p$ in the edited state. The same binary bounds therefore apply to this readout with $\delta=1-2p$.

If the readout must follow a simple nearest-neighbour path, the four active sites can be covered by the path from north through northwest and west to the centre and south. The northwest site carries the identity. The off-support parity test rules out all simple paths of at most four sites through either edited endpoint. We checked $L=5,7,9,11$ by growing paths from those endpoints. For larger sizes the relevant paths and all their parity equations are contained in the unchanged radius-four neighbourhood.

\paragraph*{Independent and paired flips at matched single-site error.}
For independent elementary error events on sets $B_j$ with event probabilities $q_j$, the signed coefficient of a diagonal is $\prod_{j:\,|B_j\cap\ell|\text{ odd}}(1-2q_j)$. In the independent single-site model this is $(1-2p)^L$ on both diagonals. For the paired model, pair adjacent sites along diagonals of one orientation and keep the two endpoints of the edited bond unpaired. Pair separately on either side of each forced unpaired site. At odd sizes $L=1\pmod4$, the protected full diagonal has only its centre unpaired. Give each unpaired site its own flip of probability $p$. Each paired site has a residual independent flip of probability $r$ and a flip shared with its partner of probability $(p-r)/(1-2r)$, with $0\le r\le p$. The resulting marginal single-site probability remains $p$. The protected diagonal has $\delta=(1-2p)(1-2r)^{L-1}$ because only individual flips change its parity. The other full diagonal intersects at most one site of any pair and has $\delta=(1-2p)^L$. The endpoints' noises are independent of each other and of the remaining sites, so the vertical Bell-pair contribution and the four-spin expectation gap are the same in all three models shown in Fig.~\ref{fig:2}d. These bounds concern one line per copy, with classical adaptation allowed.

\paragraph*{Diagonal cut and finite-size negativity differences.}
The target on and below the line $x+y=L-1$ leaves a single alternating crossing path of $2L-1$ spins. The edit breaks it into paths of $L-1$ and $L$ spins. Each outside vertex was linked to two successive inside vertices. Leaf elimination in the open path, and separately in the two paths after deletion, proves that the $L-1$ outside columns of the adjacency are independent in both cases. The clean gap is thus zero. With independent flips, the signed summation in Eq.~(\ref{eq:cut-spectrum}) can be propagated for a path by appending one site at a time. For $a=1-2p$, appending a basis sign $s=\pm1$ maps a pair of partial sums $(v,w)$ to $(v+w,sa(v-w))$. Starting at $(1,0)$, take the mean of the absolute terminal sum over all sign sequences. This mean equals the trace norm in Eq.~(\ref{eq:negativity}). Add the logarithmic negativities of the two edited paths to evaluate the difference.

We bound the mean by propagating a homogeneous convex function on a uniform angular mesh. Between adjacent unit vectors the interpolant uses positive sine weights, so it bounds the convex function from above. Extrapolation from each neighbouring cell bounds it from below. The largest relative loss across a cell is bounded by the harmonic combination of the two curvature increments divided by the smaller endpoint value. Accumulating this loss under the positive transfer, with floating-point padding, gives the numerical intervals in Fig.~\ref{fig:diagonal-cut}. Direct evaluation of Eq.~(\ref{eq:cut-spectrum}) checks all path lengths through 17 spins. The 16,384- and 65,536-direction meshes give intersecting intervals at all common sizes for $p=0.10$. The refined interval for $\Delta E_{\mathrm N}$ at $L=1281$ is $[-0.101858,-0.101580]$ nat. The scan establishes a nonzero difference at the reported sizes and leaves the infinite-size limit open.

\section*{Supplementary Note 2. Short-time entanglement growth from local coherences}
\refstepcounter{suppnote}\label{note:short}

This note derives the short-time relation used in the local entropy estimates and explains why the connected coherence improves on the leading quadratic approximation. We consider evolution from an initially unentangled product state, rather than the entangling power averaged over different product inputs \cite{zanardi}. At short times, entanglement is generated by amplitudes that simultaneously excite degrees of freedom on both sides of the cut \cite{yang,cresswell}. At later times, correlations spread beyond the local processes controlling this initial growth, as in many-body quenches and random-circuit dynamics \cite{calabrese,kim,nahum,zhou}.

\paragraph*{The leading entangling amplitudes.}
Consider a bipartition \(A\cup B\), with \(B=\bar A\), and an initial product state \(|0_A\rangle|0_B\rangle\). We choose local bases so that these states are denoted by \(|0_A\rangle\) and \(|0_B\rangle\). Define the projectors onto the subspaces orthogonal to the initial states,
\[
Q_A=I_A-|0_A\rangle\langle0_A|,\qquad
Q_B=I_B-|0_B\rangle\langle0_B|.
\]
Under a short evolution \(e^{-itH}\), the first-order correction to the wavefunction is \(-itH|0_A0_B\rangle\). Terms that excite only \(A\), or only \(B\), can be removed to first order by local unitaries acting separately on the two sides. Such local rotations do not change the entanglement across the cut. After removing these terms and an overall phase, the only first-order amplitudes relevant to entanglement are
\[
-it\langle u_Av_B|H|0_A0_B\rangle,\qquad
u_A\ne0,\quad v_B\ne0.
\]
The total probability outside the dominant Schmidt component is therefore
\[
t^2\left\|(Q_A\otimes Q_B)H|0_A0_B\rangle\right\|^2+O(t^3).
\]
The smaller Schmidt probabilities contribute to the purity at fourth order, so the second-R\'enyi entropy is
\begin{equation}
S_2(A)=2t^2
\sum_{\substack{u_A\ne0\\v_B\ne0}}
\left|\langle u_Av_B|H|0_A0_B\rangle\right|^2
+O(t^3).
\label{eq:s2-first-order}
\end{equation}
This expression identifies the physical source of the leading entanglement: amplitudes that create an excitation on each side of the cut.

For a Hamiltonian made of two-site terms, a single term that crosses the cut creates an excitation on one site \(i\in A\) and one site \(j\in B\). In the preparation basis, the relevant transition amplitude is the matrix element of \(|1_i1_j\rangle\langle0_i0_j|\). Since
\[
\sigma_i^+=\frac{X_i+iY_i}{2}=|0_i\rangle\langle1_i|,
\]
the two-site transition can be accessed through the complex coherence of \(\sigma_i^+\sigma_j^+\). The connected part of this coherence is
\begin{equation}
K_{ij}=
\langle\sigma_i^+\sigma_j^+\rangle
-\langle\sigma_i^+\rangle\langle\sigma_j^+\rangle .
\label{eq:supp-connected}
\end{equation}
The subtraction removes the product of independent one-site coherences. It is the quantum analogue of a connected correlation function: it isolates the part that cannot be explained by separate local rotations of the two spins.

For an initial product state and a two-body Hamiltonian, the leading short-time contribution can consequently be written as
\begin{equation}
S_2(A)=2\sum_{\substack{i\in A\\j\in B}}|K_{ij}|^2+O(t^4),
\label{eq:s2-connected}
\end{equation}
where the sum is over the interaction pairs that cross the cut. The expansion describes the short-time contribution of the crossing interaction pairs. If the relevant matrix elements vanish, higher-order processes can become the leading source of entanglement. More general interactions can also create crossing excitations whose support is not captured by a single two-site probe.

\paragraph*{Why the connected coherence retains the cubic correction.}
The improvement of the connected estimator can be seen directly from the wavefunction amplitudes. Write the evolved state as
\[
|\psi(t)\rangle=\sum_S c_S(t)|S\rangle,
\]
where \(S\) is the set of spins flipped relative to the initial product state. Choose the overall phase so that \(c_\varnothing\) is real and positive near \(t=0\). For a Hamiltonian containing at most two-body terms, amplitudes with more than two flipped spins begin at order \(t^2\); every nonempty one-spin or two-spin amplitude is at most order \(t\), while \(c_\varnothing=1+O(t^2)\) after the removable phase has been chosen.

Arrange the amplitudes into a coefficient matrix \(M\), with row labels specifying configurations in \(A\) and column labels specifying configurations in \(B\). The purity is
\[
P_A=\tr[(MM^\dagger)^2].
\]
The Cauchy--Binet identity gives \(1-P_A\) as twice the sum of the squared moduli of the two-by-two minors of \(M\), counting each pair of rows and columns once. At leading order, a minor contributes only when one corner is the vacuum amplitude \(c_\varnothing\) and the opposite corner is the amplitude \(c_{ij}\) for a pair of flips joined by a Hamiltonian term crossing the cut. The corresponding determinant is
\[
D_{ij}=c_\varnothing c_{ij}-c_i c_j.
\]
Every other minor has squared magnitude of order \(t^4\) or smaller.

The connected coherence in Eq.~(\ref{eq:supp-connected}) has the same leading amplitude. Expanding its two terms in the computational basis gives
\[
\langle\sigma_i^+\sigma_j^+\rangle
=c_\varnothing^*c_{ij}+O(t^3),\qquad
\langle\sigma_i^+\rangle\langle\sigma_j^+\rangle
=c_i c_j+O(t^3),
\]
with the phases fixed by the same convention. Thus \(K_{ij}=D_{ij}+O(t^3)\), and the difference between their squared magnitudes begins only at fourth order. Taking the logarithm to obtain \(S_2\) does not change this order. This is why the connected estimator captures the cubic correction that is absent from the purely quadratic transition-amplitude estimate.

We checked this statement by direct propagation of disordered two-body Hamiltonians. The open-boundary benchmark uses independent small-lattice realizations, while the periodic control repeats a small unit cell across the system. The periodic protocol probes a fixed pair of bonds; the inhomogeneous calculation includes every distinct bond crossing the cut. Across the combined mask and time set, the connected estimate exhibits a more rapidly decreasing error than the quadratic estimate. The two sampled times provide a convergence diagnostic; estimating an asymptotic exponent would require a time sweep.

\paragraph*{A size-independent short-time interval.}
The preceding expansion is for a fixed finite system. To show that its range need not shrink as the cut grows, we establish a conservative bound for bounded-degree, finite-range two-body Hamiltonians. Combine repeated terms acting on the same pair. Assume that after this grouping every term has norm at most \(J>0\), no site belongs to more than \(\nu\) terms, and the graph whose vertices are Hamiltonian terms and whose edges connect overlapping supports has maximum degree \(D\). Let \(m=|\partial A|\) be the number of interaction pairs crossing the bipartition. Define
\[
r=\min\left\{
\frac{\log\!\left[1+\{10e(D+1)\}^{-1}\right]}{4J},
\frac{1}{4\nu J}
\right\}.
\]
For \(|t|<r\), the difference between the exact entropy and the connected-coherence estimate obeys
\begin{equation}
\left|S_2(A)-2\sum_{(i,j)\in\partial A}|K_{ij}|^2\right|
\le
\frac{801m(|t|/r)^4}{1-|t|/r}.
\label{eq:uniform-bound}
\end{equation}
The conservative bound certifies a uniform short-time interval: its error scales with the number of cut terms and \(r\) depends on local interaction parameters. The circuit benchmarks quantify crossover behaviour at finite pulse durations.

The proof uses a linked-cluster expansion of the two-copy expression for the purity. Let \(T_A\) swap region \(A\) between two copies, and define
\[
G=H^{(1)}+H^{(2)},\qquad G'=T_A G T_A.
\]
Write \(\langle\cdot\rangle_{0,2}\) for the expectation in the doubled initial product state. Since this input is invariant under \(T_A\), the entire function \(P_A(z)=\langle e^{izG}e^{-izG'}\rangle_{0,2}\) equals the purity at real time. For a set \(Q\) of physical Hamiltonian labels, let \(F_Q(z)\) be the same expectation with both generators restricted to \(Q\). Define the exact-support coefficient of a set \(P\) by \(w(P)=\sum_{Q\subseteq P}(-1)^{|P|-|Q|}F_Q(z)\). The product input and disjoint spin supports imply that \(w(P)\) factors across the connected components of \(P\) in the interaction graph. Summing these coefficients therefore writes \(P_A(z)\) as the partition function of connected label sets, compatible when they are disjoint and share no graph edge.

A connected set that contains no interaction crossing the cut has zero activity. In that case the two-copy generators agree on the set, so the restricted echo is unity and the inclusion--exclusion subtraction cancels its contribution. Every contributing cluster therefore contains a crossing term, so the bound on log purity scales with the number \(m\) of crossing terms.

The number of connected sets of \(n\) labels containing a specified label is at most \([4(D+1)]^{n-1}\), by counting rooted plane spanning trees and their embeddings. In the two exponential series, inclusion--exclusion retains exactly those words in which every label of \(P\) appears in at least one exponential. Each labelled generator in either exponential has norm at most \(2J\). Summing the absolute bounds over multiplicities in the two exponentials gives \(|w(P)|\le u^{|P|}\), where \(u=e^{4J|z|}-1\). Hence, for each label \(b\) and \(|z|\le r\),
\[
\sum_{P\ni b}|w(P)|e^{|P|}
\le \frac{eu}{1-4(D+1)eu}\le \frac{1}{6(D+1)}.
\]
An incompatible polymer must touch the closed neighbourhood of a label of \(P\). The corresponding sum over incompatible polymers is therefore at most \(|P|/6\). This verifies the Koteck\'y--Preiss criterion with size function \(|P|\)~\cite{kp}. The pinned-cluster bound also applies to a test polymer of zero activity, incompatible exactly with polymers containing \(b\) and assigned size function value one. The criterion holds for the test polymer by the rooted bound above, and its cluster bound is one. Every cluster of nonzero weight contains at least one cut label. Summing the pinned bound over those labels gives
\[
|\log P_A(z)|\le m
\]
throughout the chosen complex-time disk. The logarithm is taken on the analytic branch connected continuously to \(P_A(0)=1\).

To continue the estimator, define \(L_O(z)=\langle e^{izH}Oe^{-izH}\rangle_0\) for any fixed operator \(O\), with expectation in the initial product state. This is entire in finite volume. Define
\[
K_{ij}^{(\pm)}(z)=L_{\sigma_i^\pm\sigma_j^\pm}(z)
-L_{\sigma_i^\pm}(z)L_{\sigma_j^\pm}(z),
\qquad \sigma_i^-=(\sigma_i^+)^\dagger.
\]
Hermiticity of \(H\) gives \(L_{O^\dagger}(z)=\overline{L_O(\bar z)}\). Thus \(K_{ij}^{(-)}(z)=\overline{K_{ij}^{(+)}(\bar z)}\) is holomorphic, and \(K_{ij}^{(+)}(z)K_{ij}^{(-)}(z)\) equals \(|K_{ij}(t)|^2\) on the real axis.

For a norm-one operator supported on at most two sites, after \(j\) nested commutators each contributing word has support on at most \(2+j\) sites and can couple to at most \(\nu(2+j)\) further terms. Each commutator contributes at most \(2J\) in norm. Dividing by \(\ell!\) gives the order-\(\ell\) bound \((\ell+1)(2\nu J|z|)^\ell\). For \(|z|\le r\), the series is bounded by its sum at \(2\nu J|z|=1/2\), which is four. Therefore \(|K_{ij}^{(\pm)}(z)|\le4+4^2=20\). The holomorphic difference
\[
F(z)=-\log P_A(z)-2\sum_{(i,j)\in\partial A}K_{ij}^{(+)}(z)K_{ij}^{(-)}(z)
\]
has \(|F(z)|\le m+2m\,20^2=801m\) in the disk. Along the real axis the preceding fixed-volume minor calculation gives \(F(t)=O(t^4)\). Holomorphy then implies that its Taylor coefficients of orders zero through three vanish. On a circle of radius \(R<r\), Cauchy's estimate bounds the order-\(n\) coefficient by \(801m/R^n\). Taking \(R\) up to \(r\) and summing over \(n\ge4\) proves Eq.~(\ref{eq:uniform-bound}). Both disk estimates depend on local interaction parameters, as in linked-cluster treatments of short-time dynamics~\cite{wild}.

\paragraph*{Large noncommuting digital quenches.}
We also test the local estimate in a digital evolution for which the two layers need not commute. On an even periodic \(L\times L\) square lattice, tile the system with disjoint \(2\times2\) plaquettes. One tiling has even-even origins, while the shifted tiling has odd-odd origins. Each plaquette evolves for duration \(t\) under four independently chosen Hermitian two-spin bond terms, with the same orientation-specific terms repeated across the corresponding layer. Applying the two tilings in sequence gives
\[
U(t)=U_B(t)U_A(t).
\]
The total pulse duration is \(2t\). The short-time comparison uses the first-order generator of the digital sequence, given by the sum of the two layers' bond terms even when the layers do not commute.

The initial plaquette layer produces a product of four-spin plaquette states. To calculate the exact reduced state of a chosen target, retain every plaquette in the subsequent layer that touches the target, together with the portions of the initial plaquettes in its past light cone. Trace out unused sites from the initial plaquettes, combine the resulting reduced states, evolve the complete plaquettes in the subsequent layer, and trace out their unmeasured partners. This procedure gives an exact target density matrix for benchmarking the local bond estimator. The full system, including the exterior of the target, undergoes both layers.

For the separated-plaquette benchmark, repeated tiles are populated with nonempty proper masks of an internal final-layer plaquette. The benchmark uses disjoint past light cones, so the exact entropies add; the complementary mask has the same entropy because the global state is pure. A direct full-state calculation on a small torus, including wrapped bonds and a three-site elbow, independently checks the construction. The size sweep extends from moderate lattices to the largest tractable systems and samples the pulse-duration dependence, with local probe values fixed independently of the target mask. The connected-estimator error grows rapidly as the pulse is lengthened. At later times, both local estimates fall substantially below the exact target entropy, showing that the failure is not removed by retaining the connected correction.

\paragraph*{Finite-sample estimation of the connected coherence.}
The short-time identity concerns expectation values. In an experiment, each complex coherence must be estimated from a finite number of measurement outcomes. Since
\[
K_{ij}=\frac14\left(
C_{XX}+iC_{XY}+iC_{YX}-C_{YY}
\right),
\]
where \(C_{\alpha\beta}\) is the connected covariance of Pauli outcomes on sites \(i\) and \(j\). The required local Pauli-basis settings are precisely those entering this expression. For \(M\) shots in a setting, the usual sample covariance is multiplied by \(M/(M-1)\) to remove its finite-sample bias.

Squaring a noisy estimate of \(K_{ij}\) would introduce a positive bias. Instead, split the data into two independent batches and form
\[
\widehat{|K_{ij}|^2}
=\operatorname{Re}\!\left(\widehat K_{ij}^{(1)}
\widehat K_{ij}^{(2)*}\right).
\]
Independence makes this estimator unbiased for \(|K_{ij}|^2\). For bounded measurement outcomes, its typical absolute statistical error scales as
\[
O\!\left(\frac{|K_{ij}|}{\sqrt M}+\frac{1}{M}\right).
\]
Because \(K_{ij}=O(t)\) at short times, resolving a correction of order \(t^3\) can require \(M\) to grow as \(t^{-4}\). Requiring the sampling error to be as small as the \(t^4\) truncation error can demand the more stringent scaling \(t^{-6}\). Both exponents follow from the short-time sampling estimate. The finite-shot benchmark uses 512 multinomial repetitions per condition and compares the split-batch estimator with the positively biased squared-mean estimator at equal total sample cost.

\paragraph*{An interacting rough interface and its exact boundary transfer.}
The rough-interface benchmark tests a connected target and complement, so the exact entropy cannot be obtained by adding independent plaquette contributions. We use open boundaries along \(x\) and periodic boundaries along \(y\). In row \(y\), the column immediately outside the target is placed at
\[
x_{\rm ext}(y)=L/2-1+w_y,\qquad w_y\in\{0,1,2\}.
\]
The target is the segment to the left of this position. Its boundary wanders within a two-column band while keeping the same bond parities used in the calibration.

Plaquettes in the subsequent layer that lie entirely inside the target or entirely outside it are local unitaries with respect to the bipartition. They cancel from the two-copy SWAP expectation. Plaquettes that straddle the boundary cannot be removed. Neighbouring retained plaquettes have correlated inputs, so their contributions do not factorize into independent entropies. The exact reference must retain these correlations along the full interface.

To construct the transfer matrix, let \(L_0\) and \(R_0\) be the two-spin column marginals of the initial plaquette state on the left and right of the interface. Order the four fringe sites in a pair of adjacent rows and form \(\rho=L_0\otimes R_0\). On each even row pair, insert
\[
D=\rho^{\otimes2}T_{\rm left},
\]
where \(T_{\rm left}\) swaps the two left fringe sites between replicas. This moves the swap on the unmeasured exterior onto the complementary fringe sites, using the invariance of the complete initial-layer block under exchange of the two replicas. On each odd row pair, insert
\[
R_M=(U_B^\dagger)^{\otimes2}T_M U_B^{\otimes2},
\]
where \(M\) specifies which fringe sites belong to the target. Each row can realize any allowed occupancy pattern of its fringe sites, giving nine possible masks.

A row pair contains two doubled sites and therefore has Hilbert-space dimension \(16\). Reshuffling the indices of \(D\) and \(R_M\) converts the contraction between adjacent row pairs into a matrix product. In components, for \(D_{ab,a'b'}\), define
\[
\mathcal D_{(a,a'),(b,b')}=D_{ab,a'b'},
\]
and define \(\mathcal R_M\) analogously, with the transpose chosen to contract the bra and ket indices in the required order. Each reshuffled matrix is \(256\times256\). Summing the row indices explicitly shows that the purity is the trace of the ordered product of these matrices around the periodic direction. During multiplication, divide by the largest modulus and accumulate the corresponding logarithmic normalization; this prevents numerical overflow or underflow without truncating the transfer.

The transfer was checked against independent dense-state propagation on small square systems with both straight and irregular interfaces. These comparisons establish agreement between the boundary contraction and direct evolution in cases where the full state can be formed. For larger cylinders, periodic profiles test repeated patterns, while the aperiodic calculation uses an independently seeded interface with no repeated tile. The full two-dimensional wavefunction is never formed. At fixed circuit depth and interface width, the transfer cost grows linearly with the boundary length.

For the largest aperiodic cylinder, the exact boundary entropy grows rapidly with pulse duration, whereas the local estimate increasingly underestimates it. The discrepancy is negligible at the shortest pulse but becomes severe at the longest, where the local prediction captures only a small fraction of the exact entropy. This demonstrates the failure of the local estimate for the connected geometry even though the same observables work at early times.

For the calibrated-noise comparison, the local evolution is compiled with a symmetric product formula. Each ideal gate is followed by repeated applications of its calibrated error channel at the amplification levels used for the extrapolation. For each bond class, the quadratic intercept is formed from the complex coherence before its modulus is squared; geometric multiplicities are applied only afterwards, preserving the phase information entering the estimator. The simulator rescales known calibrated error channels to quantify population-level model bias, with finite-shot uncertainty and interpatch noise correlations outside this model.

\section*{Supplementary Note 3. Bond-phase calibration and phase ambiguity in commuting dynamics}
\refstepcounter{suppnote}\label{note:phase}

For commuting Ising evolution, a local spin coherence acquires a phase conditioned on the states of its neighbours. Comparing two conditional settings therefore reveals the phase accumulated on a selected bond. Ramsey spectroscopy has probed dipolar spin dynamics~\cite{hazzard}; our inversion assumes a generator diagonal in the common \(Z\) basis. We derive finite-sample confidence bounds for the phase estimate and show why a single calibration time need not determine the coupling uniquely.

\paragraph*{Conditional coherence and bond-phase extraction.}
Write the initial state of site \(i\) as
\[
|\psi_i\rangle=\sqrt{p_i}|0\rangle+
e^{i\phi_i}\sqrt{1-p_i}|1\rangle,
\qquad m_i=2p_i-1.
\]
All \(ZZ\) interactions commute. The raising operator
\(\sigma_i^+=(X_i+iY_i)/2\) transforms under a \(ZZ\) gate as
\[
e^{i\theta_{ij}Z_iZ_j}\sigma_i^+
e^{-i\theta_{ij}Z_iZ_j}
=\sigma_i^+e^{2i\theta_{ij}Z_j},
\]
with the sign fixed by the convention for the evolution operator. Thus the coherence of spin \(i\) acquires a phase conditioned on the state of its neighbours.

To isolate one bond \((i,j)\), condition the probe on the two \(Z_j\) outcomes labelled by \(s=\pm1\). With \(\Pi_j^{(s)}=(I+sZ_j)/2\), use the unnormalized conditional coherence \(C_s=\langle(X_i+iY_i)\Pi_j^{(s)}\rangle\), which retains the probability of the conditioning outcome. For the specified product input,
\begin{align}
C_s={}&2\sqrt{p_i(1-p_i)}
e^{i\phi_i+2ih_i}\,
p_j^{(s)}e^{2is\theta_{ij}}
\nonumber\\
&\times
\prod_{\substack{k\sim i\\k\ne j}}
\left(\cos2\theta_{ik}
+i m_k\sin2\theta_{ik}\right),\\
p_j^{(+)}={}&p_j,\qquad p_j^{(-)}=1-p_j .
\label{eq:conditional-coherence}
\end{align}
Here \(h_i\) is the integrated local longitudinal phase, and the product contains the contributions from all other neighbours of \(i\). The unknown phase factors common to both conditional settings cancel in the ratio \(C_+/C_-\). The bond angle can therefore be extracted from the relative phase, with the precise factor determined by the controlled-phase convention used in the circuit.

The real and imaginary parts of \(C_s\) are estimated by multiplying the \(X_i\) or \(Y_i\) outcome by the indicator of \(Z_j=s\), including all shots. Each measured random variable lies in \([-1,1]\). If \(n\) independent shots are taken for each setting and \(K\) real means are estimated, Hoeffding's inequality and a union bound give a simultaneous error no larger than
\[
u=\sqrt{\frac{2\log(2K/\delta)}{n}}
\]
with confidence at least \(1-\delta\). The corresponding complex-coherence error is bounded by \(\epsilon=\sqrt{2}\,u\). Provided both measured moduli exceed \(\epsilon\), a conservative bound on the wrapped phase error is
\[
\frac14\left[
\arcsin\!\left(\frac{\epsilon}{|\widehat C_+|}\right)
+
\arcsin\!\left(\frac{\epsilon}{|\widehat C_-|}\right)
\right].
\]
This bound assumes independent ideal samples. Correlated outcomes, readout bias, and calibration drift require additional terms. The resulting uncertainty in each inferred bond angle contributes to the entropy-prediction error; it must be added to the separate error caused by truncating or deleting interactions.

\paragraph*{Choosing the initial polarization.}
The phase can become difficult to estimate if one conditional coherence is very small. For a regular degree-\(d\) lattice with identical polarization \(0<m<1\), a lower bound on the smaller conditional signal is
\[
\frac12(1-m)\sqrt{1-m^2}\,m^{d-1}.
\]
Maximizing this worst-case lower bound gives
\[
m_{\rm opt}=
\frac{\sqrt{4d^2-3}-1}{2(d+1)}.
\]
For coordination number four, this gives a polarization close to \(0.681\). This choice maximizes the minimum signal under the uniform-polarization constraint, a distinct objective from average shot-variance minimization. If independent site-selective preparation is available, a simpler Ramsey strategy is possible: put the probe and the selected neighbour on the equator and prepare all other neighbours in \(Z\) eigenstates. The two conditional coherence moduli are then both \(1/2\), independent of the unknown bond angle. Uniform tilting is useful when only a global preparation pulse can be adjusted.

The initial populations must either be known or belong to a known repeating pattern that can be accessed on the calibration lines. Unknown azimuthal phases do not enter the purity formula. The phase ratio removes certain nuisance phases. The purity calculation uses the separately specified initial populations.

\paragraph*{Temporal aliasing.}
The entropy generated by a \(ZZ\) gate is invariant under adding \(\pi/2\) to its angle, because the extra operation is locally equivalent to a product of Pauli operators and an overall phase. Consequently, a coherence measured at a single calibration time \(\tau\) determines the bond angle only modulo this periodicity. Predicting the entropy at a later time requires either a prior bandwidth condition, such as \(|J_e|\tau<\pi/4\), or measurements at multiple calibration times that allow phase unwrapping.

Consider an equatorial product input on a lattice periodic along each row. Compare an idle generator with a generator in which every horizontal \(ZZ\) bond has coupling \(J=\pi/(2\tau)\). At time \(\tau\), each spin has accumulated two \(Z\) factors, so the complete states coincide. At time \(3\tau/2\), however, a vertical stripe with two well-separated interfaces cuts \(2L\) independent maximally entangling bonds for a lattice with \(L\) rows. Thus even complete tomography at time \(\tau\) cannot determine the later entropy without a bandwidth assumption or additional time samples. The finite-shot forecast in the main text uses the principal phase branch at \(\tau=0.28\) under the stated prior.

\section*{Supplementary Note 4. Replica contraction and loop interference across a cut}
\refstepcounter{suppnote}\label{note:loop}

The purity is the expectation value of a SWAP operator between two identical copies of the state. This replica representation isolates the cut: interactions wholly within either side cancel between the copies, whereas interactions crossing the cut leave phase factors that determine the purity. Replica methods in field theory~\cite{cardy} have analogues in swap-based numerical and experimental entropy measurements~\cite{hastingsswap,humeniuk,kaufman}. We use it to derive a positive expression for commuting Ising evolution, identify the contribution of closed loops, and determine when a sum of independent pair links can represent the entropy.

\paragraph*{A positive expression for the purity.}
Let the initial state be a product of single-spin states with populations \(p_i\), and let the evolution be generated by commuting \(ZZ\) interactions with angles \(\theta_{ij}\). In the two-copy expression for \(P_A\), label the computational-basis configurations on \(A\) by \(a,a'\) and those on \(\bar A\) by \(b,b'\). Every on-site phase and every interaction whose endpoints lie on the same side of the cut appears twice with opposite signs and cancels. The remaining phase depends only on crossing interactions:
\[
-i\sum_{\substack{i\in A\\j\in\bar A}}
\theta_{ij}(a_i-a_i')(b_j-b_j').
\]
At each site, the replica difference \(d_i\) takes values \(-2,0,2\), with probabilities \(q_i,1-2q_i,q_i\), where \(q_i=p_i(1-p_i)\). Summing over the variables on one side gives
\begin{equation}
P_A=
\mathbb E_{d_A}
\prod_{j\in\bar A}
\left[
1-4q_j\sin^2\!\left(
\sum_{i\in A}\theta_{ij}d_i
\right)
\right].
\label{eq:replica-positive}
\end{equation}
Every factor is nonnegative. For equatorial initial spins, \(q_j=1/4\), and the factor becomes the squared cosine of the accumulated phase. Equation~(\ref{eq:replica-positive}) is useful both analytically and numerically because it avoids cancellations between large complex contributions.

If the graph of interactions crossing the cut separates into disconnected components, the random variables entering different components are independent and the purity factorizes. The second-R\'enyi entropy is then additive across those components. Equation~(\ref{eq:replica-positive}) allows nonuniform populations, phases, and couplings when specified as inputs. A fixed pair of calibration lines supplies information about the couplings it probes. We checked the formula against dense-state propagation for random \(3\times4\) instances with nonuniform populations, local phases, and complex initial amplitudes.

\paragraph*{How closed loops enter the short-time expansion.}
For equatorial initial spins, the replica variables satisfy
\[
\mathbb E[d_i^2]=2,\qquad \mathbb E[d_i^4]=8.
\]
Writing \(T=\sum_e J_e d_i d_j\), where \(e=(i,j)\) labels a crossing bond, gives \(\mathrm{Var}(T)=4\sum_e J_e^2\). The logarithm of the characteristic function \(\mathbb E[e^{-itT}]\) is an expansion in cumulants. Its fourth-order coefficient is proportional to the fourth cumulant \(\kappa_4(T)\).

Only connected configurations of bonds contribute to this cumulant, and every vertex in a nonzero configuration has even degree. Repeated occurrences of a single edge produce the fourth cumulant \(64-3(4)^2=16\). A connected pair of distinct edges meeting at a vertex has a mixed cumulant \(8(2)^2-4^2=16\); its multiplicity is fixed by the allowed orderings of the edge labels. A closed square contributes an additional loop-dependent term of equal local weight, with its multiplicity set by the permutations of the distinct edges. Disconnected bond sets cancel from the cumulant. The resulting expansion therefore contains a genuine loop contribution that cannot be inferred from the number of crossing bonds alone.

The loop contribution can be isolated by changing the sign of one coupling around a square while keeping the magnitudes and the cut fixed. For the four-site square, retain the replica differences \(u\) and \(v\) on opposite corners and sum over the other two sites. Define \(f(x)=\cos^2(\theta x)\). The two loop orientations give
\[
P_+=\mathbb E[f(u+v)^2],\qquad
P_-=\mathbb E[f(u+v)f(u-v)].
\]
Their difference can be written as
\begin{equation}
P_+-P_-=
\frac12\mathbb E\!\left[
\bigl(f(u+v)-f(u-v)\bigr)^2
\right].
\label{eq:loop-contrast}
\end{equation}
The integrand is nonnegative. It is nonzero only when both replica differences are nonzero, which occurs with probability \(1/4\). Conditional on this event, one argument of \(f\) is zero and the other has magnitude four. This establishes the sign-sensitive loop contrast without relying on a small-angle expansion. A sign change of all couplings incident on one vertex is a local gauge transformation; the product of signs around a closed loop is the invariant quantity.

\paragraph*{Why a pair-link description can fail.}
A pair-link description assigns a weight to each pair of sites and estimates the entropy of a region by summing the weights of all pairs cut by its boundary \cite{links,linksfit,linksdyn}. The benchmark tests the expressive power of this description by fitting free pair weights to the target entropies of the same masks. The fit thus has access to target entropies in addition to the geometry available to a predictor.

Write the cut indicator for a pair as
\[
d_{ij}^{\rm cut}=\frac{1-\sigma_i\sigma_j}{2},
\]
where \(\sigma_i=+1\) or \(-1\) labels the side containing site \(i\), and \(d_i\) denotes the replica difference. For two bonds sharing a middle site,
\[
d_{12}^{\rm cut}d_{23}^{\rm cut}
=\frac{d_{12}^{\rm cut}+d_{23}^{\rm cut}
-d_{13}^{\rm cut}}{2}.
\]
Thus a connected two-edge contribution can be rewritten as a sum of pair-link cut indicators. A four-edge square is different. Its contribution requires an alternating assignment of the vertices to the two sides of the cut. Only these alternating assignments contribute, and they have \(\sigma_1\sigma_2\sigma_3\sigma_4=+1\). The corresponding four-spin Walsh coefficient is therefore \(1/8\). On an open square lattice no other square shares all four vertices. The quartic temporal coefficient has four-spin Walsh coefficient \(-2\prod_{\square}J_e\), whereas any sum of real pair-link cut indicators has zero coefficient in this four-spin sector. A nonzero square product therefore obstructs an exact pair-link representation at this order. If all such square products vanish, the remaining single-edge and wedge terms can be reduced to pair links.

The same obstruction can be expressed through a tripartite entropy combination. For three disjoint single-site parties on a plaquette, define
\[
I_3=S_1+S_2+S_3-S_{12}-S_{13}-S_{23}+S_{123},
\]
where the subscripts indicate which parties are included. Every pair-link formula gives \(I_3=0\). A crossing square contributes only when the selected sites form the alternating diagonal pattern, and contributions that do not involve all three parties cancel. The leading result is
\[
I_3=16t^4\prod_{\square}J_e+O(t^6),
\]
including when the plaquette is embedded in a larger square lattice. Hence \(|I_3|/7\) lower-bounds the largest error among the entropies entering this combination for any pair-link fit. Repeating disjoint plaquettes and defining each party as the union of its corresponding sites multiplies this lower bound by the number of plaquettes. The bound follows from the cancellation of pair links in this second-R\'enyi entropy combination.

We also compare the geometric predictor with a deliberately flexible pair-link fit that optimizes unrestricted signed link weights directly against the target entropies. This gives the fit more information than a predictor supplied only with the interaction angles and mask geometry, so its residual is a lower bound on the error within that pair-link ansatz. The comparison changes with geometry and evolution time: the geometric predictor is more accurate on the unfrustrated grid at early time, whereas the ordering reverses on a spanning tree and at later time on the grid. The residual quantifies the error of a pair-link description for the specified masks and times.

For completeness, if \(q=N(N-1)/2\) unrestricted pair weights are fitted and the plaquette coefficients are \(c_f=-2\prod_{e\in f}J_e\), the leading optimum uniform-mask root-mean-square error is
\[
t^4\left[
\sum_f c_f^2+
\frac{(\sum_f c_f)^2}{q+1}
\right]^{1/2}
+O(t^6).
\]
The constant and pair characters span a subspace with one direction,
\(1+\sum_{i<j}\sigma_i\sigma_j\), orthogonal to every cut indicator and with squared norm \(q+1\). Since the entropy vanishes for the empty mask, the quartic coefficient has overlap \(-\sum_f c_f\) with this direction. The independent four-site characters contribute the remaining squared norm. This projection gives the stated residual.

\paragraph*{Remote phase control on calibrated cycles.}
Figure~\ref{fig:3}d tests whether changing a distant bond reverses the entropy response to a joining pulse. A filled marker gives the response at remote phase zero and an open marker gives the response at remote phase $\pi$. For each remote phase, the entropy before the joining pulse is subtracted from the entropy after it on the same ordered cycle. In the ideal model, the two remote-phase settings produce equal and opposite responses. The acceptance test requires a resolvable response for both signs and separately checks quantitative agreement with the ideal prediction; the sign test requires a response exceeding 0.4 nat in the predicted direction, as marked in Fig.~\ref{fig:3}d. The separate quantitative test allows a deviation of at most 0.12 nat from the ideal signed response.

The tested rectangular cycles cover a broad range of sizes. The alternative route is selected from calibrated CZ errors before evaluating the entropy response. The target contains half of the spins, and a matrix-product calculation traces out the complement before evaluating the purity. The low-error route preserves the sign reversal at larger sizes, but the response magnitude eventually falls below the predefined quantitative criterion. An independent contraction agrees with the matrix-product calculation to numerical precision. The reported observable is marginal entropy.

\paragraph*{Controls for the signed-loop contrast.}
For the signed-loop test, independent simulated runs use 131,072 trials for each coupling sign. Comparing opposite signs holds the cut size fixed and isolates the interference associated with the loop. Removing one bond eliminates the closed-loop contribution. As an additional control, an initially independent pair of Bell-equivalent dimers is joined by a driven bond. The resulting entropy increments agree with the overlap formula to within 0.04 nat on two layouts over the sampled phase sweep. An interleaved cut provides a separate control with a different initial marginal.

\section*{Supplementary Note 5. Numerical benchmarks and the origin of boundary-prediction error}
\refstepcounter{suppnote}\label{note:bench}

The numerical representation is chosen to match the structure of each circuit and target cut. Matrix-product states and density operators are effective when the relevant entanglement or operator ranks remain limited~\cite{vidal,mpssim,verstraete}, while local time-evolution algorithms update these representations without constructing the full wavefunction \cite{vidaltime}. More generally, contraction cost depends on the tensor-network graph and contraction order, not on the number of physical sites alone \cite{markov}. The large systems studied below remain tractable because their crossing graphs decompose into manageable components or their boundary transfers have fixed-width frontiers.

\paragraph*{Matched tests of connectivity, coupling and depth.}
We initialize four spins in $|0000\rangle$ and cut $\{0,1\}\mid\{2,3\}$. Each round applies $\exp(-itX_0X_2)$ followed by $\exp(-igtY_iX_3)$, with $i=0$ (shared site) or $i=1$ (disjoint bonds). We compare $g=1/4$ and 1 at one, two and four rounds and use the same five pulse durations in each case. We evaluate the entropy both from the coefficient-matrix minors and from its singular values. The nonadditive bias is the difference of exact and predicted entropies with both bonds present, minus the analogous differences for the two isolated-bond circuits. The disjoint bias is additive to numerical precision throughout. For equal strength at $t=0.16$, the shared-site nonadditive bias at depths one, two and four is $+0.00225$, $+0.02372$ and $-0.13027$ nat. The total biases at those depths are $0.00479$, $0.05989$ and $0.18023$ nat. For $g=1/4$ the corresponding nonadditive biases are $+0.000151$, $+0.00200$ and $+0.00763$ nat. This comparison shows why the presence of overlapping light cones alone does not fix the tolerance at which a predictor becomes inaccurate.

For the static Hamiltonian $X_0X_2+Y_0X_3$, Eq.~(\ref{eq:uniform-bound}) gives $r\simeq 0.00456$ in inverse coupling units. At $t=r/2$, the observed error is $2.16\times10^{-10}$ nat, whereas the rigorous bound is 200.25 nat. The static bound certifies a size-independent analytic interval, and the layered-circuit benchmarks quantify the observed crossover.

\paragraph*{Exact component contractions for commuting dynamics.}
The large-lattice commuting calculations use open boundaries and couplings \(J=(1,0.7)\). The sampled evolution times span \(0.025\le t\le0.7\). Starting from Eq.~(\ref{eq:replica-positive}), the exact reference is evaluated by decomposing the graph of crossing interactions into connected components. Within each component, one bipartite set of ternary replica variables is summed explicitly, and the remaining variables are eliminated using a greedy minimum-scope ordering. The exact-reference set excludes masks whose elimination requires a bucket containing more than ten ternary variables. Translated components reuse the same contraction. No quartic short-time coefficients enter this reference.

For small masks, the result is checked against direct full-state propagation, with agreement at numerical precision. Smooth straight cuts can consist of independent crossing bonds and require no wedge correction. For these cuts, the number of crossing bonds and the widths of their connected components characterize the contraction difficulty.

The size dependence is set by the geometry of the mask. Repeated holes cut a nonzero density of bonds as the area grows, whereas a corrugated interface has a boundary length proportional to the linear system size. Random masks cut a finite fraction of the bonds and generate a broader distribution of component sizes. The random masks use fixed, recorded seeds, and all geometries and contraction failures are retained in the raw data.

\paragraph*{Finite-shot benchmark for the quartic estimate.}
A separate sampling test estimates the zero-field equatorial observables for a large random mask using independent multinomial repetitions. The quartic prediction is accurate over the shorter-time part of the sweep, while its error increases once the truncation of the short-time expansion becomes important. This benchmark is distinct from the two-quadrature conditional-coherence protocol used for the prospective phase-calibration forecast below.

\paragraph*{Prospective phase-calibration forecast.}
For the prospective shot-cost test, we evolve a five-spin central star exactly, retaining the full amplitudes. The readout spin has azimuth \(0.83\), and the longitudinal phase is \(0.31\). Other lattice gates cancel from the reduced measurement. Joint probe and conditioning outcomes are sampled from their multinomial distribution. The principal phase estimate for each bond, divided by the calibration time \(\tau\), is interpreted as the static coupling under the stated bandwidth prior.

The entropy predictor evaluates the exact cut components in an \(8\times8\) tile and multiplies the result by \(128^2\). This scaling is valid for the chosen mask because each three-by-three hole lies strictly inside a tile and its crossing components do not overlap those of neighbouring tiles. Calibration uses the local conditional-coherence data, with the target entropy reserved for prediction assessment. Near a phase endpoint, the circular distance modulo \(\pi/2\) is used to avoid an artificial coordinate discontinuity. All recorded outcome counts are retained for every setting, orientation, and repeat in the conditional-count sample. The forecast samples ideal shot noise at fixed couplings.

\begin{figure}[htbp]
\centering\includegraphics[width=.98\textwidth]{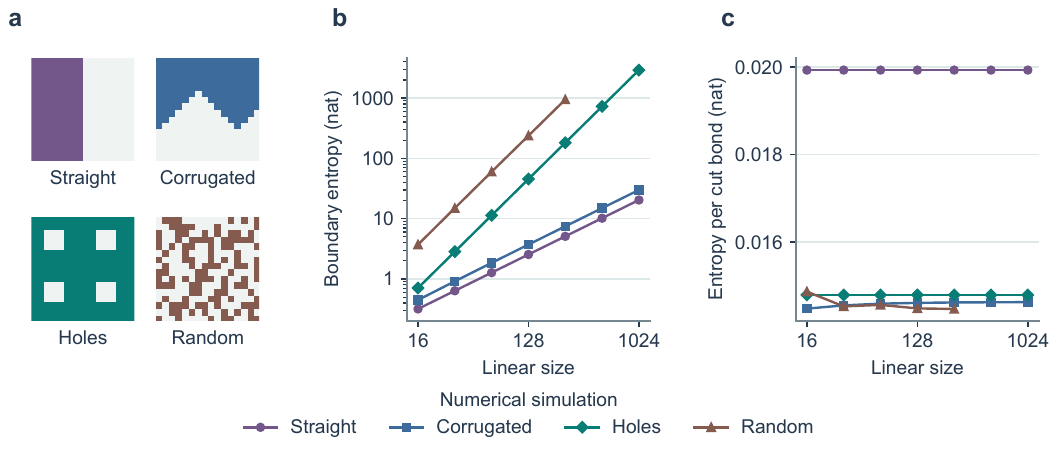}
\caption{The density of cut bonds distinguishes area-like and interface-like entropy growth in the commuting quench. \textbf{a}, Example target masks on open square lattices; coloured sites belong to the target and pale sites to its complement. \textbf{b}, Exact component contractions give the second-R\'enyi entropy at evolution time $t=0.1$ with the horizontal and vertical couplings $J=(1,0.7)$. The entropy is defined in Eq.~(\ref{eq:purity}) and evaluated from the positive replica expression in Eq.~(\ref{eq:replica-positive}). \textbf{c}, The same entropies divided by the number of horizontal and vertical bonds crossing the cut. Marker shapes identify the mask families. The random-mask curve uses a fixed seed at each size and ends at the largest size for which the exact reference was available. These are deterministic calculations and have no shot uncertainty.}\label{fig:s2}
\end{figure}

Figure~\ref{fig:s2} compares the entropy of the different geometries at the same evolution time. Dividing by the number of crossing bonds removes much of the size dependence within a geometry family, while differences between the geometries remain.

\paragraph*{Separating finite-time bond errors from joint boundary effects.}
For Fig.~\ref{fig:4}a,b, we evolved the same two shifted plaquette layers on a $4\times4$ cylinder, open horizontally and periodic vertically, from the all-zero state. From the upper row downwards the target occupies the leftmost $1,2,1,2$ sites. On the marked centre, upper and right sites, we evaluate all 27 Pauli triples. For operators $A,B,C$ on these distinct sites the connected moment is $\langle ABC\rangle-\langle A\rangle\langle BC\rangle-\langle B\rangle\langle AC\rangle-\langle C\rangle\langle AB\rangle+2\langle A\rangle\langle B\rangle\langle C\rangle$. Pauli moments are dimensionless; the signed bars in b have entropy units and are evaluated separately.

Let $F(U)$ be the exact second-R\'enyi entropy minus the connected-coherence estimate when only the subset $U$ of the eight crossing Hamiltonian terms is enabled. All within-side terms are retained, and the estimator is evaluated on the resulting state using the same set of eight geometric bonds in every case. For all $2^8$ subsets we exponentiate the modified plaquette generators before applying either layer. The contribution of a nonempty subset $S$ is $\sum_{U\subseteq S}(-1)^{|S|-|U|}F(U)$. These coefficients sum to $F(\mathrm{all})-F(\varnothing)$, with $F(\varnothing)=0$ to numerical precision. Grouping by subset size and shared site gives the four signed bars. In the 16-spin cylinder in Fig.~\ref{fig:4}a,b, the connected $YYZ$ expectation is $-1.18\times10^{-7}$ at a pulse duration of 0.01 and $-0.03746$ at 0.64. The latter has the largest magnitude among the 27 components on the three marked sites. The one-bond, shared-site pair, disjoint-pair and higher-order groups contribute 0.861, 0.646, 0.015 and $-0.229$ nat, respectively. At pulse durations of 0.01 and 0.64, the complete entropies are 0.000302417 and 1.395231 nat, compared with local estimates of 0.000302244 and 0.102444 nat. The full-state entropies agree with the independent boundary-transfer contraction within $2\times10^{-11}$ nat. The decomposition measures interaction-switch responses of the bias; a connected Pauli moment is not an additive entropy term.

As a separate order control, two periodic eight-row cuts use two copies each of the relative-width blocks $(0,0)$ and $(0,1)$ above a one-site baseline. Grouped and alternating blocks have identical local bond counts. At a pulse duration of 0.64, both give the same local estimate, 0.11498 nat, while the exact contractions give 2.18246 and 2.18279 nat. The small difference isolates order sensitivity alone.

\section*{Supplementary Note 6. Bounding the entropy error from deleted boundary interactions}
\refstepcounter{suppnote}\label{note:deletion}

The local estimates in the main text retain a selected set of boundary interactions. This note bounds the entropy change caused by deleting one commuting \(ZZ\) gate and uses the bound to construct a controlled strip approximation. The bound is independent of the state and bipartition size, although it can be conservative. It controls only the physical error from omitted gates; numerical rounding and contraction errors are separate sources of uncertainty.

\paragraph*{Entropy change caused by one gate.}
Write a normalized pure state across the bipartition as a coefficient matrix \(M\), so that
\[
P_A=\tr[(MM^\dagger)^2]=\|M\|_4^4,
\qquad
S_2(A)=-4\log\|M\|_4.
\]
Here \(\|\cdot\|_4\) is the Schatten-four norm. A \(ZZ\) rotation across the cut acts on this matrix as
\[
T_\theta(M)=\cos\theta\,M
-i\sin\theta\,Z_iMZ_j^{T}.
\]
The map is an isometry in the Hilbert--Schmidt norm: in the blocks labelled by the \(Z_i\) and \(Z_j\) eigenvalues, it only multiplies entries by phases. In the operator norm, the triangle inequality gives
\[
\|T_\theta(M)\|_\infty
\le k\|M\|_\infty,\qquad
k=|\cos\theta|+|\sin\theta|.
\]
Interpolating between the Schatten-two and Schatten-infinity norms gives
\[
\|T_\theta(M)\|_4\le\sqrt{k}\,\|M\|_4.
\]
Applying the same inequality to the inverse rotation \(T_{-\theta}\) supplies the reverse bound. Substituting into the expression for \(S_2\) shows that adding or removing one gate changes the entropy by no more than
\begin{equation}
2\log k\le\log2.
\label{eq:gate-deletion}
\end{equation}
A gate acting entirely within \(A\) or entirely within its complement is a local unitary and does not change the bipartite entropy. The finite-angle bound is therefore needed only for gates crossing the cut. Removing a chosen gate from a complete commuting circuit uses the same bound because the other gates can be reordered around it. For noncommuting dynamics, an intervening evolution can spread the gate's influence, and this argument does not apply without further control.

\paragraph*{Choosing a strip with a controlled deletion cost.}
Consider an open rectangular lattice and choose a strip width \(b\). For each interaction orientation, divide the possible strip boundaries into offsets modulo \(b\). Every bond of that orientation belongs to one such offset class. For a given offset, delete the crossing bonds that lie on its strip seams and sum their individual entropy costs, each bounded by \(\log2\). At least one offset has a deletion cost no larger than the average over offsets. Choose the orientation and offset with the smallest total cost.

After this deletion, the remaining interactions can be contracted within strips of width at most \(b\). The replica variable on each site is ternary, so the transfer frontier contains \(b\) such variables. A direct transfer therefore uses \(O(Nb3^b)\) arithmetic operations and \(O(b3^b)\) working memory, apart from geometry storage. Caching repeated column patterns can reduce runtime, but it is optional; discarding the cache keeps memory bounded by the transfer frontier. Strip deletion gives a controlled approximation whose deletion allowance decreases as the retained width grows.

If the original cut contains \(m\) crossing bonds, the worst-case entropy-density allowance from the selected deletion is at most
\begin{equation}
\frac{\log2}{2b}.
\label{eq:strip-allowance}
\end{equation}
The factor of two follows from averaging over the horizontal and vertical interaction families. Thus a fixed target accuracy can be reached by choosing a strip width that grows with the inverse accuracy. The resulting cost is exponential in the required inverse tolerance through the factor \(3^b\), while the omitted-gate error is certified separately from numerical rounding.

\paragraph*{Independent positive transfer calculation.}
We also implement the commuting replica sum as a nonnegative transfer on a staggered frontier. Retain one black-sublattice variable per row. To eliminate a white site, read its current black neighbours, introduce the next black variable, multiply by the corresponding prior and the positive factor from Eq.~(\ref{eq:replica-positive}), and sum over the old black variable. An absent or uncut bond contributes no field. Each intermediate positive array is rescaled by its largest entry, and the logarithm of the normalization is accumulated. This avoids sign cancellation.

For a long checkerboard strip at non-Clifford angles, the untruncated positive transfer agrees with the independent complex contraction to numerical precision. Full-width calculations and direct positive enumeration provide additional checks. At the Clifford angle, the graph-state Schmidt rank supplies an independent binary-rank reference. At \(\theta=\pi/4\), each \(ZZ\) rotation is locally equivalent to a controlled-\(Z\) gate. The state is then a graph state with flat nonzero Schmidt spectrum and rank \(2^{\operatorname{rank}_{\mathbb F_2}\Gamma_{A\bar A}}\), where \(\Gamma_{A\bar A}\) is the adjacency matrix of the cut graph over the binary field. The checks validate the transfer reference for noiseless evolution. The finite-angle deletion allowance is evaluated separately.

\begin{figure}[htbp]
\centering\includegraphics[width=.98\textwidth]{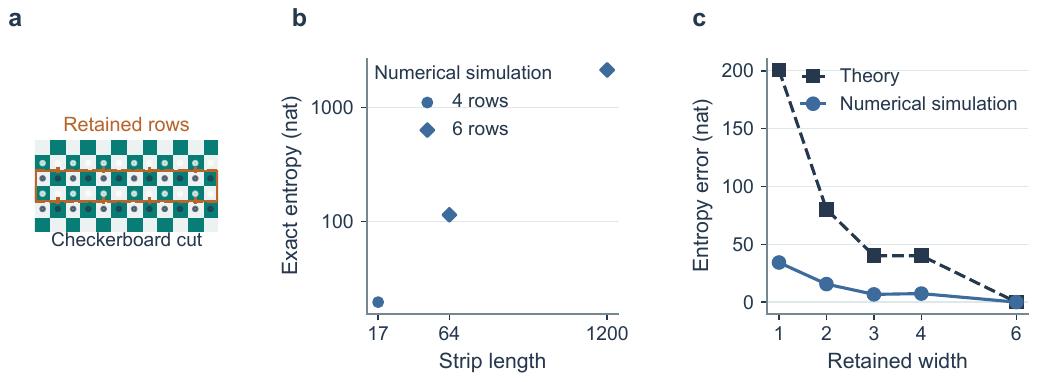}
\caption{An exact strip contraction and a deletion certificate quantify different sources of error. \textbf{a}, The checkerboard bipartition and a retained two-row strip. The ochre interruptions mark examples of deleted bonds at the strip boundaries. \textbf{b}, Untruncated deterministic entropies at bond angles $(\theta_x,\theta_y)=(0.39,0.53)$ rad, with circles for four rows and diamonds for six. The entropy is defined in Eq.~(\ref{eq:purity}). \textbf{c}, For the six-row, 64-column checkerboard at the same angles, circles show the absolute difference between the truncated and full-width contractions. Squares show the analytic deletion allowance for the same cut from Eqs.~(\ref{eq:gate-deletion}) and~(\ref{eq:strip-allowance}). Retained width is measured in rows. At full width no bonds are deleted.}\label{fig:s3}
\end{figure}

Figure~\ref{fig:s3} compares the observed truncation error with the analytic allowance. Independent full contractions validate the reference, and the deletion bound certifies the approximation error.

\paragraph*{Strip deletion on ladder and checkerboard cuts.}
We also test strip-deletion bounds on a signed ladder and a dense checkerboard cut. The signed ladder retains a substantially tighter deletion allowance than the dense checkerboard. The contrast shows that a rigorous bound may certify a finite approximation error while remaining too loose to support a useful quantitative prediction when the cut geometry is dense.

\paragraph*{Early error from local block populations.}
After omitting the cut-local gates in the second layer, tile the remaining target spins by their first-layer plaquette groups. An isolated, wholly internal group remains pure and contributes zero. For any other group of dimension \(d\), let \(1-p\) be its population on the nominal leading local eigenvector. Pinching onto that vector and its complement gives an entropy upper bound \(h_2(p)+p\log(d-1)\), where \(h_2\) is the binary entropy in nats. Sum the group bounds by von Neumann subadditivity and use \(S_2\le S_1\). Use a one-sided exact binomial upper bound on each \(p\), clipping at \(1-1/d\) when applying the increasing branch of the entropy bound. Independent Hoeffding intervals on the output Pauli means bound the nonnegative bond estimator. The larger of the two upper endpoints bounds the absolute error per row. The joint 95\% confidence event allocates half its error probability to each measurement family. At 4,096 rows the two periodic profiles use four and three group settings. A nonrepeating 112-row profile uses 87 settings. At pulse duration 0.04 all tested geometries pass at \(10^5\) simulated outcomes per group, including fixed second-layer \(XX\) rotation offsets of 0.01 or 0.03 rad and an added projector-effect error of \(5\times10^{-4}\). At pulse duration 0.04 the 4,096-row ABAB test uses \(10^5\) simulated outcomes per group and \(10^5\) per output Pauli mean and yields 100 of 100 certificates below 0.025 nat per row. For the ABAB profile with projector-effect error \(2\times10^{-3}\), the same budget leaves the threshold uncertified.

\paragraph*{Late error for a nonperiodic boundary.}
Each two-row transfer is a \(256\times256\) matrix obtained from the repeated first-layer plaquette preparation and the second-layer SWAP conjugation. Let \(W_j\) be consecutive products of these transfers over eight-row windows. The full purity is bounded above by \(256\prod_j\|W_j\|_2\). We expand each window to first order in the common two-spin input marginals, finding the norm of the linear map from normalized Pauli coefficients to window matrices via its Frobenius Gram matrix. To bound the remainder, sum over changed factor positions and multiply by the computed norms of the intervening nominal products. Local projection on the pure reference bounds the input trace distance by the square root of its infidelity. If the second plaquette gate has an additional Pauli rotation of angle at most \(g\), its two-copy SWAP conjugation changes by at most \(64g\) in Frobenius norm. These bounds propagate simultaneously to the window norms. The difference between the resulting entropy lower bound and the separately sampled upper bound on the bond predictor is a lower bound on the late underestimate per row.

At fixed output budget for the 112-row comparison, propagating the shared input uncertainty reduces the input budget from \(10^7\) to \(2\times10^6\) simulated projections. At pulse duration 0.64, the confirmatory comparison uses \(2\times 10^6\) input projections and \(10^5\) outcomes per Pauli mean. An orthogonal input amplitude \(2\times10^{-4}\) and an additional gate angle of \(10^{-5}\) rad give 100 certifications out of 100 repetitions above 0.05 nat per row. The median lower endpoint is 0.08874 nat per row. Increasing the two perturbations to \(10^{-3}\) and \(10^{-4}\) rad gives 66 certifications. At \(4\times10^{-3}\) and \(5\times10^{-4}\) rad there are none at this budget. These counts describe the simulated decisions and are distinct from the 95\% simultaneous confidence coverage for a fixed resource budget. Explicit state-vector calculations on 16 spins check the local transfer. An independent two-copy contraction using explicit SWAP permutations verifies the full 112-row entropy.

\section*{Supplementary Note 7. Controls for interaction-model and noise-extrapolation errors}
\refstepcounter{suppnote}\label{note:controls}

We test the sensitivity of local-coherence inference to Hamiltonian mismatch by adding interactions outside the assumed model and evaluating the recovered angles and entropy.

\paragraph*{A diagonal four-spin perturbation.}
Add a plaquette interaction
\[
K\sum_{\square}Z_1Z_2Z_3Z_4
\]
to the generator used for the equilibrium-axis calculation. Each plaquette containing a chosen bulk spin has a distinct diagonal spin. Averaging over that diagonal spin in an equatorial product state multiplies the relevant one-spin coherence and its nearest-neighbour mixed coherence by the same factor \(\cos(2Kt)\). The three measured expectations used in the phase ratio therefore acquire a common factor \(\cos^4(2Kt)\), which cancels from the inferred angles.

For a representative small mask, the added diagonal four-spin term changes the exact entropy even though the phase estimator returns the same inferred bond angles. The probe coherence amplitude, however, changes appreciably, so an amplitude-consistency check can flag this particular model mismatch.

\paragraph*{A noncommuting perturbation.}
For a separate noncommuting control, add a transverse field \(g\sum_iX_i\). We propagate the 16-spin system using a sparse matrix exponential, evaluate the proposed probe on the full evolved state, and calculate the target entropies directly from their Schmidt matrices. This comparison quantifies the prediction error for the tested transverse-field perturbations.

% --- Inlined content: methods-detail.tex ---
\paragraph*{Noise amplification, signed-time and direct purity controls.}
Noise extrapolation estimates an ideal observable by evaluating the same circuit under several effective noise strengths \cite{temme,li,endo}. Structure-preserving calibration instead uses reference circuits designed to retain the relevant response of the target circuit \cite{shenmit,shenreuse}. The simulation amplifies the calibrated gate-error channel at fixed ideal pulse. Extrapolation targets this gate error. The comparison with the full-boundary entropy quantifies the separate bias of the local approximation.

The local estimator and direct two-copy SWAP measurement probe the same target purity at short times, up to the local estimator's truncation error, and respond differently to gate and readout errors. At the prescribed short pulse, the direct signed-time contrasts satisfy the chosen tolerance, whereas the residual local contrasts do not. The tolerance tests whether each readout gives the required quantitative accuracy for the target purity.

For the rough noncommuting boundary, the ideal two-copy transfer retains the complete set of crossing bonds, while the calibrated local estimate uses the two-spin coherence classes defined by the bond geometry. The finite plaquette circuit uses a symmetric product formula in which horizontal evolution brackets the vertical step. For each native ideal gate, the simulator holds the ideal operation fixed and repeats its calibrated error channel at the amplification levels used for the quadratic extrapolation. For each coherence class, the quadratic intercept is formed from the complex coherence before its modulus is squared. Geometric multiplicities are applied only afterwards, preserving the phases that enter the estimator. As the pulse duration increases, both the raw and extrapolated local predictions increasingly underestimate the exact boundary entropy. These deterministic calibrated-model calculations quantify population-level bias, with finite-shot uncertainty and interpatch noise correlations outside the model.

\section*{Supplementary Note 8. Cut-specific identification and full-channel benchmarks}
\refstepcounter{suppnote}\label{note:strip}

This note establishes which measurements of a local process are sufficient to determine the purity of a chosen region. The support criterion identifies the required Pauli directions and the smallest supports for the ideal graph-state input. The calibrated analysis quantifies the associated finite-shot errors.

\paragraph*{Observable subspaces for a specified cut.}
Let \(B\) contain the two driven spins, \(S=\bar B\), and \(A_B=A\cap B\). The preparation is a known density operator \(\rho_{BS}\) and only \(B\) is acted on by an unknown completely positive, trace-preserving (CPTP) map \(\mathcal E_B\). Use Hermitian, unnormalised Paulis \(P_q\) on \(B\), with \(P_0=I_B\). Define \(T_{pq}=\operatorname{Tr}[P_p\mathcal E_B(P_q)]/4\) and \((x_Q)_q=\operatorname{Tr}[(P_q\otimes Q)\rho_{BS}]\). The output expectation \(y_{p,Q}=t_p^{\mathsf T}x_Q\) follows by expanding the partial contraction of \(Q\) in the input Pauli basis. The post-pulse mean for \(p=0\) is the known spectator expectation, since a trace-preserving map fixes the identity row \(t_0=e_0\). Trace preservation also gives the entire answer if \(A_B\) is empty.

For each nonidentity output row \(p\) supported on \(A_B\), let \(C_p\) have as columns the \(x_Q\) for which \(P_p\otimes Q\) is measured; measurements for other rows can be included independently. Set \(X_A=[x_Q]_{Q\in\mathcal P(A\setminus B)}\), so \(G_A=X_AX_A^{\mathsf T}\) and \(\operatorname{Ran}G_A=\operatorname{Col}X_A\). For unrestricted CPTP channels, \(P_A\) is determined by the linear Pauli data if and only if
\begin{equation}
   \operatorname{Ran}G_A\ \subseteq\ \operatorname{Col}C_p
   \quad\text{for every nonidentity target row }p .
   \label{eq:cut-specific-span}
\end{equation}
If the condition holds, each target mean is a known linear combination of the measured means for that row. In particular \(C_p C_p^{+}G_A^{1/2}=G_A^{1/2}\), where \(C_p^{+}\) is the Moore--Penrose inverse.

For necessity, if the inclusion fails for \(p\), choose a real unit vector \(v\) perpendicular to \(\operatorname{Col}C_p\) with \(v^{\mathsf T}G_Av>0\), and \(F=\sum_q v_qP_q\). Compare the depolarizing map \(\mathcal D(M)=\operatorname{Tr}(M)I_B/4\) with
\[
   \mathcal E_\epsilon(M)=\mathcal D(M)
              +\epsilon\,\operatorname{Tr}(FM)P_p/4 .
\]
Both preserve trace. With the unnormalised Choi convention the second has Choi matrix \(I/4+(\epsilon/4)F^{\mathsf T}\otimes P_p\), which is positive for \(|\epsilon|\|F\|_{\rm op}<1\). Its only changed transfer row is \(p\), shifted by \(\epsilon v^{\mathsf T}\). All measured means are identical. Since \(t_p=0\) at \(\mathcal D\), Eq.~\eqref{eq:cut-purity-data} gives a positive gap \(\epsilon^2v^{\mathsf T}G_Av/2^{|A|}\). This also gives a counterexample when all observables on one allowed joint support are available. The full condition depends on the orientation of the subspace in Eq.~\eqref{eq:cut-specific-span}; a rank count alone is insufficient. The nonconvex class of unitary channels can obey different identifiability conditions.

For a convex channel family with linear readout, regional purity is identifiable exactly when the reduced state is identifiable. If two channels with the same data produce distinct reduced states, their average also has the same data while strict convexity of squared Hilbert--Schmidt norm rules out equal purity for all three states. Thus purity determines no coarser equivalence classes than the reduced state in this setting. This argument also covers linear measurements that combine rows. In that case the measurement null space restricted to admissible channel differences must be in the null space of the map to \(\rho_A\). The row-by-row criterion applies to row-resolved Pauli data. General linear readouts use the null-space condition above. The resulting criterion concerns regional purity; mixed-state entanglement generally requires information beyond \(\rho_A\).

\paragraph*{Error propagated only along target directions.}
For common \(C_p=C\), collect the nonidentity target rows in \(T_R\), with \(h=4^{|A_B|}-1\), and let \(W=T_RG_A^{1/2}\). Define \(P_{\rm fix}=2^{-|A|}e_0^{\mathsf T}G_Ae_0\), the identity-row contribution. Then \(P_A=P_{\rm fix}+2^{-|A|}\|W\|_F^2\). For exact known \(C\) satisfying Eq.~\eqref{eq:cut-specific-span}, an output error \(\|\widehat Y-Y\|_F\le\eta_Y\) gives \(\|\widehat W-W\|_F\le \eta_Y\|C^+G_A^{1/2}\|_{\rm op}\). The gain operates on the target directions even if \(C\) is rank deficient. For unequal \(C_p\) the squared row bounds can be added.

For an estimated input \(\widehat C\), let \(L=\widehat C^+G_A^{1/2}\) and \(\widehat W=\widehat YL\). The identity
\[
\widehat W-W=(\widehat Y-Y)L+T_R(C-\widehat C)L+
                    T_R(\widehat C L-G_A^{1/2})
\]
separates the output noise, input noise and missing-direction bias. The adjoint of a CPTP map contracts the operator norm of a Hermitian Pauli, so the Euclidean norm of each transfer row is at most one. Hence if \(\|\widehat C-C\|_{\rm op}\le\eta_C\), the error in \(W\) is at most
\begin{equation}
  \delta_W=(\eta_Y+\sqrt h\,\eta_C)\|L\|_{\rm op}
       +\sqrt h\,\|\widehat C L-G_A^{1/2}\|_{\rm op}.
  \label{eq:cut-specific-stability}
\end{equation}
A simultaneous confidence interval for the purity is given by adding \(2^{-|A|}\max(0,\|\widehat W\|_F-\delta_W)^2\) and \(2^{-|A|}(\|\widehat W\|_F+\delta_W)^2\), respectively, to \(P_{\rm fix}\), and intersecting the result with \( [2^{-|A|},1]\). Applying minus the logarithm in reverse endpoint order gives an entropy interval. For a binary Pauli mean measured with \(n\) independent copies and divided by a known attenuation \(a\ne0\), its Hoeffding radius is \(\sqrt{2\ln(2M/\alpha)/n}/|a|\) when union bounding \(M\) such means with failure probability \(\alpha\). These radii give Frobenius bounds for \(\widehat Y-Y\) and for \(\widehat C-C\), the latter also bounding its operator norm. This certificate assumes a fixed target input matrix \(G_A\) and known measurement attenuation. Uncertainty in the target preparation or in the attenuation needs additional bounds.

\paragraph*{Computing the minimum supports on the square.}
The ideal preparation has CZ gates along all nearest-neighbour edges of the open \(4\times4\) square. For adjacency matrix \(\Gamma\) over \(\mathbb F_2\), a stabilizer is labelled by \(s\in\mathbb F_2^{16}\) and has binary Pauli label \((s,\Gamma s)\). A stabilizer represents an available input direction when both binary components vanish outside the driven pair and the measured spectator sites \(M\). Project the kernel of these linear constraints onto the four binary Pauli components on \(B\). The resulting binary subspace labels the accessible directions. At both pair locations \(\rho_B=I_B/4\); two stabilizers cannot agree on all spectator operators and differ on \(B\), as their product would be a nonidentity stabilizer confined to \(B\). Each nonzero \(x_Q\) therefore has a single signed Pauli coordinate. This makes Eq.~\eqref{eq:cut-specific-span} a discrete support inclusion test. Moreover the group projection has equal-size fibres, so \(G_A=w_A\Pi_A\), where \(\Pi_A\) projects onto the accessible directions for spectators in \(A\) and \(w_A\) counts stabilizers per direction.

For row-major indices starting at zero, the bulk pair is \((5,6)\), the edge pair is \((1,2)\), and the target is the leftmost one, two or three columns (neither, split or both). The split and both cuts at either placement require the paired Paulis \(II,ZI,XZ,YZ\), in site order within \(B\). The factors \(w_A/2^{|A|}\) are \(1/32\) and \(1/64\), respectively. The required directions arise from products of graph-state generators whose spectator factors lie in the target columns. At an open edge the exterior vertical arm is absent. We enumerate all straight supports and orthogonal lattice paths with one bend, all horizontal and vertical full strips, and all \(2^{14}\) spectator subsets for each driven pair. The optimal connected and unrestricted subsets have the same size for both cuts at a given placement. For the bulk pair the connected example is \(B\cup\{0,1,2,9\}\), and the minimum full strip has width three. At the edge an example L-shaped support is \(B\cup\{0,4,8\}\), and a full strip of width two suffices. Full channel identification needs six spectators at either placement among connected patches. An independent binary elimination calculation reproduces all spectator subspaces.

For example, if \(K_i\) is the graph stabilizer generator at site \(i\), the bulk witness uses \(K_1\) and \(K_0K_5\) for the \(ZI\) and \(XZ\) directions, with \(YZ\) from their product. The \(Z\) factors on sites 1 and 4 cancel in \(K_0K_5\), leaving \(X_0 Z_9\) on the spectators. The upper two full rows contain direction labels \(II,ZI,IZ,ZZ\), so even the correct rank does not suffice. At the edge, \(K_0\) and \(K_1K_4\) supply the same required pair directions, with spectator factors \(X_0 Z_4\) and \(X_4 Z_8\).

For a failed geometry, choose a missing required Pauli \(P_q\) and use the CPTP pair above with \(F=P_q\), \(\epsilon=1/2\), and \(P_p\) any traceless output Pauli supported on \(A_B\). The measured reductions are identical, and the purity gaps are respectively \(1/128\) and \(1/256\) for the split and both cuts. Direct propagation on the open-square graph state checks the indistinguishability and gaps for representative failed supports, including the bulk two-row strip. The counterexample concerns a single joint support; combining geometries can enlarge the accessible subspace.

\paragraph*{Projected readout using archived model shots.}
For the ideal input, each nonidentity target row needs at least \(\operatorname{rank}G_A\) independent measured correlators by Eq.~\eqref{eq:cut-specific-span}. Because every nonzero input vector here is a signed Pauli coordinate, an adequate support attains the lower bound by selecting one representative per required direction. Thus the minimum counts are \(12\) for the split cut and \(60\) for the inside cut, compared with \(240\) for determining the full transfer matrix with known trace-preserving identity row and ideal input. These are individual correlator counts before measurement-basis grouping, which can combine several correlators per setting. For the two archived Chicago model datasets the pre-pulse input is noisy and estimated. We keep the four targeted columns of the original three-row readout, use all fifteen nonidentity input components together with the spectator-only means and their exact common identity entry (63 nonconstant pre-pulse means), and use the output rows of the chosen cut only. For this replay the target state is the ideal reference graph with region \(A\); the calibrated pulse is still the unknown map. The 63 input means and either 12 or 60 output means give the two cut-specific bars in Fig.~\ref{fig:5}c. This costs 4,915,200 or 8,060,928 simulated copies with 65,536 shots per mean, versus 33,423,360 for the complete archived protocol. The comparison selects subsets of existing three-row records at fixed acquisition geometry.

For the stabilizer reference, an equivalent implementation of Eq.~\eqref{eq:cut-specific-stability} restricts \(G_A^{1/2}\) to the four nonzero directions and absorbs its common scalar into the purity. The measured input column space has a nonzero projection residual in each layout. The finite-shot bound retains this residual and gives pointwise 95\% intervals conditional on the calibrated instrument. For the split cut their widths are 0.637 and 0.625 nat for the two layouts. For the inside cut they are 1.320 and 1.277 nat. The model benchmark lies inside these intervals. Figure~\ref{fig:5}d reports the realized absolute entropy differences from the independently composed model channel, with rows 1 and 2 indexing pulse--layout pairs and segments linking paired estimates from the same records. The all-region analysis below uses a full channel fit.

\paragraph*{Full channel identification as a control.} The rest of this note gives the original complete strip reconstruction and its all-region validation; the circuit and readout comparisons are shown in Supplementary Fig.~\ref{fig:strip-baseline}.

\paragraph*{Why a narrow strip is insufficient in the bulk.}
The stabilizer-support argument of Supplementary Note~\ref{note:code} explains why a narrow strip is insufficient in the bulk (Fig.~\ref{fig:finite-layout-controls}). For the bulk geometry shown there, consider a product of cluster generators whose centres are confined to the measured strip. The lowest occupied centre row forces an odd-neighbour site immediately below it, while the highest occupied centre row forces another immediately above it. These exterior sites cannot cancel, because each has only one neighbour in the corresponding extreme row. A nonidentity stabilizer product therefore extends beyond the measured support. A driven horizontal bond within the strip does not remove these exterior operators, so joint measurements confined to the strip remain insensitive to the driven-bond dynamics in the infinite uniform cluster.

When the measurement support is widened to include the spectator sites generated above and below the driven block, products of the cluster generators at the bond sites and their horizontal neighbours provide independent partners for the Pauli operators of the block. Their signed correlations span the block operator basis and determine the transfer matrix in Eq.~(\ref{eq:transfer}), provided the input-correlation matrix has full rank. At an open boundary, missing stabilizer neighbours alter this rank condition. The edge result is therefore established by direct marginal and correlation-rank calculations for the characterized input, rather than by the bulk support argument.

\paragraph*{Reconstructing the channel from spectator correlations.}
Process tomography reconstructs a quantum channel by determining its linear action on an operator basis \cite{poyatos,chuang,mohseni}. Pauli measurements can also reconstruct the density-matrix form of the quantum geometric tensor~\cite{chenqgt}. Here the unknown is the channel acting on the driven block. The Choi representation relates a completely positive map to a bipartite operator \cite{choi,leung}; correlated inputs or suitable spectator systems can supply the independent operator components needed for reconstruction \cite{faithful,altepeter}. The spectators in the present geometry play this role only when their correlations with the driven block span the relevant input-operator space. This full-rank condition is different from the low-state-rank assumption used in compressed-sensing tomography \cite{gross,flam}.

For the two-spin driven block, choose the 16 two-spin Pauli operators as an operator basis, including the identity. Let \(T\) be the corresponding Pauli-transfer matrix, with the convention
\[
T_{ab}=\frac{1}{4}\tr\!\left[P_a\,\mathcal E(P_b)\right].
\]
The input correlation matrix \(C_{\rm in}\) has one column for each accessible spectator setting and one row for each block Pauli operator. Its entries are the joint expectation values between a block Pauli operator and the corresponding spectator operator. The output matrix \(C_{\rm out}\) is formed from the same correlations after the unknown channel acts on the block. Linearity gives
\begin{equation}
C_{\rm out}=T C_{\rm in}.
\label{eq:transfer}
\end{equation}
If \(C_{\rm in}\) has full row rank, multiplying \(C_{\rm out}\) on the right by a right inverse of \(C_{\rm in}\) recovers \(T\). The rank determines invertibility, while the smallest singular values relative to statistical uncertainty govern reconstruction stability.

For the bulk layout, the measurement support must extend beyond the driven block to include the independent spectator partners required for the two-spin Pauli basis. At the open edge, missing neighbours change the available correlations, and the characterized input can be inverted using a narrower support. The numerical reconstruction uses all 255 nonidentity joint Pauli settings. Each setting receives 65,536 modelled shots before and after the pulse, corresponding to approximately 33.4 million model reads per inferred channel. Each layout is tested with a separately drawn Haar-random two-spin unitary, compiled into native gates before the calibrated errors are applied. The same basis rotations and assignment responses are included in the input and output estimates. The reconstruction solves the signed linear system; it does not assume that the unknown channel is unitary.

In Supplementary Fig.~\ref{fig:strip-baseline}a,b, each colour map shows the joint expectation of the three spectator $Z$ operators and the indicated Pauli pair. The two maps share a signed colour scale, and $I$ denotes the identity. Each map gives 16 entries in one input or output correlation column.

For the first layout in Supplementary Fig.~\ref{fig:strip-baseline}b, the $XZ$ expectation falls from $0.98$ to $0.04$ after the pulse, and the $XY$ expectation changes from near zero to $-0.79$. For the two held-out pulse and layout combinations, the input matrices reconstructed from simulated counts have condition numbers of 1.09 and 1.05. The inferred transfer matrices have Frobenius errors of 0.104 and 0.088 relative to the independently propagated model channels, in the same order.

\paragraph*{Entropy prediction errors for the three cuts in Supplementary Fig.~\ref{fig:strip-baseline}c.}
\hypertarget{fig5c-errors}{}

How much error does a fitted two-spin channel introduce into the entropy of a specified region? For each pulse--layout pair, we compare two predictions on the same ideal 16-spin graph-state input $\rho_G$. In the first, the transfer matrix $\widehat T$ is recovered from the calibrated, finite-shot input and output correlations through Eq.~(\ref{eq:transfer}); its identity-output row is fixed to $(1,0,\ldots,0)$ to enforce trace preservation. In the second, $T_{\rm ref}$ is obtained by composing the native operations of the same pulse with their calibrated gate-noise channels. Thus both predictions include the driven channel; their difference isolates the error incurred by using the recovered channel for this input.

Let $B$ denote the two driven spins, at row 2, columns 2 and 3 counted from the upper left of Supplementary Fig.~\ref{fig:strip-baseline}a. For a region $A$, and for either transfer matrix $T$, the reduced operator is
\[
 \rho_A(T)=\tr_{\bar A}\!\left[(\mathcal E_T\otimes {\rm id}_{\bar B})(\rho_G)\right],
 \qquad \mathcal E_T(P_q)=\sum_p T_{pq}P_p .
\]
We evaluate the purity without constructing a dense 16-spin density matrix. Expand the output in Pauli strings. For a string $P_p\otimes Q$, where $P_p$ acts on $B$ and $Q$ on the other 14 spins, its output expectation is $\sum_q T_{pq}\langle P_q\otimes Q\rangle_G$. The input expectations follow from the graph-state stabilizers. Tracing out $\bar A$ keeps only strings supported inside $A$; Pauli orthogonality then gives $P_A(T)=2^{-|A|}\sum_{R\in\{I,X,Y,Z\}^{\otimes A}}\langle R\otimes I_{\bar A}\rangle_T^2$. Using the natural logarithm as in Eq.~(\ref{eq:purity}), the plotted absolute error in millinats is
\begin{equation}
 e(A)=1000\left|\ln\!\frac{P_A(T_{\rm ref})}{P_A(\widehat T)}\right|.
 \label{eq:fig5c-error}
\end{equation}

The filled symbols use exactly the shaded sites. From left to right, the region comprises all four rows and the leftmost one, two or three columns, so it contains $k=|A\cap B|=0,1$ or $2$ driven spins. For example, the middle symbol for pair 1 is obtained by retaining the Pauli strings on the eight spins in the left half of the lattice and inserting the two purities into Eq.~(\ref{eq:fig5c-error}); this gives $4.3322$ mnat.

The two ticks underneath each lattice summarize the larger class of regions with the same $k$. For each pulse--layout pair separately, we enumerate all $2^{16}$ subsets, including the empty and full subsets, and evaluate $e(A)$ once per subset with the same fitted channel. There are $N_k=\binom{2}{k}2^{14}$ subsets in class $k$, since the other 14 spins can be chosen freely. Every subset receives the same weight, whether connected or disconnected. We sort the absolute errors within each class as $e_{(1)}\leq\cdots\leq e_{(N_k)}$. The lower tick is $[e_{(N_k/2)}+e_{(N_k/2+1)}]/2$ and the upper tick is $e_{(N_k)}$. These statistics quantify variation across regions for a fixed channel fit, distinct from sampling uncertainty.

\begin{center}
\begin{tabular}{l r rrr rrr}
\hline
 & & \multicolumn{3}{c}{Pulse--layout pair 1} & \multicolumn{3}{c}{Pulse--layout pair 2}\\
Driven spins in $A$ & Subsets & Shaded cut & Median & Maximum & Shaded cut & Median & Maximum\\
\hline
Neither & 16,384 & $\simeq0$ & $\simeq0$ & $\simeq0$ & $\simeq0$ & $\simeq0$ & $\simeq0$\\
One     & 32,768 & 4.33 & 3.11 & 11.03 & 6.20 & 2.43 & 16.07\\
Both    & 16,384 & 2.73 & 1.70 & 12.48 & 1.78 & 0.96 & 6.08\\
\hline
\end{tabular}
\end{center}
All errors in the table are in mnat. When $k=0$, trace preservation makes the reduced state independent of the pulse; the largest absolute discrepancy across both layouts is below $1.5\times10^{-11}$ mnat. For a noisy input other than $\rho_G$, the initial correlations needed by the selected region must be characterized separately.

\paragraph*{A coupled drive and the missing joint observable.}
In Supplementary Fig.~\ref{fig:strip-baseline}d, the dashed line and grey band mark the $C\mid AB$ cut and spin $C$. The two circles are the $YZ$ planes of the conditional states of $C$. The solid and dashed arrows denote branches $B=0$ and $B=1$. The vectors coincide at $\theta=0$ and point in opposite directions at $\theta=\pi/4$. The theory curve uses $\phi=\pi/4$, so $\langle Z_A\rangle=0$.

The \(AB\) amplitudes after the first pulse are \(\cos\phi\) and \(-i\sin\phi\) on \(\lvert00\rangle\) and \(\lvert11\rangle\). The associated \(C\) states after the second pulse are \(e^{\mp i\theta X}\lvert0\rangle\). Their overlap is \(\cos(2\theta)\). Tracing out \(C\) gives \(\langle Z_A\rangle=\cos(2\phi)\) and \(\langle X_A Y_B\rangle=-\sin(2\phi)\cos(2\theta)\). The two nonzero eigenvalues of the \(AB\) reduction are also those of \(C\), which gives
\begin{equation}
P_C=\frac{1+\langle Z_A\rangle^2+\langle X_A Y_B\rangle^2}{2}.
\label{eq:shared-spin-purity}
\end{equation}
The two individual marginals contain only branch populations.

For a pure input within trace distance \(\eta\) of the reference, each Pauli expectation moves by at most \(2\eta\). If the measured means have error at most \(\epsilon\), the nominal means lie within \(\epsilon+2\eta\) of their observed values. Squaring the compatible magnitudes bounds nominal purity. The actual reduced purity differs by at most \(2\eta\), since \(\rho-\sigma\) is traceless and the spectral width of \(\rho+\sigma\) is at most two. Clip the purity interval to \([1/2,1]\) before taking minus its logarithm. An initial state \(\sqrt{1-\eta^2}\lvert000\rangle+\eta\lvert101\rangle\) generates a connected \(A,C\) correlation already at preparation. At \(\eta=0.005\) and \(\epsilon=0.01\), an example at \((\phi,\theta)=(0.32,0.73)\) has a certified \(S_2(C)\) interval of \([0.1499,0.2166]\) nat. With mixed input uncertainty the interval describes subsystem entropy.

\paragraph*{Two corner records can also be insufficient.}
Consider two three-spin corners driven across distinct exterior bonds, with the exterior spins connected by gates acting wholly on the complement. Each corner purity is \([1+(1+\cos\phi_j)/2]/2\), with \(\phi_j\) the corresponding bond phase. The union purity is their product. Now add a target spin in \(\lvert+\rangle\) and apply a fixed CZ from the first centre to that spin. The gate preserves the enlarged target entropy while the first centre dephases upon tracing out the added spin. The joint reduction on both old corners is identical for phase pairs \((0,0)\) and \((\pi,0)\), with an enlarged-target entropy gap of \(\ln 2\). A strip including the extra spin restores the first signal by measuring the transformed Pauli product, which has one additional \(Z\).

\section*{Supplementary Note 9. IBM Chicago circuit, noise model and hardware measurements}
\refstepcounter{suppnote}\label{note:device}

The finite-register calculations in Figs.~\ref{fig:1} and \ref{fig:6} use a connected circuit assembled from three 16-spin graph-state registers. This note specifies the physical-qubit layout, the order of the preparation and joining gates, the corner measurement, and the calibrated noise channels used in the numerical simulations. The calibrated channels determine the simulated results. The physical executions and their matched model for Fig.~\ref{fig:6}g,h are described at the end of this note.

\paragraph*{Physical-qubit layout.}
Each register occupies a \(4\times4\) square of logical lattice sites; the preparation graph uses a subset of the square-lattice bonds, as specified below. Within a register, the local site index is \(4y+x\), where \(x\) and \(y\) label the column and row. The physical-qubit addresses are listed below in row-major local order. These addresses index physical qubits. Pauli strings use the readout-bit order defined below.
\[
\begin{array}{c|rrrr|rrrr|rrrr|rrrr}
\text{Register}&\multicolumn{4}{c|}{\text{Row }0}
&\multicolumn{4}{c|}{\text{Row }1}
&\multicolumn{4}{c|}{\text{Row }2}
&\multicolumn{4}{c}{\text{Row }3}\\ \hline
1&83&82&81&80&93&92&91&90&103&102&101&100&113&112&111&110\\
2&73&72&71&70&63&62&61&60&53&52&51&50&43&42&41&40\\
3&84&85&86&87&94&95&96&97&104&105&106&107&114&115&116&117
\end{array}
\]
The registers are connected by inter-register CZ gates. In the logical register ordering, the cell offsets are 0, 16, and 32. The nine-spin target \(A\) contains local sites 0, 1, and 5 in each register. The inter-register CZ gates act within this target region. The complement of the target is retained when evaluating the entanglement across the cut.

\paragraph*{Preparation and gate order.}
Every physical spin is initialized in \(|0\rangle\) and receives a Hadamard followed by graph-state CZ gates. As shown in Supplementary Fig.~\ref{fig:s1}a, each cell uses all 12 vertical nearest-neighbour bonds, the eight even-starting horizontal bonds, and the horizontal bond $(13,14)$; the other odd-starting horizontal bonds are absent from the initial preparation. Vertical gates precede horizontal gates, with separate even and odd layers. A controlled-phase pulse on local sites $(1,2)$ then acts in each cell. Thus each cell uses 21 distinct preparation links and one driven link. Only after all local registers have undergone their phase pulses are the inter-register CZ gates applied, on physical pairs \((82,72)\) and \((83,84)\). This ordering is important because a line measurement may pass through a bridge and therefore depends on retaining the bridge ports until both connected channels have acted.

Figure~\ref{fig:s1}a shows the graph-state preparation and the location of the controlled phase and bridge gates. The controlled phase is compiled into the native gate set as shown in Fig.~\ref{fig:s1}b. The same compiled sequence is retained at zero phase, so that the idle and driven circuits experience the same gate locations and noise exposure. The $X$ measurement used in the corner protocol is implemented by a basis rotation followed by computational-basis readout; the two $Z$ measurements use direct readout.

\begin{figure}[htb]
\centering\includegraphics[width=.91\linewidth]{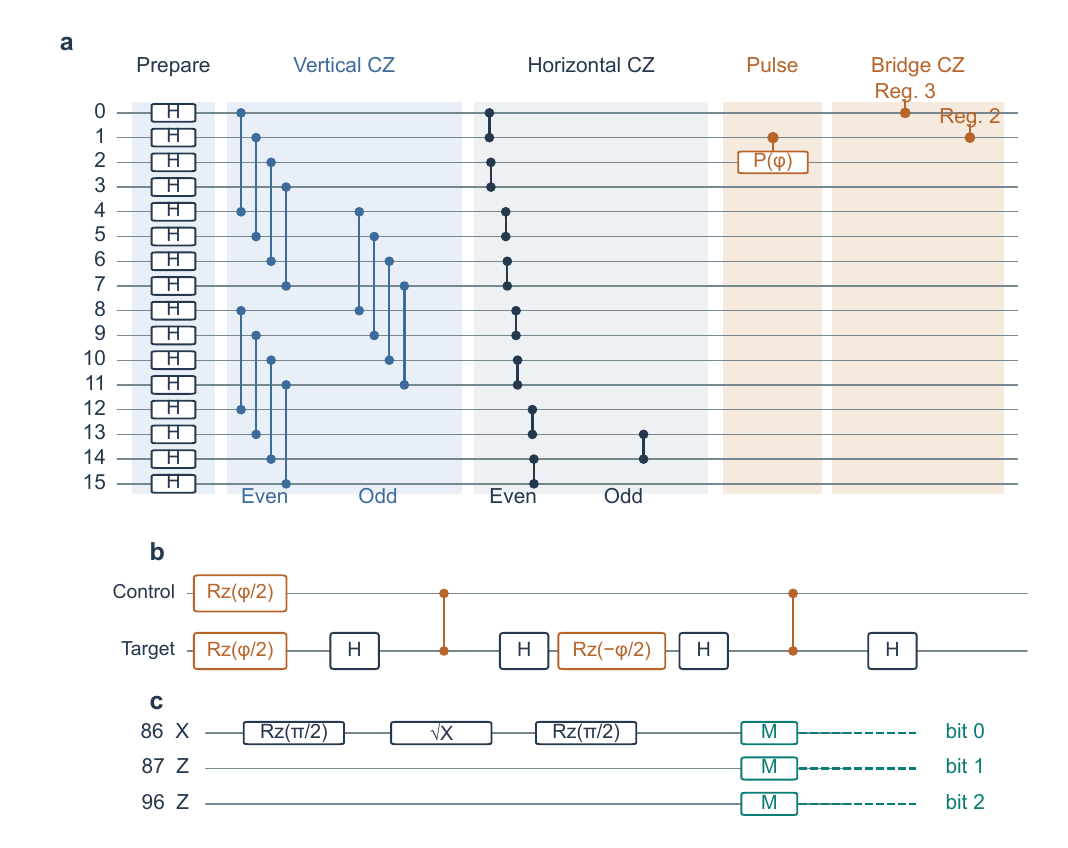}
\caption{Gate order and corner readout for the connected graph-register circuit. \textbf{a}, Each wire represents one spin in a graph register. The intraregister graph circuit is applied identically to each register, and the right-hand ports show the inter-register bridge gates. \textbf{b}, Native-gate decomposition of the controlled phase. The single-qubit basis rotations are written in time order, and the dots denote native CZ gates. The same sequence is used at zero phase to keep the noise exposure fixed. \textbf{c}, The corner spin is measured in the \(X\) basis and the arm spins in the \(Z\) basis. Their outcomes are combined according to the parity observable in Eq.~(\ref{eq:corner-parity}), which is used in Fig.~\ref{fig:6}.}\label{fig:s1}
\end{figure}

\paragraph*{Corner measurement and parity convention.}
The corner readout uses physical qubits 86, 87, and 96, corresponding to local sites 2, 3, and 6 in the third register. Their outcomes are stored in classical bits 0, 1, and 2, respectively. A record written as \(b_2b_1b_0\) is assigned the parity
\begin{equation}
(-1)^{b_0+b_1+b_2}.
\label{eq:corner-parity}
\end{equation}
Measurement records serve several roles in digital quantum simulation \cite{shenreview}. Ancilla postselection selects the prepared ensemble in a processor realization of the AKLT state \cite{chenaklt}, and mid-circuit outcomes can determine later gates in feedback-directed dynamics \cite{shenfeedback}. Here each terminal record contributes to the parity estimate, with no postselection or outcome-dependent gate. For example, the record 110 has positive parity because it contains an even number of ones. The deterministic forward contraction predicts a strong positive-parity bias at the zero-phase endpoint. Independent trajectory samples supply the decision analysis in Supplementary Note~\ref{note:copy}, and the larger labelled reference bank supplies the uncertainty analysis in Fig.~\ref{fig:6}.

\paragraph*{Device calibration and local noise channels.}
For the 48-spin circuit in Fig.~\ref{fig:6}, the two bridges connect the three registers through physical pairs 72--82 and 83--84. Among its 68 distinct links ($3\times22$ cell links and two bridges), the calibrated CZ error ranges from about $0.08\%$ to $4.66\%$, with a median of $0.15\%$. At the measured corner, the $X$ readout on spin 86 requires a basis rotation, whereas the two $Z$ readouts do not. The noise model retains the physical gate name and the ordered pair of physical-qubit arguments for every operation. Thermal relaxation during a gate is constructed from its recorded duration and the relevant \(T_1\) and \(T_2\) values. The reported gate error sets an additional depolarizing contribution. Virtual \(Z\) rotations have their ideal phase and zero pulse duration.

The calibration inputs for the measured corner spin are collected in Table~\ref{tab:corner-calibration}. For spin 86, the two conditional readout errors differ. Their equal-weight mean gives the scalar readout error for this spin. The nominal corner trajectory sample uses this symmetric assignment error for both input bits on spin 86.

\begin{table}[htbp]
\caption{Calibration parameters used for the corner readout on physical spin 86. The conditional assignment probabilities are device calibration values; their mean gives the symmetric assignment error used for this spin in the nominal corner trajectory sample.}\label{tab:corner-calibration}
\begin{ruledtabular}
\begin{tabular}{lc}
Parameter & Calibrated value \\
\hline
Energy-relaxation time $T_1$ & $159.7\,\mu\mathrm{s}$ \\
Transverse coherence time $T_2$ & $186.5\,\mu\mathrm{s}$ \\
CZ duration on $(86,87)$ & $68\,\mathrm{ns}$ \\
CZ gate error & $0.1094\%$ \\
$P(0\mid1)$ readout assignment & $0.5615\%$ \\
$P(1\mid0)$ readout assignment & $0.0732\%$ \\
Equal-weight readout average & $0.3174\%$ \\
\end{tabular}
\end{ruledtabular}
\end{table}

Readout-mitigation methods use a calibrated assignment model to correct measured outcome distributions \cite{bravyiro,nationnew}. For the raw parity prediction we use that model in the forward direction. A computational-basis assignment channel is applied after the basis-change gate whenever a spin is measured in a rotated basis. Each readout uses the archived calibration convention, including the scalar assignment error when that is how the archived channel is specified. Replacing a directional assignment channel by an arithmetic average can change the predicted corner observable. Reconstructing the native gate superoperators from the recorded device properties reproduces the archived superoperators to numerical precision. The simulations use a calibration envelope to account for the stated calibration variation. Readout variants that share gate parameters belong to the same gate calibration. The model is defined by local gate and assignment channels, excluding uncontrolled inter-register crosstalk and arbitrary correlated drift.

\paragraph*{Independent checks of the circuit contraction.}
For a population observable, the deterministic calculation contracts the adjoint noise channels backwards from the measured support. Independent forward-trajectory simulations use the same physical-qubit indices and the corresponding reduced causal circuit. An independent deterministic reference contracts four-spin column preparations and four-spin row channels in computational matrix units. Partial traces remove unobserved outputs only after the bridge ports have been retained through both connected channels.

For each gate model, we compare the independent contraction procedures on the cell marginals and on the assembled maximal-line states. The two implementations agree to numerical precision when all bridge ports are retained; omitting a bridge produces a clearly resolved residual. The colour-witness projections show the same pattern. These checks validate numerical contraction and implementation within the common physical calibration model.

% --- End inlined methods-detail.tex ---

\begin{figure}[htbp]
\centering\includegraphics[width=.98\linewidth]{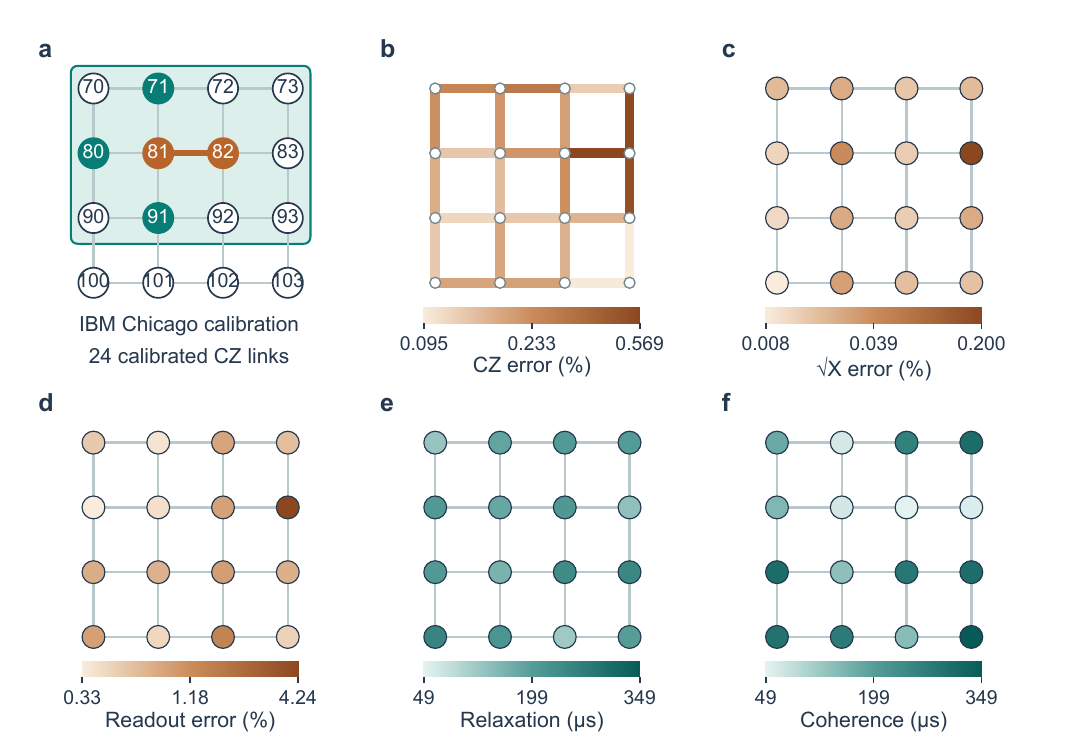}
\caption{All 24 preparation bonds on the 16-spin square in the first strip simulation have calibrated CZ errors. \textbf{a}, Physical qubit indices on IBM Chicago for pulse--layout pair 1 in Supplementary Fig.~\ref{fig:strip-baseline}. Solid links are the 12 horizontal and 12 vertical bonds used to prepare the graph state. The shaded three-row strip contains the driven pair (81 and 82, orange) and the three spectators highlighted in Supplementary Fig.~\ref{fig:strip-baseline}a (teal). \textbf{b}, Bond colours give the archived CZ gate errors, ranging from $0.0954\%$ to $0.5691\%$. \textbf{c,d}, Site colours give the calibrated single-qubit $\sqrt{X}$ gate error and readout assignment error, respectively. The ochre scales in \textbf{b--d} are logarithmic and expressed as percentages, with a separate range for each observable. \textbf{e,f}, Colours give the relaxation time $T_1$ and coherence time $T_2$ on the same linear teal scale in microseconds. These device calibrations characterize the noise model for the numerical channel reconstruction in Supplementary Note~\ref{note:strip}.}\label{fig:chical}
\end{figure}

\paragraph*{IBM Chicago measurement of the corner and line contrasts.}
Panels~\ref{fig:6}g,h compare the straight and corner endpoints at fixed preparation. The readout drawings show their relative arrangement; the measured physical sites and their bases are specified below. All four physical circuits on IBM Chicago prepare the full three-register graph on the placement listed above, with the same native gate order and the same two inter-register bridges. The controlled phase on each cell is zero or $\pi$; the zero setting retains the gate sequence. The corner and line readouts are separate circuits. In both, classical bits 0 and 1 record $X_{86}$ and $Z_{87}$; bit 2 records either $Z_{96}$ (corner) or $Z_{85}$ (line). The $X$ measurement uses a terminal basis rotation. We disabled gate twirling, measurement twirling and dynamical decoupling. Every shot enters the parity count in Eq.~(\ref{eq:corner-parity}), without postselection or readout mitigation.

Let $p_{j,\phi}$ be the probability of even parity for geometry $j=C,L$ at phase $\phi$. The prespecified contrast and success criterion were
\begin{equation}
G=(p_{C,0}-p_{C,\pi})-(p_{L,0}-p_{L,\pi}),\qquad G_{\rm lower}>0.10 .
\label{eq:geometry-gap}
\end{equation}
The submitted circuit order was zero-phase corner, zero-phase line, $\pi$-phase corner, and $\pi$-phase line. Processor metadata places all four conditions within one execution chunk of 1.355 s. This metadata resolves the common execution window for all four conditions. With 5,000 shots in each circuit the positive counts in this order were 4,924, 2,491, 2,529 and 2,505. Dividing by 5,000 gives the four probabilities in Fig.~\ref{fig:6}g. The individual intervals use the Wilson score formula. For independent shots in four samples of size $n$, Hoeffding's inequality gives the two-sided 95\% interval $[\widehat G-\sqrt{2\ln(40)/n},\,\widehat G+\sqrt{2\ln(40)/n}]$ \cite{hoeff}. With $n=5{,}000$ the half-width is 0.03841. The interval quantifies independent-shot uncertainty at stationary outcome probabilities; the drift analysis below assesses parity stability separately.

To predict the initial single-block readouts we used the device calibration associated with that block's preflight, the ordered physical gate channels, and both conditional readout errors on each measured spin. Under the assumed local channels the measured marginals have exact backward causal cones of 12 spins for the corner and eight for the line. A density-matrix calculation followed by the assignment channels gives probabilities 0.98324, 0.50000, 0.50180 and 0.50010, in circuit order. A separate noisy matrix-product-state trajectory calculation (5,000 shots per circuit) gave 0.9874, 0.5000, 0.5000 and 0.4992. Panels g and h of Fig.~\ref{fig:6} use the deterministic model values. Taking the phase-zero probability minus the phase-$\pi$ probability on each support gives 47.90 and $-0.28$ percentage points in the hardware data and 48.14 and $-0.01$ percentage points in the model, for the corner and line respectively. Equation~(\ref{eq:geometry-gap}) gives 48.18 percentage points for the hardware data and 48.15 for the model. Their difference is 0.026 percentage points, with a conditional 95\% sampling interval of approximately $[-3.82,3.87]$ percentage points at fixed model prediction. The model comparison is descriptive; the prespecified hypothesis test uses the geometry-advantage criterion above. The initial single-block acquisition used 20,000 endpoint shots.

\paragraph*{Observed drift and unobserved crossing bonds.}
The four archived outcome arrays contain 5,000 entries each and reproduce the reported frequencies. A conditional reallocation test compares four equal index blocks per circuit, calibrating the maximum standardized deviation across the eight bit strings and parity jointly over the four circuits with 19,999 permutations ($p=0.253$). For the zero-phase corner, the first-to-last index-block change in positive-parity probability has interval \([-0.0199,0.0231]\) under homogeneous independent sampling within blocks. Because the timing metadata resolve the job window, these statistics characterize stability of the stored outcomes, while unrestricted state-space drift requires additional observables and timing information. The randomized follow-up assesses reproducibility across acquisition windows~\cite{proctorDrift}. If each condition's mean parity probability at a common reference time differs from its acquisition mean by at most $\eta$, the contrast changes by at most $4\eta$; for $\eta\le0.0858$, the shot-sampling lower endpoint remains above 10 percentage points. Nine crossing bonds lie entirely outside the measured support. Terminal operations confined to such pairs preserve every recorded marginal by partial-trace invariance, while potentially changing the negativity. Their strengths are therefore unidentifiable from these parity records; Supplementary Note~\ref{note:copy} gives the corresponding sensitivity of the calibrated bound.

\paragraph*{Randomized, time-stamped follow-up.}
We repeated the four terminal readouts in 24 acquisition rounds of 200 shots per condition, adding 19,200 shots for a total of 39,200. Each submission-order permutation was used once in randomized round order, balancing all four positions for each condition. Table~\ref{tab:chicago-blocks} gives the processor execution windows relative to the first round. The round is the temporal resolution of these records; condition-dependent fluctuations within a round remain unresolved.

We evaluated Eq.~(\ref{eq:geometry-gap}) separately in each round and averaged the 24 contrasts with equal weights. An equal additive shift to the four probabilities within a round cancels in the contrast. We used the observed round-to-round standard deviation and an approximate two-sided Student interval with 23 degrees of freedom, treating rounds as independent sampling units. The mean was 48.15 percentage points with a 95\% interval of 44.85 to 51.45. The individual contrasts ranged from 33.00 to 63.00 percentage points, and all 24 exceeded the 10-point threshold. The follow-up quantifies between-round reproducibility of the terminal parity contrast.

\begin{table}[!htbp]
\centering
\caption{Individual randomized IBM Chicago rounds plotted in Fig.~\ref{fig:6}h. Start and span are relative execution start and window duration in seconds. The order column gives submitted conditions at phase $0$ or $\pi$, with $C$ for corner and $L$ for line. The four count entries always use the order $(0C,0L,\pi C,\pi L)$, each out of 200 shots. The final column gives the round contrast from Eq.~(\ref{eq:geometry-gap}) in percentage points.}
\label{tab:chicago-blocks}
\begin{tabular}{rrrllr}
\hline
Round & Start (s) & Span (s) & Submitted order & Even counts & Contrast (pp) \\
\hline
1 & 0.00 & 1.577 & $0L$, $\pi C$, $\pi L$, $0C$ & 196, 114, 105, 104 & 40.50 \\
2 & 8.40 & 1.201 & $\pi C$, $0C$, $0L$, $\pi L$ & 195, 97, 102, 108 & 52.00 \\
3 & 16.44 & 1.185 & $0C$, $\pi L$, $0L$, $\pi C$ & 198, 83, 115, 94 & 47.00 \\
4 & 24.36 & 1.187 & $\pi C$, $\pi L$, $0C$, $0L$ & 196, 105, 93, 106 & 52.00 \\
5 & 32.58 & 1.196 & $0L$, $\pi L$, $0C$, $\pi C$ & 199, 106, 106, 106 & 46.50 \\
6 & 42.32 & 1.137 & $\pi L$, $\pi C$, $0L$, $0C$ & 197, 92, 105, 114 & 57.00 \\
7 & 50.99 & 1.183 & $0C$, $\pi L$, $\pi C$, $0L$ & 198, 86, 90, 104 & 63.00 \\
8 & 58.96 & 1.203 & $\pi L$, $0L$, $\pi C$, $0C$ & 197, 107, 104, 92 & 39.00 \\
9 & 66.88 & 1.201 & $\pi L$, $0C$, $0L$, $\pi C$ & 197, 95, 100, 109 & 55.50 \\
10 & 75.18 & 1.161 & $\pi C$, $0L$, $0C$, $\pi L$ & 197, 98, 113, 98 & 42.00 \\
11 & 82.89 & 1.197 & $\pi C$, $0L$, $\pi L$, $0C$ & 199, 99, 94, 106 & 56.00 \\
12 & 90.47 & 1.133 & $0C$, $0L$, $\pi C$, $\pi L$ & 198, 93, 92, 84 & 48.50 \\
13 & 97.96 & 1.138 & $\pi C$, $0C$, $\pi L$, $0L$ & 192, 101, 104, 94 & 40.50 \\
14 & 106.26 & 1.191 & $\pi L$, $\pi C$, $0C$, $0L$ & 199, 94, 106, 108 & 53.50 \\
15 & 114.11 & 1.187 & $\pi L$, $0L$, $0C$, $\pi C$ & 193, 97, 98, 110 & 54.00 \\
16 & 121.28 & 1.144 & $0C$, $\pi C$, $0L$, $\pi L$ & 198, 113, 104, 97 & 39.00 \\
17 & 129.17 & 2.056 & $\pi C$, $\pi L$, $0L$, $0C$ & 194, 100, 99, 95 & 45.00 \\
18 & 136.79 & 1.142 & $\pi L$, $0C$, $\pi C$, $0L$ & 198, 99, 114, 90 & 37.50 \\
19 & 145.64 & 1.166 & $0L$, $\pi C$, $0C$, $\pi L$ & 198, 91, 91, 98 & 57.00 \\
20 & 153.34 & 1.177 & $0L$, $0C$, $\pi C$, $\pi L$ & 197, 105, 106, 98 & 42.00 \\
21 & 164.48 & 2.585 & $0C$, $0L$, $\pi L$, $\pi C$ & 198, 114, 115, 97 & 33.00 \\
22 & 172.76 & 7.358 & $0L$, $0C$, $\pi L$, $\pi C$ & 197, 91, 87, 97 & 58.00 \\
23 & 185.92 & 2.490 & $0L$, $\pi L$, $\pi C$, $0C$ & 198, 107, 102, 111 & 50.00 \\
24 & 194.91 & 1.506 & $0C$, $\pi C$, $\pi L$, $0L$ & 195, 99, 106, 104 & 47.00 \\
\hline
\end{tabular}
\end{table}

\section*{Supplementary Note 10. Measurement cost and entanglement bounds for line-indistinguishable states}
\refstepcounter{suppnote}\label{note:copy}

This note quantifies discrimination costs for nearby line marginals and the exact obstruction for identical marginals. Both strategies receive the same separately accounted labelled reference information. Quantum discrimination admits fidelity bounds~\cite{fuchs} and asymptotic Chernoff exponents~\cite{aud,nuss}. We use fidelity bounds and logarithmic negativity~\cite{vidalneg,plenio}, based on partial transposition~\cite{peres,horoppt}. Witnesses constrain entanglement~\cite{terhalwit,lew,guhne,toth,colorgraph,bourennane}; here separate upper bounds and source assumptions give entanglement intervals.

\subsection*{Finite-sample discrimination with line and corner measurements}

\paragraph*{A lower bound for adaptive straight-line measurements.}
Suppose two candidate states, \(\rho\) and \(\sigma\), are prepared with equal prior probability and supplied independently on each copy. On each copy, the observer may choose a maximal straight line, perform any joint measurement on that line, and use all earlier classical outcomes to choose the next line. Quantum memory that coherently links different copies is not allowed. Let
\[
f=\min_L\left\|\sqrt{\rho_L}\sqrt{\sigma_L}\right\|_1
\]
be the smallest root fidelity between the two reduced states over all allowed maximal lines.

For any common measurement history, the classical affinity of the next outcome distributions,
\[
\sum_y\sqrt{p_yq_y},
\]
is at least \(f\), because measurement cannot decrease root fidelity. Multiplying the conditional affinities along the decision tree shows that the affinity of the complete transcript after \(N\) copies is at least \(f^N\). This remains true when the line is chosen adaptively, because the same lower bound applies after every shared history. The total variation distance between the two transcript distributions is consequently no larger than
\[
\sqrt{1-f^{2N}}.
\]
A binary decision with a success probability of at least \(95\%\) under equal priors requires a total variation distance of at least \(0.9\). The copy number must therefore satisfy
\begin{equation}
N\ge
\frac{\log(1-0.9^2)}{2\log f},
\label{eq:line-copy-bound}
\end{equation}
with a conservative downward rounding of the fidelity used in the numerical evaluation.

For both nominal pairs, the minimum line fidelities are close to unity. Equation~(\ref{eq:line-copy-bound}) with downward-rounded model fidelities gives multi-million-copy lower bounds for adaptive single-line measurements on independent copies. Figure~\ref{fig:6}f shows the larger bound of the two pairs.

\paragraph*{An attainable line protocol for the nominal pair.}
For the nominal pair used to benchmark the attainable line protocol, we also construct a concrete measurement and decision rule. The line with the smallest root fidelity is an eight-site line. Evaluating all \(3^8\) local Pauli bases with the native basis rotations and calibrated readout identifies \(XZZZXZXZ\) as the best basis among those tested. For each outcome \(y\), update the log-likelihood ratio by adding \(\log[p_y/q_y]\), and select the hypothesis associated with the distribution\(p_y\) when the accumulated statistic becomes nonnegative.

The calibrated outcome distributions give a small positive mean log-likelihood increment with bounded variance and third absolute central moment. A normal-tail estimate supplemented by the Berry--Esseen correction then provides an attainable sample bound for the concrete line decision rule.

\paragraph*{The corner decision rule.}
The corner measurement records the parity of an \(X\) outcome on the corner spin and \(Z\) outcomes on the two arms. These measured spins lie outside the final joining gates, so tracing out the remaining registers reduces the calculation to a smaller causal cone without changing the relevant gate and measurement channels. Independent trajectory samples give well-separated parity distributions for the two endpoints. On 32 independent copies of the unknown preparation, let \(K\) be the number of positive-parity outcomes. Assign the zero-phase endpoint when \(K\ge25\), and the driven endpoint when \(K\le24\). For positive-parity probabilities \(p_0,p_\pi\), the respective success probabilities are \(\Pr[\operatorname{Bin}(32,p_0)\ge25]\) and \(\Pr[\operatorname{Bin}(32,p_\pi)\le24]\). Labelled reference preparations are accounted for separately from the unknown-copy budget.

Independent noisy matrix-product simulations supply the outcome probabilities for the decision analysis. One-sided exact binomial bounds \cite{clopper}, with joint coverage across the calibrated cases, show that the decision remains reliable for both nominal endpoints under the calibrated model.

\subsection*{Entanglement bounds and states with identical line marginals}

\paragraph*{Bounding logarithmic negativity for the source families.}
Negativity estimation uses source families defined as convex neighbourhoods of the calibrated endpoints, allowing arbitrary admixture within the preparation tolerance. We bound the logarithmic negativity throughout each family using a graph-state witness and a separate upper bound on the partial-transpose trace norm.

Before the endpoint pulse, each graph cell is a mixture of local filters of the ideal graph state. A diagonal single-spin filter commutes with every controlled-phase gate of angle \(\pi\). Moving a bit flip through such a gate adds only a Pauli \(Z\) on the neighbouring spin. A pure product input can itself be represented as a product of diagonal filters acting on the all-plus state. The archived Kraus operators after each graph gate have this diagonal or antidiagonal structure on each trajectory, including the tensor-product Pauli faults. The corresponding single-qubit Choi matrices have vanishing off-block terms.

The ideal zero-phase cell has Schmidt rank four across the selected three-spin partition: the cross-cut binary adjacency matrix has rank two. Adding the driven CZ at phase $\pi$ raises this rank to three and the cell Schmidt rank to eight. Local filtering cannot increase Schmidt rank, so the partial-transpose trace norm of a cell is at most four, including after averaging over the preparation faults. For a complete zero-angle pulse, write its channel as \(a\) times the identity channel plus a completely positive residual channel. We round \(a\) downward and verify positivity of the residual Choi matrix and its partial trace. The trace norm after this pulse is bounded by \(4a+8(1-a)\), where eight is the dimension-based bound for the residual contribution. Independent cell contributions multiply, and the joining channels acting entirely on the target side cannot increase the product bound.

Local Pauli tests can verify fidelity to a specified stabilizer target \cite{dangniam2020}. In this circuit the target overlap also bounds the entanglement across the selected cut because the target Schmidt spectrum is known. For each endpoint, let \(F\) be the simultaneous lower bound on the graph-state overlap obtained from both witness settings. The bridges are local to the target, so the three-cell graph has a flat Schmidt spectrum of rank \(R=64\) or \(R=512\), giving
\begin{equation}
E_{\rm N}\ge\ln(RF).
\label{eq:negativity-lower}
\end{equation}
We use the smallest overlap bound across the calibration dates. If an arbitrary preparation component of weight \(\eta\) is allowed, positivity of the overlap changes the lower bound by replacing \(F\) with \((1-\eta)F\). If \(U\) is the largest uncontaminated upper bound on the logarithmic negativity, convexity of the trace norm gives the contaminated upper bound
\begin{equation}
E_{\rm N}\le
\ln\!\left[(1-\eta)e^U+512\eta\right].
\label{eq:negativity-upper}
\end{equation}
The absolute upper bound is \(\ln512\). Applying these bounds simultaneously gives disjoint negativity intervals for the two source families, including the allowed preparation uncertainty.

The corner measurement is also subject to calibration uncertainty. Let \(M\) be its three-spin parity observable. The change in the predicted probability under a change of calibrated instrument is bounded by the operator norm of the corresponding observable difference. An arbitrary contamination component can shift either probability further towards its worst allowed value by at most its weight. We apply the fixed parity decision rule to these worst-case probabilities. The reference bank and the crossing-outcome samples are treated as separate resources, and both measurement strategies receive the same reference information. Simultaneous one-sided binomial bounds account for the calibration cases; under the stricter allocation, the worst-case reference-and-decision success probability remains above the target.

For each source family with certified interval $[E_-,E_+]$, the midpoint estimator has error at most $(E_+-E_-)/2$ on correct classification. The 95\% discrimination target applies to unknown copies; negativity estimation also uses the coverage of the independently supplied reference intervals.

\paragraph*{Constructing exactly identical line marginals.}
The nominal states in the finite circuit have small but nonzero differences on some line marginals. We now show how to remove all such differences by adding a controlled amount of preparation admixture.

Let \(\rho\) and \(\sigma\) be the two nominal states, and let
\[
\Delta_L=\sigma_L-\rho_L
\]
be their difference on line \(L\). Let \(\mathcal P\) be the union of all nonidentity Pauli strings supported on at least one allowed line. For each \(P\in\mathcal P\), define
\[
c_P=\tr[P(\sigma-\rho)].
\]
This coefficient can be evaluated from the corresponding line marginal. On an \(n\)-spin register, define the Hermitian correction
\[
H=2^{-n}\sum_{P\in\mathcal P}c_P P.
\]
Pauli orthogonality ensures that the restriction of \(H\) to any allowed line is precisely the difference \(\Delta_L\), with single-site terms counted only once when lines intersect.

Write the positive and negative parts of \(H\) as \(H_+\) and \(H_-\), and set \(t=\|H\|_1/2\). Both \(H_+\) and \(H_-\) have trace \(t\). The normalized states \(H_+/t\) and \(H_-/t\) can therefore be mixed into the two preparations with opposite signs. With admixture weight
\[
\eta=\frac{t}{1+t},
\]
the two resulting states have identical marginals on every allowed line. Indeed, the line restriction of the correction cancels \(\Delta_L\) exactly. A larger common admixture can be obtained by adding the same state to both mixtures.

The trace norm of \(H\) can be bounded without diagonalizing the full \(n\)-spin operator. Since the Pauli strings are orthogonal,
\[
2t=\|H\|_1
\le \sqrt{2^n\tr(H^2)}
=\left(\sum_{P\in\mathcal P}c_P^2\right)^{1/2}.
\]
Conversely, contraction to the line with the largest original trace distance gives a necessary admixture weight \(d/(1+d)\), where \(d\) is that line trace distance. For the calibrated finite-register instance, the resulting lower and upper estimates place the required general correction within the allowed preparation tolerance. The upper estimate agrees with a direct sum of the line contributions after subtracting the single-site coefficients that would otherwise be counted repeatedly. The calculation uses model-evaluated line marginals; estimating all the small coefficients experimentally would require additional reference data.

\paragraph*{A correction built from product preparations.}
The general correction states need not be prepared by an entangling circuit. For a Pauli string \(P\), choose a local Bloch axis at every site in its support. Prepare each active spin in one of two states with opposite Bloch vectors along that axis and the same Bloch-vector length \(v_i\). Prepare the spectator spins maximally mixed. Averaging over the local signs while fixing their overall parity gives
\[
\frac{I\pm v_P P}{2^{48}},\qquad
v_P=\prod_{i\in P}v_i.
\]
A convex mixture over Pauli strings, with weights proportional to \(|c_P|/v_P\) and opposite parity choices in the two preparations, realizes the required correction as the difference of two fully separable states. The corresponding parameter is
\[
t=\frac12\sum_{P\in\mathcal P}\frac{|c_P|}{v_P},
\]
and the sufficient admixture weight is again \(t/(1+t)\).

The required local axis states are obtained by optimizing convex combinations of the available preparations. These include the idle state, a physical bit flip, and the native Hadamard operation combined with virtual azimuthal rotations. The desired positive and negative Bloch vectors, as well as the zero vector, lie inside the convex hull of these preparations. The verified axial visibility remains close to unity for both gate calibrations. The construction uses shared classical randomness to coordinate the signs, but no coherent operation between different copies. For the calibrated models, the sufficient product-preparable correction remains within the allowed source admixture.
\paragraph*{Uniform phase tolerance and terminal rotations.}
On one driven bond, write the native calibrated operation as the ideal controlled-phase channel plus a residual. The Choi matrix of the residual is a trigonometric polynomial of degree at most three in \(e^{i\phi/2}\), since the compiled sequence has three angle-dependent \(R_Z\) operations. Seven evaluations recover its coefficients. The nuclear norm of each coefficient bounds the corresponding diamond norm. Summing the resulting changes and the ideal half-diamond distance \(\sin(|\delta|/2)\) over the three drives gives an output trace-distance bound of 0.31185 for \(|\delta|\le0.20\) rad. On the endpoint reference event of this note, the final-state reference fidelity is reduced by at most that distance. Applying the same 1\% admixture allowance and the zero-arm upper bound gives a uniform model lower bound of 0.1949 nat on the log-negativity difference. Figure~\ref{fig:6}e traces this calculation as the allowed phase deviation grows. Its rightmost point is the model value at 0.20 rad, rounded to 0.195 nat, with the same admixture allowance and reference event used across the curve. Independent choices among the four complete calibration models in the two arms preserve this bound. The unrestricted additional trace-distance allowance is 0.009925 per arm. A gate-by-gate archive substitution bound of 0.561 exceeds this allowance.

Across the wider phase window the complete line trace distances are at most \(5.75\times10^{-4}\), while the selected corner has trace distance at least 0.4707. The calibrated positive-parity probabilities bound the 25/32 binomial classification rule uniformly. Including 1\% arbitrary admixture gives a worst-arm probability of at least 0.99696 for matched model and readout. The wider-window guarantee concerns classification probability. The negativity-estimation width is established for the endpoint protocol.

For a terminal cross-cut coherent error \(U=e^{-i\theta P_A\otimes P_B}\), expand \(U\) into its two Pauli product terms. Partial transposition interchanges the left and right factors on \(A\); submultiplicativity bounds the ratio of partial-transpose norms by \((|\cos\theta|+|\sin\theta|)^2\). Applying the same argument to \(U^\dagger\) gives an absolute log-negativity change of at most \(2\log(|\cos\theta|+|\sin\theta|)\). One such rotation of up to 0.04 rad in each arm leaves a gap of at least 0.0411 nat. This sensitivity bound applies to specified output-stage rotation angles; such angles are unidentifiable from the parity records.

\section*{Supplementary Note 11. Finite-layout controls and the diagonal-cut calculation}
\refstepcounter{suppnote}\label{note:cut-figures}

\begin{figure*}[t]
\centering\includegraphics[width=\textwidth]{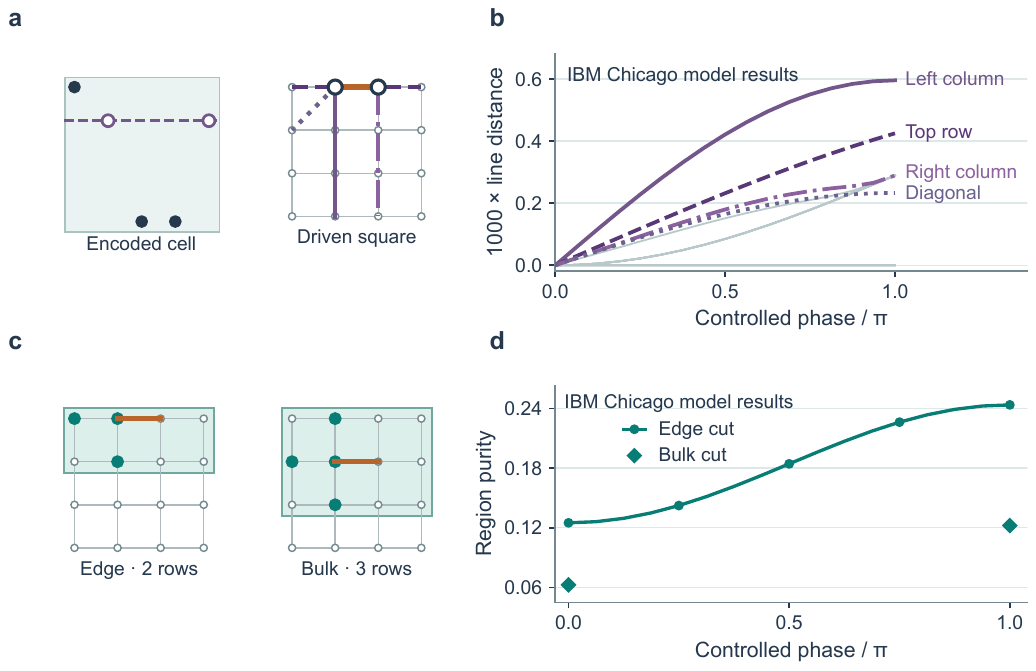}
\caption{Finite boundaries and wider measurement supports change how much information is accessible. \textbf{a}, The left panel shows a five-spin code cell: the dashed line intersects the two ringed sites, and no straight line contains more than two sites in the cell. The right panel shows the finite open-square layout, the driven bond (ochre) and four representative straight lines with the same purple strokes as in \textbf{b}. \textbf{b}, Trace distance from the idle line marginal, scaled for visibility, over the complete set of maximal straight lines in the modelled open layout. The labelled curves identify representative supports; the gray curves show the remaining lines. The largest line trace distance [Eq.~(\ref{eq:line-distance})] is $5.96\times10^{-4}$ for the layout shown and $6.35\times10^{-4}$ for the second tested layout. \textbf{c}, The shaded regions show the measurement supports used for the characterized edge and bulk inputs. The edge support is narrower because the boundary changes which spectator correlations remain available. Ochre bonds are driven and teal sites form the target. \textbf{d}, The corresponding target purities before readout, defined in Eq.~(\ref{eq:purity}). The edge and bulk circuits have different boundary conditions and gate decompositions. All values are model population expectations.}\label{fig:finite-layout-controls}
\end{figure*}

This note collects two finite-layout controls related to the geometric obstruction and the cut-specific readout. Figure~\ref{fig:finite-layout-controls} first illustrates the five-spin code cell, for which no straight line intersects more than two physical sites, and then quantifies the residual line response in finite open layouts. It also compares the measurement supports available at the edge and in the bulk. The corresponding purities are defined in Eq.~(\ref{eq:purity}); the two geometries use different preparation circuits and supports. Supplementary Note~\ref{note:strip} derives the support condition for channel reconstruction.

Figure~\ref{fig:diagonal-cut} provides the size and noise dependence for the diagonal cut discussed in Supplementary Note~\ref{note:code}. In the clean lattice, the edited bond crosses the cut but its deletion leaves the binary cut rank unchanged. Independent phase flips generate a finite-size negativity difference, which we compute from the path spectrum in Eq.~(\ref{eq:cut-spectrum}).

\begin{figure*}[t]
\centering\includegraphics[width=.89\textwidth]{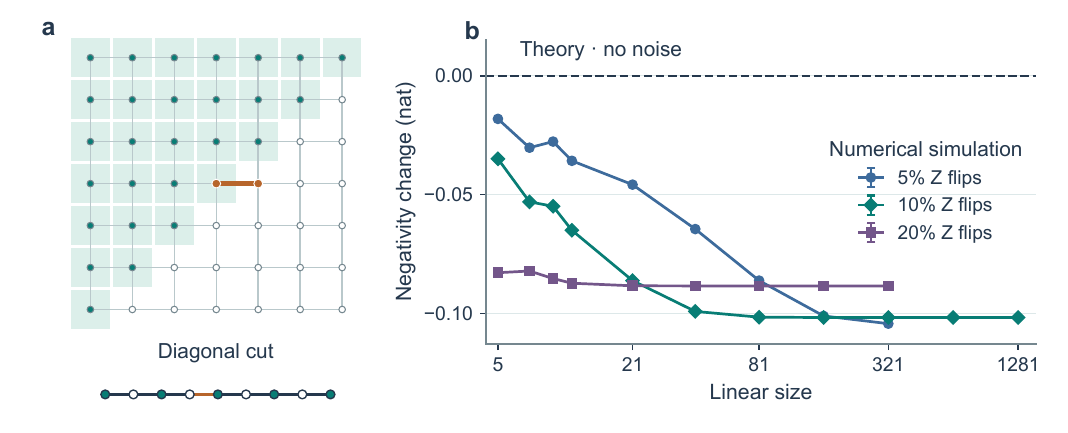}
\caption{Independent dephasing gives a finite negativity difference for the diagonal cut. \textbf{a}, A local patch of the open square with $x+y\le L-1$ shaded teal. Ochre marks the deleted bond. The lower drawing shows a segment of the alternating crossing path, with filled and open dots on the two sides. \textbf{b}, Change in logarithmic negativity after deleting the bond [Eq.~(\ref{eq:cut-change})]. Symbols are numerical interval midpoints at the three independent flip probabilities and bars span the full integration bounds. The bounds are from angular-mesh transfer of the path spectrum [Eq.~(\ref{eq:cut-spectrum})]. The dashed line is the analytic clean gap of zero. The refined numerical interval at $L=1281$ and $p=0.10$ is $[-0.101858,-0.101580]$ nat.}
\label{fig:diagonal-cut}
\par\vspace{2pt}
\centering\includegraphics[width=.935\textwidth]{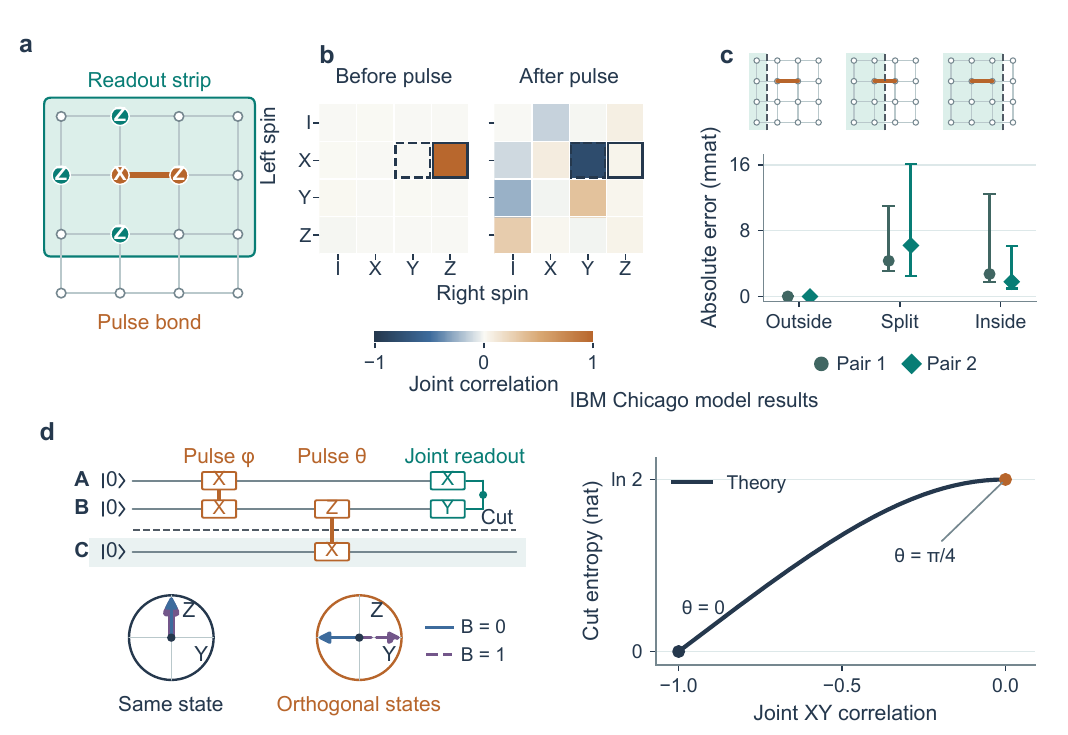}
\caption{Joint measurements recover correlations relevant to the cut entropy. \textbf{a}, The outline marks the readout strip. Orange marks the driven pair, teal marks the three measured spectators, and letters give one joint Pauli setting. \textbf{b}, Before and after the first pulse, the joint means for this spectator setting give columns of Eq.~(\ref{eq:transfer}). Solid and dashed outlines identify $XZ$ and $XY$. \textbf{c}, Symbols show the errors [Eq.~(\ref{eq:fig5c-error})] for the shaded cuts. Circles and diamonds identify the two pulse--layout pairs. Ticks span the median to maximum within each cut class. Panels b,c use IBM Chicago model results. \textbf{d}, The circuit and conditional Bloch vectors show how the joint $X_A Y_B$ readout predicts the entropy of $C$ through Eq.~(\ref{eq:shared-spin-purity}).}\label{fig:strip-baseline}
\end{figure*}
\clearpage
\end{document}